\documentclass{article}
\usepackage[T1]{fontenc}
\usepackage[english]{babel}
\usepackage[margin=1in]{geometry}
\usepackage{lmodern,microtype}
\usepackage{amsmath,amssymb,amsthm,mathrsfs}
\usepackage[square,comma,numbers]{natbib}
\usepackage{enumerate,needspace}
\usepackage{xcolor}
\usepackage{tikz}

\usepackage{mathtools}

\usepackage[colorlinks=true,allcolors=blue]{hyperref}

\usepackage{physics}

\numberwithin{equation}{section}
\theoremstyle{plain}
\newtheorem{Thm}{Theorem}[section]
\newtheorem{Lem}[Thm]{Lemma}
\newtheorem{Prop}[Thm]{Proposition}
\newtheorem{Cor}[Thm]{Corollary}
\newtheorem{Asm}[Thm]{Assumption}
\newtheorem{Def}[Thm]{Definition}
\newtheorem{Ex}[Thm]{Example}
\newtheorem{Rmk}[Thm]{Remark}
\newtheorem*{Thm*}{Theorem}

\def\cA{{\mathcal A}} \def\cB{{\mathcal B}} 
  
  \def\cI{{\mathcal I}}
 \def\cK{{\mathcal K}}

  \def\cS{{\mathcal S}}
 \def\cV{{\mathcal V}} 
  \def\cX{{\mathcal X}}
\def\cY{{\mathcal Y}} 
  
 \def\E{\mathbb{E}} 
  
  \def\P{\mathbb{P}}
\def\R{\mathbb{R}}

   \def\sD{\mathscr{D}}
 \def\sF{\mathscr{F}}

\newcommand{\one}{\mathbf{1}}
\renewcommand{\d}{\mathrm{d}}
\newcommand{\rnorm}{\widehat{r}}
\newcommand{\cnorm}{\widehat{c}}
\newcommand{\Cnorm}{\widehat{C}}
\newcommand{\kmax}{\overline{\kappa}}
\newcommand{\emin}{\underline y}
\newcommand{\emax}{\overline y}

\title{Existence of Dynamic Equilibria in Continuous-Time\\
Heterogeneous-Agent Economies}
\author{Fabian H\"ofer\footnote{Mathematics Institute, 
University of Warwick, Coventry
CV4 7AL, UK, email: \texttt{fabian.hofer@warwick.ac.uk}}
\and Felix H\"ofer\footnote{Booth School of Business, The University of Chicago, Chicago, IL 60637, USA, email: \texttt{felix.hoefer@chicagobooth.edu}}}

\begin{document}
\maketitle

\vspace{-2em}
\begin{abstract}
\noindent
We present an Aiyagari--Bewley--Huggett framework to study single-asset heterogeneous-agent economies in continuous time. For a general class of models without aggregate uncertainty, we establish the existence of time-dependent equilibria for arbitrary initial cross-sectional distributions over an infinite time horizon. We showcase our existence result in examples that include standard fixed-asset supply, fiscal, and production economies.
\end{abstract}

\section{Introduction}
Heterogeneous-agent models play a central role in modern macroeconomics by providing a framework to study the distribution of wealth and income. The modern
incomplete-markets heterogeneous-agent framework traces its origins to
Bewley's work~\cite{bewley1977permanent,bewley1983difficulty} and was
subsequently developed by Huggett~\cite{huggett1993} and
Aiyagari~\cite{aiyagari1994}.
We build on the classical paper of Achdou \emph{et al.}~\cite{achdou2022income},
who develop a continuous-time Aiyagari--Bewley--Huggett framework to study the existence of time-dependent equilibria. As \citet{achdou2022income} demonstrate, continuous time offers analytical tractability in such models. More generally, Brunnermeier and Sannikov~\cite{brunnermeier2016macro} argue
that continuous-time macro models may offer both better insight into the full
equilibrium dynamics and a closer representation of reality. As
Ahn \emph{et al.}~\cite[Section 2]{ahn2018inequality} emphasize, working in
continuous time also offers important numerical advantages over discrete time.
Consistently, the continuous-time framework has been used to study aggregate fluctuations and inequality
\cite{ahn2018inequality}, financial frictions~\cite{fernandez2023financial},
monetary policy~\cite{kaplan2018monetary}, and fiscal policy and inflation
\cite{kaplan2023}. 

These models are closely related to the mathematical
theory of \emph{mean-field games} (MFGs), introduced by Lasry and
Lions~\cite{lasry2007mean} and by Huang, Caines, and
Malham\'e~\cite{huang2006large}.  Recent works leverage the
\emph{MFG master equation}, also known as the \emph{Nash-Lasry-Lions equation}, to develop computational methods for
heterogeneous-agent models, see
Achdou \emph{et al.}~\cite{achdou2022simulating}, Achdou \emph{et al.}~\cite{achdou2026mastering},
Bilal~\cite{bilal2023solving}, and Gu \emph{et al.}~\cite{gu2024global}.
However, several features of heterogeneous-agent models complicate the application of general MFG existence results. Indeed, Achdou \emph{et al.}~\cite[Section 3.1]{achdou2022income}
note:
\begin{quote}
A natural question is whether this literature contains any ``off-the-shelf''
results on backward--forward MFG systems that apply to the economic models
we want to study, say with regard to existence and uniqueness of solutions.
[\ldots] the answer is ``no'' unfortunately: several of the typical features
of heterogeneous agent models in economics mean that they are not special
cases of the MFGs treated in mathematics.
\end{quote}
Subsequent work has addressed some aspects behind this gap. For instance, MFGs with state constraints have been addressed by Cannarsa and Capuani~\cite{cannarsa2018existence}, Cannarsa \emph{et al.}~\cite{cannarsa2021mean},
Graber and Mayorga~\cite{graber2021note}, and Graber
and Rosengartner~\cite{graber2026ergodic}. These results address important features of economic models,
but their assumptions do not directly cover the combination of borrowing constraints and the market-clearing
conditions considered here. Indeed, in many heterogeneous-agent economies, interactions are mediated by
prices that are determined jointly by household behavior and
market-clearing conditions, rather than through a fixed functional of
the population distribution alone. This feature goes beyond standard MFG
formulations with exogenously specified couplings. It has been addressed
in specific settings by Gomes and Sa\'ude~\cite{gomes2018mean}, for
commodity storage and trading; Fujii and Takahashi~\cite{fujii2022mean},
for securities trading; and Shrivats \emph{et al.}~\cite{shrivats2022mean}, for renewable-energy certificate
markets. Fujii and Sekine~\cite{fujii2024mean} study utility-based asset
pricing, while Ishibashi, Koike, and
Kosugi~\cite{ishibashi2026classical} study a
multidimensional price-formation system. Closer to household models, Chen \emph{et al.}
\cite{chen2026stochastic} establish equilibrium interest-rate paths in an
overlapping-generations economy under sufficiently short individual
lifespans. Weston and
\v{Z}itkovi\'c~\cite{weston2020incomplete} prove finite-horizon equilibrium
existence in a finite-agent economy with exponential utility. We discuss the close works of
Ambrose~\cite{ambrose2021existence} and Ndiaye~\cite{ndiaye2026transitions} below.

For continuous-time consumption--saving economies, several theoretical
results focus on \emph{stationary} equilibria. Achdou \emph{et al.}
\cite{achdou2022income} establish stationary equilibrium existence and,
under additional assumptions, uniqueness. Shigeta~\cite{shigeta2023existence}
proves stationary equilibrium existence in an Aiyagari economy with
endogenous labor supply. H\"ofer~\cite{hoefer2026} studies stationary fiscal
economies with and without productive capital. The recent paper of Achdou and
Tang~\cite{achdou2026recursive} treats stationary Huggett and Aiyagari models with Epstein--Zin recursive utility.

Despite this progress, the results above do not provide a general
existence theory for time-dependent equilibria in the continuous-time economies, which are the focus of the present investigation. In this manuscript, we
consider a class of single-asset models in continuous time without aggregate uncertainty, building on
\citet{achdou2022income}, and ask:
\begin{quote}
Given an admissible initial cross-sectional distribution of nominal
wealth and income, does an equilibrium exist?
\end{quote}
While equilibria can fail to exist in general, we provide sufficient conditions for an affirmative answer and verify them
for classical examples of heterogeneous-agent economies. In the case of a fiscal economy, we also discuss the non-existence of dynamic equilibria for large deficits. 

In our general setting, households have logarithmic utility, cannot borrow, and face
finite-state Markov income risk without aggregate uncertainty. The initial
wealth distribution may follow any law with positive finite mean. Our result addresses
an infinite-horizon version of the time-dependent existence question
raised by Achdou \emph{et al.}~\cite[Section 2, Question 2]{PDE-in-macro}.\footnote{Their displayed problem features an income diffusion while we model it using a finite-state Markov chain. We note, however, that in either formulation, income uncertainty does \emph{not} produce a diffusion term in wealth.}

In discrete time, several existence results are available for related
problems. Miao~\cite{miao2006competitive} and Cheridito and
Sagredo~\cite{cheridito2016existence} study production economies with
aggregate risk and bounded utility. Acemoglu and
Jensen~\cite{acemoglu2015robust} establish existence for a broad class of
aggregative dynamic economies, under compactness and bounded-utility
assumptions. The work of Cao~\cite{cao2020recursive}  recovers the discrete-time
analogue of our existence result in a production economy.
Pr\"ohl~\cite{prohl2025existence} establishes recursive equilibrium
existence and uniqueness within a specified policy class. Several
of these papers allow aggregate risk and preferences beyond our framework.
Our contribution is instead a continuous-time existence result that treats classical examples such as
production, fixed-asset supply, and fiscal economies
within a unified framework.

For time-dependent equilibria in continuous time, the closely related
work of Ambrose~\cite{ambrose2021existence} highlights the difficulties of our endeavor. Under income risk that follows an It\^{o} diffusion and a finite time
horizon, he proves short-time existence and uniqueness for a relaxed household-wealth system. He identifies initial distributions and
prescribed terminal value functions for which there is no equilibrium when the horizon is
sufficiently short. The recent work of Ndiaye \cite{ndiaye2026transitions} considers a closely related set-up to ours, but on a finite horizon with prescribed terminal conditions. Ndiaye considers a fixed-asset supply economy and proves existence for sufficiently large asset supply. In contrast, we study an infinite horizon problem, restrict to logarithmic utility in a no-borrowing setting, and obtain a general existence result without restrictions on the positive asset supply.

\begin{Thm*}[Main result, informal]
In a class of single-asset, continuous-time, heterogeneous-agent economies, dynamic equilibria exist starting from any initial cross-sectional distribution. These models include fixed asset supply economies as in \citet{huggett1993}, fiscal economies as in \citet{kaplan2023}, and production economies as in \citet{aiyagari1994}.
\end{Thm*}

\paragraph{Notation.}
We write $L^1$ and $L^\infty$ for the integrable and essentially bounded
functions on $[0,\infty)$, respectively. The space $L^1_{\mathrm{loc}}$ consists of functions that are integrable
on every compact interval. A function $f$ is \emph{locally absolutely
continuous} if there exists $f'\in L^1_{\mathrm{loc}}$ such that $f(t)-f(s)=\int_s^tf'\,\d x$ for every $s\le t$. The space $W^{1,\infty}=W^{1,\infty}([0,\infty))$ consists of bounded globally Lipschitz functions. A path is
\emph{c\`adl\`ag} if it is right-continuous and has finite left limits.

\paragraph{Overview.} 
Section~\ref{sec:model} presents the model, examples, and our main theorem. Section~\ref{sec:assumptions} explains our approach and the precise assumptions needed.
Section~\ref{sec:household} develops household estimates,
Section~\ref{sec:proofs} proves the main existence result, and
Section~\ref{sec:applications} verifies the assumptions in Section~\ref{sec:assumptions} for our examples.

\section{Model and main result}\label{sec:model}

In this section, we introduce the abstract framework, illustrate it using three classical examples, and state our main existence result. In a nutshell, there is a continuum of households which take prices and income as given and make consumption and saving decisions. In equilibrium, these decisions have to be consistent with the given prices, see Figure \ref{fig:equilibrium-loop} below.

\medskip
\noindent
We continue with a mathematical description of the household problem and the economy.
Fix a discount rate $\rho>0$ and income states $0<z^1<\cdots<z^N$, where $N\ge2$.
On a probability space $(\Omega,\sF,\P)$, let $I$ be an irreducible
continuous-time Markov chain on $\{1,\ldots,N\}$ with generator
$Q\in\R^{N\times N}$, and set $z_t=z^{I_t}$.
Let $\pi$ be its stationary distribution, viewed as a column vector,
so that $\pi^{\mathsf T}Q=0$. Without loss of generality, we normalize income by  $\sum_i\pi_i z^i=1$.
The initial nominal wealth $\xi$ and income state $I_0$ satisfy
\begin{equation}\label{eq:initial}
\xi\ge0,\qquad 0<\cB_0 \coloneqq \E\xi<\infty,\qquad I_0\sim\pi.
\end{equation}
Conditional on $I_0$, future income transitions are independent of $\xi$.
The filtration $(\sF_t)$ is the completed, right-continuous natural
filtration of $(\xi,I)$. We note that  $\E z_t=1$ for all $t\ge0$.

\subsection{Household problem}

Let $P_0>0$ be the initial price level in nominal units per unit of the
consumption good, so that initial real wealth is $\xi/P_0$.
Let $r=(r(t))_{t\ge0}$ be a deterministic real interest-rate path,
and let $y=(y(t))_{t\ge0}$ be a deterministic, strictly positive income coefficient so that real income is given by $y(t)z_t$. We define the expected discounted  lifetime utility of a consumption stream $c=(c_t)_{t\ge0}$ by 
\begin{equation}\label{eq:objective}
J(c) \coloneqq \E\! \left[\int_0^\infty e^{-\rho t}\log c_t\,\d t\right].
\end{equation}
A household takes $(P_0,r,y)$ as given and solves
\begin{equation}\label{eq:household}
\max_c\ J(c),
\qquad a'_t=r(t)a_t+y(t)z_t-c_t,\quad
a_t\ge0,\quad a_0=\xi/P_0.
\end{equation}
Here, the optimization is over \emph{feasible} consumption plans $c=(c_t)_{t\ge0}$, i.e.~positive, progressively measurable, and locally time-integrable processes such that the corresponding controlled \emph{wealth process} $(a_t)_{t\ge0}$ is non-negative at all times. The state constraint $a_t\ge0$ models a \emph{no-borrowing constraint}. In the following, we use the terms \emph{control, policy}, and \emph{consumption rule} interchangeably. For a feasible control $c$, we call the pair $(a,c)$ a \emph{feasible allocation} and refer to the controlled state equation as the \emph{household's budget equation}. For an optimal consumption plan $c$ with associated wealth process $a$,
when such an optimizer exists, let us write
\[
A(t) \coloneqq A(t;P_0,r,y) \coloneqq \E a_t,\qquad C(t)=C(t;P_0,r,y) \coloneqq \E c_t.
\]

\subsection{Equilibria and existence result}
Starting from the above household problem, there are many ways to close the model, and we consider the following general class. We assume that the economy is abstractly characterized by a functional
\begin{equation}\label{eq:closure}
\sF(P_0,r,y,S)=0,
\end{equation}
where $S \colon [0,\infty)\to(0,\infty)$ is a path that models asset supply. The operator $\sF$ acts on the scalar $P_0$ and the entire paths $r,y,S$, and it may hence include their derivatives as well. In an \emph{equilibrium}, we require that the asset demand generated by the optimal household behavior given $(P_0,r,y)$ matches supply, and that \eqref{eq:closure} holds. More precisely, we make the following definition.

\begin{Def}[Equilibrium]\label{def:eq}
An \emph{equilibrium} is a tuple $(P_0,r,y,S)$, consisting of an initial price level $P_0>0$, an interest rate path
$r\in L^\infty$, and positive, locally absolutely
continuous income and asset supply paths $y,S \colon [0,\infty)\to(0,\infty)$, respectively, satisfying
$y'/y\in L^\infty$, such that the following holds: There is a feasible household allocation
$(a,c)$ attaining the maximum in \eqref{eq:household},
and
\begin{equation}\label{eq:def-eq-conditions}
\sF(P_0,r,y,S)=0,\qquad
A(t;P_0,r,y)=S(t)<\infty,\quad \text{for all} \ t\ge0.
\end{equation}
\end{Def}

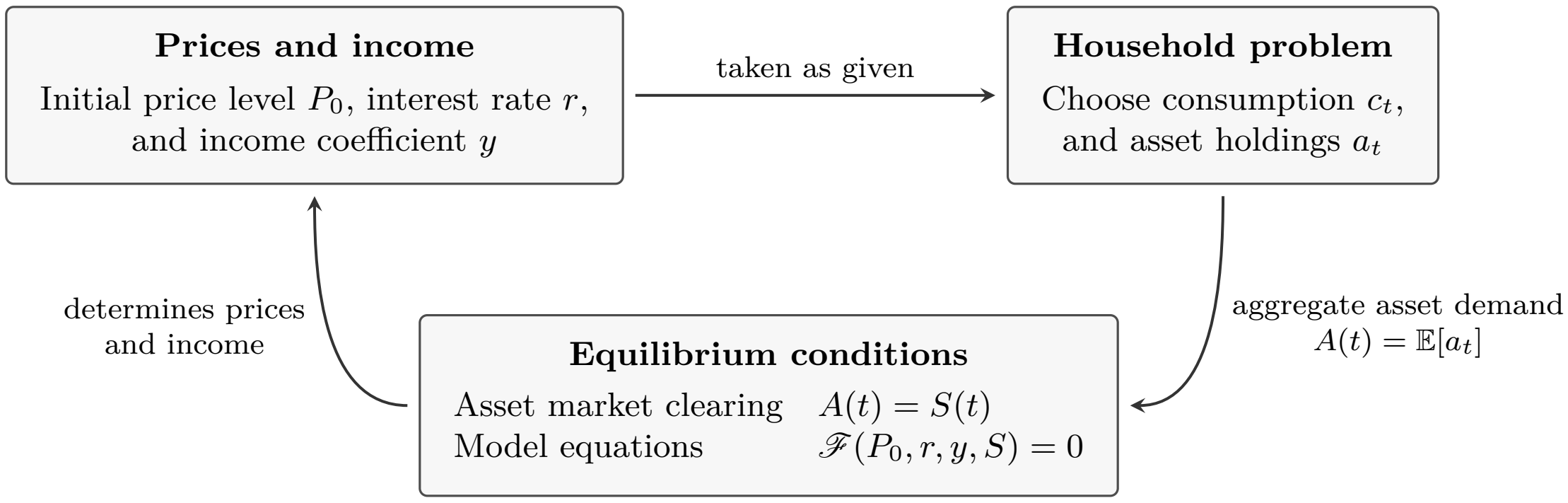
\begin{figure}[h]
\centering
\begin{tikzpicture}[
box/.style={
draw=black!70, fill=black!3, line width=.6pt, rounded corners=2pt,
align=center, font=\small, inner xsep=9pt, inner ysep=7pt,
minimum height=1.42cm
},
flow/.style={->, >=stealth, line width=.75pt, draw=black!80, shorten <=3pt, shorten >=3pt},
note/.style={font=\footnotesize, align=center, inner sep=3pt}
]
\node[box] (prices) at (-4.25,0) {
\textbf{Prices and income}\\[3pt]
Initial price level $P_0$, interest rate $r$,\\
and income coefficient $y$
};
\node[box] (household) at (4.25,0) {
\textbf{Household problem}\\[3pt]
Choose consumption $c_t$,\\
and asset holdings $a_t$
};
\node[box] (equilibrium) at (0,-2.9) {
\textbf{Equilibrium conditions}\\[3pt]
\begin{tabular}{@{}l@{\quad}l@{}}
Asset market clearing & $A(t)=S(t)$\\
Model equations       & $\mathscr{F}(P_0,r,y,S)=0$
\end{tabular}
};

\draw[flow] (prices.east) --
node[note,above] {taken as given} (household.west);
\draw[flow] (household.south) to[out=-90,in=0]
node[note,pos=.48,right=3pt] {aggregate asset demand\\$A(t)=\mathbb{E}[a_t]$}
(equilibrium.east);
\draw[flow] (equilibrium.west) to[out=180,in=-90]
node[note,pos=.52,left=3pt] {determines prices\\and income}
(prices.south);
\end{tikzpicture}
\caption{Household decisions and market clearing}
\label{fig:equilibrium-loop}
\end{figure}

We illustrate the general set-up in Figure \ref{fig:equilibrium-loop}.

\noindent
We emphasize that the aggregate functional $\sF$ and the coefficients $(\rho,z^1,\ldots,z^N,Q,\xi,\cB_0)$
are given, whereas $(P_0,r,y,S)$ are determined in equilibrium. The first equilibrium condition in \eqref{eq:def-eq-conditions} states that the quantities are consistent with the given economic model, while the second equilibrium condition in \eqref{eq:def-eq-conditions} states that the asset market clears. It is easy to see that any feasible wealth process is integrable, so that,
using our normalization $\E z_t\equiv1$, every equilibrium satisfies
\begin{equation}\label{eq:aggregate-budget}
P_0S(0)=\cB_0,\qquad
C+S'=rS+y.
\end{equation}
In particular, note that the initial price level $P_0$ is determined in equilibrium by $S(0)$. For clarity, we nevertheless chose to include $P_0$ in the above definition.
Our main theorem is as follows.

\begin{Thm}[Main result]\label{thm:exist}
Fix an initial condition $\xi$ satisfying \eqref{eq:initial}
and an aggregate functional $\sF$.
Under Assumptions~\ref{asm:income}, 
\ref{asm:regularity}, \ref{asm:demand}, and~\ref{asm:recovery} below, there exists an equilibrium $(P_0,r,y,S)$.
\end{Thm}

\noindent
This theorem does not assert the uniqueness or the long-time behavior of equilibria. These questions will be the subject of future work. The proof of Theorem \ref{thm:exist} is presented in Section \ref{sec:proofs}.

\subsection{Examples}

We present three standard economies that fit our framework. For each economy, we first explain how it may be described by a suitable choice of $\sF$, and then state our existence result. Proofs of the corollaries below are presented in Section \ref{sec:applications}.

\begin{Ex}[Fixed asset supply]\label{ex:fixed}
Let a fixed stationary asset supply $\bar S>0$ and a fixed income level $\bar y>0$ be given. The asset issuer is not modeled explicitly. In this economy, households receive disposable income $\bar y z_t$ and choose consumption and savings subject to the no-borrowing constraint. They save by holding an interest-bearing asset whose total real supply is fixed at $\bar S$. This economy can therefore be described by the zeros of the following operator:
\begin{equation}\label{eq:ex-fixed-closure}
\sF(P_0,r,y,S)=\bigl((S(t)-\bar S)_{t\ge0},\ (y(t)-\bar y)_{t\ge0}\bigr).
\end{equation}
In equilibrium, the interest rate adjusts so that households' total asset demand equals $\bar S$ at all times. 
This is a positive--supply variant of the bond economy of
\citet{huggett1993}, see also \citet[Section~2.1]{achdou2022income} for our continuous-time formulation. 
\end{Ex}

\begin{Cor}[Existence for fixed-asset-supply economies]\label{cor:fixed}
Under \eqref{eq:initial}, for every $\bar S,\bar y>0$, the economy
\eqref{eq:ex-fixed-closure} has an equilibrium with a Lipschitz-continuous interest-rate path.
\end{Cor}

Next, we consider a fiscal economy.

\begin{Ex}[Fiscal economy]\label{ex:fiscal}
Following the fiscal framework of \citet{kaplan2023}, for the stationary 
case see also \citet{hoefer2026}. There is a government that issues debt and collects taxes. Fix a tax-and-transfer rate $\tau\in(-\infty,1)$.
Households receive disposable income $(1-\tau)z_t$ and save by holding government debt. The government pays interest on outstanding debt and
issues or retires debt according to its budget equation
$$
S'(t)=r(t)S(t)-\tau,\qquad t\ge0.
$$
We may therefore characterize this economy using:
\begin{equation}\label{eq:ex-fiscal-closure}
\sF(P_0,r,y,S)=\bigl((y(t)-(1-\tau))_{t\ge0},\ (S'(t)-r(t)S(t)+\tau)_{t\ge0}\bigr).
\end{equation}
Using the normalization $\E z_t=1$, we see that $\tau>0$ is a primary surplus and $\tau<0$ a deficit. 
\end{Ex}

\begin{Cor}[Existence for fiscal economies]\label{cor:fiscal}
Under \eqref{eq:initial}, the fiscal economy \eqref{eq:ex-fiscal-closure}
has an equilibrium for every surplus $0<\tau<1$.
If
\begin{equation}\label{eq:cor-fiscal-saving}
\underline{r} \coloneqq \rho-\max_{1\le i\le N} \ \sum_{j\ne i}Q_{ij}\Big(\frac{z^i}{z^j}-1\Big)<0,
\end{equation}
there is $\tau_*>0$ such that an equilibrium also exists for small deficits $\tau\in(-\tau_*,0)$.
\end{Cor}

\noindent 
As shown in \cite{hoefer2026}, the quantity $\underline{r}$ determines whether precautionary saving can
support positive stationary asset demand at negative interest rates.
\cite[Theorem~1.8(ii) and Corollary~1.9]{hoefer2026} shows that,
for $r<\rho$, stationary aggregate asset demand is zero if and only
if $r\le\underline{r}$. Thus, when $\underline{r}\ge0$, it vanishes for every
$r\le0$. In the fiscal economy, a stationary equilibrium with
$\tau<0$ would require $rS=\tau$ with $S>0$, hence $r<0$, in which case, zero asset demand is incompatible with market clearing $A=S>0$. Consequently, $\underline{r}<0$ is a necessary condition for a stationary equilibrium
with a primary deficit. 

Let us comment on the fact that we do not claim existence for arbitrarily large primary deficits $\tau<0$. In fact, there do not exist equilibria for sufficiently large deficits as the following remark shows.

\begin{Rmk}[Non-existence]
{\rm Take any equilibrium $(P_0,r,y,S)$ with optimal household allocations $(a,c)$ in this fiscal economy. Then, goods market clearing necessitates $C(t)=1$ for all times $t\ge0$. Consequently, the household's expected lifetime utility is non-positive in any equilibrium:
$$
J(c) = \E \! \left[\int_0^\infty e^{-\rho t}\log(c_t)\,\d t\right] =  \int_0^\infty e^{-\rho t} \E[\log c_t]\,\d t \le 0,
$$
since $\E \log c_t \le \log \E c_t = \log C(t)=0$ by Jensen's inequality. Now, consuming the disposable income $\widetilde c_t = (1-\tau)z_t$ is feasible and shows that we must necessarily have 
$$
0\geq J(c) \geq J(\widetilde c) = \E \! \left[ \int_0^\infty e^{-\rho t} \log(\widetilde c_t) \,\d t \right] = \int_0^\infty e^{-\rho t} \Big(\log(1-\tau) + \sum_{i} \pi_i\log z^i\Big)\,\d t.
$$
Consequently, in any equilibrium, we must have 
$$
(1-\tau)\exp(\sum_{i} \pi_i\log z^i)\leq 1.
$$
In particular, for sufficiently negative $\tau$, there cannot exist an equilibrium.
}
\end{Rmk}

Finally, we discuss a production economy.

\begin{Ex}[Aiyagari production]\label{ex:production}
We consider a production economy following \citet{aiyagari1994},
see also \citet[Appendix~G.2]{achdou2022income} for the
continuous-time formulation. Households own capital and rent it to
a competitive firm, which combines capital and labor to produce
a single good. This good can be consumed or invested in capital.
Fix a depreciation rate $\delta_K\ge0$ and an initial capital stock
$K_0>0$. The firm has a constant-returns production function
$$
F(K,L)=L f(K/L),\qquad K\ge0,\quad L>0,
$$
where $K$ is capital and $L$ is labor measured in efficiency units.
Assume $f\in C([0,\infty))\cap C^2((0,\infty))$, $f(0)=0$, and
\begin{equation}\label{eq:ex-production-technology}
f'(K)>0,\qquad f''(K)\le0,\qquad
f'(0+)=\infty,\qquad f'(\infty)=0.
\end{equation}
Each household supplies $z_t$ units of effective labor and receives labor income $y(t)z_t$. They also hold capital and choose how
much to consume or save, subject to the no-borrowing constraint.
Households save by holding capital, which is the only asset.
Thus, asset supply is $S(t)=K(t)$, where $K(t)$ is the aggregate
capital stock. Our normalization $\E z_t=1$ implies that aggregate
effective labor is one at every date.

The firm takes input prices as given and chooses capital and labor
to maximize profits. In equilibrium, the wage $y(t)$ equals the
marginal product of labor, and the return $r(t)$ equals the
marginal product of capital minus depreciation. Hence,
\[
\begin{aligned}
r(t)&=\partial_KF(K(t),1)-\delta_K
 =f'(K(t))-\delta_K,\\
y(t)&=\partial_LF(K(t),1)
 =f(K(t))-K(t)f'(K(t)).
\end{aligned}
\]
We may therefore describe this economy by
\begin{equation}\label{eq:ex-production-closure}
\begin{split}
\sF(P_0,r,y,S)=\bigl(
(r(t)-f'(S(t))+\delta_K)_{t\ge0},(y(t)-f(S(t))+S(t)f'(S(t)))_{t\ge0},\
S(0)-K_0\bigr).
\end{split}
\end{equation}
In equilibrium, households' aggregate asset holdings equal the
capital stock, $A(t)=S(t)=K(t)$. We also note that initial market clearing yields
$P_0=\cB_0/K_0$, so that, using \eqref{eq:aggregate-budget},
\[
K'(t)=f(K(t))-\delta_KK(t)-C(t).
\]
Thus, we see that output finances aggregate consumption and investment, subject to depreciation reducing the existing capital stock.
\end{Ex}

\begin{Cor}[Existence for production economies] \label{cor:production}
Under \eqref{eq:initial}, for every production function satisfying
\eqref{eq:ex-production-technology}, $\delta_K\ge0$, and $K_0>0$, the economy
\eqref{eq:ex-production-closure} has an equilibrium with a
continuously differentiable interest rate path.
\end{Cor}

\section{Approach and assumptions}\label{sec:assumptions} 
In this section, we explain our approach and state abstract assumptions that guarantee the existence of equilibria. 
We establish our main existence result by recasting the equilibrium as the solution of a suitable fixed-point problem. To this end, we normalize quantities by asset supply.  The next subsection introduces this formulation.

\subsection{Normalized formulation}
\label{ssec:normalized}

To explain our approach, let $(P_0,r,y,S)$ be an equilibrium in the sense of Definition~\ref{def:eq}, let $(a,c)$ be an associated optimal household allocation, and introduce the following quantities, normalized by asset supply,
\begin{equation}\label{eq:motivation-normalization}
\cnorm_t=\frac{c_t}{S(t)},\qquad \widehat a_t=\frac{a_t}{S(t)},\qquad \kappa(t)= \frac{C(t)}{S(t)},\qquad \hat y(t)=\frac{y(t)}{S(t)},\qquad t\ge0.
\end{equation}
Differentiating yields
\[
\widehat a'_t
=\frac{a'_t}{S(t)}-\frac{a_tS'(t)}{S(t)^2}=\left(r(t)-\frac{S'(t)}{S(t)}\right)\widehat a_t
+\frac{y(t)}{S(t)}z_t-\frac{c_t}{S(t)}=(\kappa(t)-\hat y(t))\widehat a_t+\hat y(t)z_t-\cnorm_t.
\]
The borrowing constraint
and initial condition  in \eqref{eq:household} become
\[
\widehat a_t\ge0,\qquad
\widehat a_0=\frac{\xi}{P_0S(0)}=\frac{\xi}{\cB_0},
\]
where the last equality uses initial asset-market clearing, see \eqref{eq:aggregate-budget}. Let us denote aggregate quantities by $\widehat A_t \coloneqq  \E \widehat a_t$ and $\widehat C_t \coloneqq  \E \widehat c_t$. Then, using \eqref{eq:initial} and averaging the normalized household's budget leads to
\begin{equation}\label{eq:normalized-budget}
(\widehat{A}-1)'=(\kappa-\hat y)(\widehat{A}-1)
+\kappa-\Cnorm,\qquad \widehat{A}(0)=1.
\end{equation}
Consequently, the asset market clearing condition $A=S$ in our original problem can be equivalently formulated as
$$
A=S\qquad \Longleftrightarrow \qquad \widehat A\equiv1\qquad \Longleftrightarrow \qquad \Cnorm=\kappa,
$$
suggesting a fixed point formulation in terms of $\kappa$.

\medskip
We now make this precise. We verify all of the Assumptions \ref{asm:income}--\ref{asm:recovery} below in each of our three example economies.
Fix $\kmax>\rho$ and define the following class of bounded Lipschitz functions
\begin{equation}\label{eq:candidates}
\sD \coloneqq \sD_{\overline\kappa} \coloneqq \{\kappa\in W^{1,\infty}:
\rho\le\kappa(t)\le\kmax\text{ for every }t\ge0\},
\end{equation}
and fix a map 
$$
\hat y \colon \sD\to W^{1,\infty},
$$
which maps consumption-to-asset-supply ratios $\kappa$ to income-to-asset-supply ratios $\hat y$. 
For later use, we impose the following boundedness and continuity assumption on the map $\hat y$.

\begin{Asm}[Income]\label{asm:income}
There are constants
$0<\emin\le\emax<\infty$ and $\overline\kappa>\rho$ such that, for every $\kappa\in\sD=\sD_{\overline\kappa}$,
\[
\emin\le\hat y[\kappa](t)\le\emax
\qquad\text{for almost every }t\ge0.
\]
Moreover, if $\kappa_n,\kappa\in\sD$ and
$\kappa_n\to\kappa$ in $L^1_{\mathrm{loc}}$, then
$\hat y[\kappa_n]\to\hat y[\kappa]$ in $L^1_{\mathrm{loc}}$.
\end{Asm}

\noindent We also impose the following condition on the map $\hat y[\kappa]$, which allows for an additional input $v[\kappa]$. For the fixed-supply and fiscal economies in our examples above, $v[\kappa]$ is irrelevant. In the production Aiyagari economy, $v[\kappa]$ represents capital, and we detail this construction in Section~\ref{sec:applications} below.

\begin{Asm}[Regularity]\label{asm:regularity}
The map $\hat y$ in Assumption~\ref{asm:income} admits the following
representation. There exist $d\ge1$, a nonempty compact set
$\cV\subset\R^d$, a map assigning to each $\kappa\in\sD$
a globally Lipschitz path $v[\kappa] \colon [0,\infty)\to\cV$, and a
positive $C^1$ function $\cY$ on an open neighborhood of
$[0,\infty)\times\cV\times[\rho,\kmax]$, such that 
\begin{equation}\label{eq:asm-regularity-income}
\hat y[\kappa](t)=\cY\bigl(t,v[\kappa](t),\kappa(t)\bigr)
\qquad\text{for a.e.~}t\ge0.
\end{equation}
For finite constants $L_v,M_{\cY}\ge0$,
\begin{equation}\label{eq:asm-regularity-state-bound}
\sup_{\kappa\in\sD}\|v[\kappa]'\|_{L^\infty}\le L_v.
\end{equation}
For every $(t,v,k)\in[0,\infty)\times\cV\times[\rho,\kmax]$,
\begin{align}
|\partial_t\cY(t,v,k)|+\|\nabla_v\cY(t,v,k)\|
+|\partial_k\cY(t,v,k)|
\le M_{\cY},\label{eq:asm-regularity-derivatives}\\
0\le k\,\partial_k\cY(t,v,k)\le\cY(t,v,k).
\label{eq:asm-regularity-pass-through}
\end{align}
\end{Asm}

\noindent
While conditions \eqref{eq:asm-regularity-state-bound} and \eqref{eq:asm-regularity-derivatives} can be seen as technical conditions, assumption \eqref{eq:asm-regularity-pass-through} says that a 1\% increase in the consumption-to-supply ratio raises the income-to-supply ratio weakly, but by at most 1\%. 

Next, set 
$$
\rnorm[\kappa] \coloneqq \kappa-\hat y[\kappa],\qquad \kappa\in\sD,
$$
and consider the
\emph{normalized household problem}
\begin{equation}\label{eq:normalized-problem}
\max_{\cnorm}\
J(\cnorm),\qquad 
\widehat a'_t=(\kappa(t)-\hat y[\kappa](t))\widehat a_t
+\hat y[\kappa](t)z_t-\cnorm_t,\quad \widehat a_t\ge0,\quad\widehat a_0=\xi/\cB_0,
\end{equation}
where $J$ is as in \eqref{eq:objective}.
By Proposition~\ref{prop:response} below, there is a unique optimal allocation
$(\widehat a[\kappa],\cnorm[\kappa])$. Denote the aggregate wealth and consumption by
\begin{equation}\label{eq:responses}
\widehat A[\kappa](t) \coloneqq \E\widehat a_t[\kappa],\qquad
\Cnorm[\kappa](t) \coloneqq \E\cnorm_t[\kappa],\qquad t\ge0,\ \kappa\in\sD.
\end{equation}

Lastly, we impose the following assumption on the normalized household problem. 

\begin{Asm}[Goods demand]\label{asm:demand}
For every $\kappa\in\sD$, the optimal response to
\eqref{eq:normalized-problem} satisfies, for almost every $t\ge0$,
\begin{equation}\label{eq:asm-demand-bound}
\kappa(t)=\kmax \  \text{and}\ \widehat A[\kappa](t)\le1
\quad\Longrightarrow\quad\Cnorm[\kappa](t)\le\kmax.
\end{equation}
\end{Asm}

\noindent
Note that Assumption~\ref{asm:demand} only restricts dates at which
$\kappa(t)=\kmax$. At such dates, the assumption says that if households' aggregate wealth does
not exceed asset supply, their desired consumption per unit of supply
must not exceed $\kmax$. At an equilibrium, the normalized quantities
in \eqref{eq:motivation-normalization} satisfy this condition automatically because
$\widehat A=1$ and $\Cnorm=\kappa$.

\subsection{Recovery of an equilibrium}
To return to the original units and obtain an equilibrium in the sense of Definition \ref{def:eq}, we make the following final assumption.

\begin{Asm}[Recovery]\label{asm:recovery}
Let $\hat y$ be as in Assumption~\ref{asm:income}. For any globally
Lipschitz $\kappa\in\sD$ there is a strictly positive, locally absolutely
continuous $S$, with $S'/S\in L^\infty$, such that
\begin{equation}\label{eq:asm-recovery-closure}
\sF\!\left(\frac{\cB_0}{S(0)},\,
\kappa-\hat y[\kappa]+\frac{S'}S,\,S\hat y[\kappa],\,S\right)=0.
\end{equation}
\end{Asm}

We note that Assumption \ref{asm:recovery} requires no uniqueness or continuous selection of $S$.

\begin{Lem}[Recovery of an equilibrium]\label{lem:recovery}
Under Assumptions~\ref{asm:income} and~\ref{asm:recovery}, suppose that
$\kappa\in\sD$ and $\hat y[\kappa]$ are globally Lipschitz and that an optimal response $\cnorm$
to the normalized problem \eqref{eq:normalized-problem} satisfies $\Cnorm[\kappa](t)=\E[\cnorm_t]=\kappa(t)$ for $t\ge0$. Let $S$ be as in Assumption~\ref{asm:recovery} and set
\begin{equation}\label{eq:lem-recovery-units}
P_0=\frac{\cB_0}{S(0)},\qquad
y=S\hat y[\kappa],\qquad
r=\kappa-\hat y[\kappa]+\frac{S'}S,\qquad
a=S\widehat a,\quad c=S\cnorm.
\end{equation}
Then $(P_0,r,y,S)$ and $(a,c)$ form an equilibrium.
\end{Lem}

\begin{proof}
Using the calculation in \eqref{eq:normalized-budget}, we have $\widehat A\equiv1$, so $A=S$.
The product rule yields the original household's budget equation, together with initial condition $a_0=\xi/P_0$. Furthermore,
$$
\log c_t=\log\cnorm_t+\log S(t),\qquad
|\log S(t)|\le|\log S(0)|+t\|S'/S\|_\infty,
$$
hence the objectives of the normalized and original household problems differ only by a finite constant. Hence, $(a,c)$ is optimal for the household problem given $(P_0,r,y)$.
The interest rate $r$ is bounded, as is
$y'/y=S'/S+\hat y'/\hat y$. The aggregate equations hold by
\eqref{eq:asm-recovery-closure}. 
\end{proof}

\section{Household estimates}\label{sec:household}

In order to prove our main existence result, we first study the household problem. To this end, we introduce some notation relating to the income process. Set
\begin{equation}\label{eq:chain-rates}
\lambda_i \coloneqq \sum_{j\ne i}Q_{ij}=-Q_{ii},\qquad
\Lambda \coloneqq \max_i\lambda_i,\qquad z_* \coloneqq z^N/z^1.
\end{equation}
Let $N^{ij}$ count income transitions from $i$ to $j$, that is,
\begin{equation}\label{eq:transition-counts}
N^{ij}_t \coloneqq \#\{s\in(0,t]:I_{s-}=i,\ I_s=j\},\quad \text{and set}\quad 
N_t \coloneqq \sum_{i\ne j}N^{ij}_t.
\end{equation}
For bounded
predictable $H$, we record the familiar compensation formula, see \citep{jacod},
\begin{equation}\label{eq:compensation}
    \E \! \left[ \int_0^t H_s\,\d N^{ij}_s \right]
    =\E \! \left[ \int_0^t H_s\one_{\{I_{s-}=i\}}Q_{ij}\,\d s \right] =\E \! \left[ \int_0^t H_s\one_{\{I_{s}=i\}}Q_{ij}\,\d s \right].
\end{equation}

\subsection{Auxiliary household problem}\label{ssec:auxiliary}
We first collect some results on an auxiliary household problem. For $\gamma\in\R$ and $h>0$, set
\begin{equation}\label{eq:exp-integral}
E_\gamma(h)  \coloneqq \int_0^h e^{-\gamma x}\,\d x
=\begin{cases}
(1-e^{-\gamma h})/\gamma,&\gamma\ne0,\\
h,&\gamma=0.
\end{cases}
\end{equation}
For the next result, we recall that a \emph{feedback consumption policy} specifies consumption as a function of the current
time, wealth, and income state. We use the income states $z^1,\ldots,z^N$, process $z_s=z^{I_s}$, and ratio $z_*=z^N/z^1$ as defined above. For a coefficient $\chi:[0,\infty)\to(0,\infty)$, and any initial date $t$, wealth $a\ge0$, and $I_t=i$, consider the auxiliary household problem
\begin{equation}\label{eq:prop-smooth-problem}
\left\{
\begin{aligned}
v_i[\chi](t,a)
&=\sup_{c} \ \E_{t,a,i}\Big[\int_t^\infty
e^{-\rho(s-t)}\log c_s\,\d s\Big],\\
\mathrm{s.t.}\quad a'_s&=\chi(s)z_s-c_s,\quad
a_t=a,\quad a_s\ge0.
\end{aligned}
\right.
\end{equation}
Here, the expectation $\E_{t,a,i}$ refers to the initial conditions specified above. 

\begin{Prop}\label{prop:smooth}
Let $\chi \colon [0,\infty)\to(0,\infty)$ be locally Lipschitz with
$R_\chi\coloneqq\|\chi'/\chi\|_\infty<\infty$. 
Let $v_i=v_i[\chi]:[0,\infty)\times[0,\infty)\to\R$ be as in \eqref{eq:prop-smooth-problem}.
\begin{enumerate}[(i)]
\item \emph{Optimal policy.} The value function $v$ is finite and continuously differentiable in time and wealth on $[0,\infty)\times[0,\infty)$. The optimal control is unique and of feedback form $c_i(t,a)=c_i[\chi](t,a)$. The function $c_i$ is jointly continuous.
\item \emph{Comparison and scaling.} For admissible coefficients $\chi_-,\chi_+$, and every $b>0$,
\begin{equation}\label{eq:prop-smooth-comparison}
\begin{gathered}
\chi_+\ge\chi_-
\ \Longrightarrow\ c_i[\chi_+](t,a)\ge c_i[\chi_-](t,a),\\
c_i[b\chi](t,a)=bc_i[\chi](t,a/b),\qquad
z_*^{-1}\le\frac{c_i[\chi](t,a)}{c_j[\chi](t,a)}\le z_*.
\end{gathered}
\end{equation}
\item \emph{Bounds.}  At zero wealth, the feedback satisfies
$0<c_i[\chi](t,0)\leq\chi(t)z^i$. For every $t,a\geq0$, we have
\begin{equation}\label{eq:prop-smooth-lower-bound}
c_i[\chi](t,a)
\geq \inf_{h>0}\frac{a+z^1\int_t^{t+h}\chi(s)\,\d s}{E_\rho(h)}.
\end{equation}
Moreover,
\begin{equation}\label{eq:prop-smooth-window-bound}
c_i[\chi](t,a)
\le\frac{a+z^N\sup_{t\le v\le t+1}\chi(v)}{E_{\rho+\Lambda}(1)}.
\end{equation}
\item \emph{Reciprocal consumption.} Consider an open interval $J$ on which $I_t\equiv i$ for all $t\in J$. Write $c_{j,t}=c_j[\chi](t,a_t)$ where $a_t$ is the corresponding wealth process. Then $s \mapsto 1/c_{i,s}$ is locally absolutely continuous on $J$ and satisfies
\begin{equation}\label{eq:prop-smooth-adjoint}
\d(1/c_{i,s})
=\bigg[\frac{\rho+\lambda_i}{c_{i,s}}
-\sum_{j\ne i}\frac{Q_{ij}}{c_{j,s}}\bigg]\d s-\d\iota_s,
\qquad\d\iota_s\ge0,\quad\one_{\{a_s>0\}}\d\iota_s=0,
\end{equation}
where $\iota$ is locally absolutely continuous on $J$.
\end{enumerate}
\end{Prop}
The proof is given in
Appendix~\ref{app:smooth}.

\subsection{Normalized household problem}\label{ssec:normalized-household}

In this section, we study the following household problem:
\begin{equation}\label{eq:pair-problem}
\max_{\hat c}J(\cnorm)\qquad
\mathrm{s.t.}\qquad 
\widehat a'_t=\rnorm(t)\widehat a_t+\hat y(t)z_t-\cnorm_t,
\quad\widehat a_t\ge0,\quad\widehat a_0=\xi/\cB_0.
\end{equation}
Here, $\rnorm,\hat y\in W^{1,\infty}$ are coefficients satisfying
\begin{equation}\label{eq:pair-bounds}
|\rnorm(t)|\le R,\qquad \emin\le\hat y(t)\le\emax,
\qquad t\ge0,
\end{equation}
for some $R\ge0$ and $0<\emin\le\emax<\infty$. Let us note that \eqref{eq:pair-problem} clearly includes the normalized household problem \eqref{eq:normalized-problem} above by taking
$\rnorm=\kappa-\hat y[\kappa]$ and $\hat y=\hat y[\kappa]$.

\medskip
To state our next result, recall $z_*$ from \eqref{eq:chain-rates} and define the constants
\begin{equation}\label{eq:response-constants}
\begin{gathered}
c_* \coloneqq \emin z^1\frac{\rho}{\max\{\rho,R\}}>0,
\quad M_z \coloneqq \emax z^N,\quad M \coloneqq \rho+R+2\Lambda(z_*+1).
\end{gathered}
\end{equation}
It may be checked directly that choosing constant consumption $c_*$ is feasible from any initial nonnegative wealth at any date.

\begin{Prop}\label{prop:response}
Let $\rnorm,\hat y \in W^{1,\infty}$ satisfy
\eqref{eq:pair-bounds} for some $R\ge0$ and $0<\underline y\le \overline y<\infty$. Then, the corresponding problem~\eqref{eq:pair-problem} has a unique
optimal consumption policy $\cnorm$. It admits a
c\`adl\`ag representative which is absolutely continuous between income
transitions. Letting $\widehat a$ denote the corresponding optimal wealth process, the following hold.
\begin{enumerate}[(i)]
\item \emph{Bounds.} There is $M_c<\infty$, such that, a.e.~$t\ge0$, 
\begin{equation}\label{eq:prop-response-bounds}
c_*+\rho\widehat a_t\le\cnorm_t\le M_c(1+\widehat a_t),\qquad
0\le\widehat a_t\le(\widehat a_0+M_z t)e^{Rt}.
\end{equation}
\item \emph{Aggregation.} The functions
$\widehat A(t) \coloneqq \E\widehat a_t$ and $\Cnorm(t) \coloneqq \E\cnorm_t$
satisfy, a.e.,
\begin{equation}\label{eq:prop-response-aggregates}
\widehat A'=\rnorm\widehat A+\hat y-\Cnorm,\qquad
\Cnorm'\ge(\rnorm-\rho)\Cnorm.
\end{equation}
Let $\mathfrak z(t) \coloneqq \E[z_t\one_{\{\hat a_t=0\}}]$. There is $\mathfrak c \colon [0,\infty)\to\R$ such that, a.e.,
\begin{equation}\label{eq:prop-response-slope}
\Cnorm'=\mathfrak z\hat y'+\mathfrak c,\qquad |\mathfrak c|\le M\Cnorm,\qquad
\mathfrak z\hat y\le\Cnorm-\rho\widehat A.
\end{equation}
In particular, both $\widehat A,\Cnorm$ are locally Lipschitz.
\item \emph{Stability.} Suppose 
$\rnorm,\hat y,\rnorm_n,\hat y_n\in W^{1,\infty}$, $n\ge1$,  satisfy the common bounds
\eqref{eq:pair-bounds}, and $(\rnorm_n,\hat y_n)\to (\rnorm,\hat y)$ locally uniformly. Then, for every $T<\infty$, the corresponding optimal allocations satisfy
\begin{equation}\label{eq:prop-response-stability}
\lim_{n\to\infty} \Big(\E\int_0^T|\cnorm^n_t-\cnorm_t|\,\d t
+\E\sup_{t\le T}|\widehat a^n_t-\widehat a_t|\Big)=0.
\end{equation}
\end{enumerate}
\end{Prop}

\noindent
The inequalities in \eqref{eq:prop-response-bounds} are pointwise bounds on the optimal consumption and asset paths, and \eqref{eq:prop-response-aggregates} concern the first moment of these quantities.
The identity \eqref{eq:prop-response-slope} separates the change in aggregate consumption at zero wealth from the remaining drift.

\begin{proof}[Proof of Proposition~\ref{prop:response}]

\medskip

\emph{Step 1.} Let $(\widehat a,\cnorm)$ be a feasible allocation for the problem \eqref{eq:pair-problem}. For $t\ge0$, introduce the following transformation: 
\begin{equation}\label{eq:prop-response-discounting}
\beta(t) \coloneqq \exp(-\int_0^t\rnorm(s)\,\d s),
\qquad \chi(t) \coloneqq \beta(t)\hat y(t),
\qquad a_t \coloneqq \beta(t)\widehat a_t,
\qquad c_t \coloneqq \beta(t)\cnorm_t.
\end{equation}
Using the product rule, the household's budget equation under $(\rnorm,\hat y)$ becomes
$$
a'_t=\chi(t)z_t-c_t,\qquad a_0=\widehat a_0=\xi/\cB_0
$$
as in \eqref{eq:prop-smooth-problem}. Clearly, this transformation constitutes a bijection between feasible
allocations for \eqref{eq:pair-problem} and \eqref{eq:prop-smooth-problem}.
Their objectives differ by a finite constant, hence $\cnorm$ is optimal for \eqref{eq:pair-problem} if and only if $c$ is optimal for \eqref{eq:prop-smooth-problem}. Moreover, by the product rule
$$
\left\|\frac{\chi'}{\chi}\right\|_\infty
\le R+\frac{\|\hat y'\|_\infty}{\emin}<\infty.
$$
Hence, Proposition~\ref{prop:smooth} applies and yields an optimal feedback control which we denote, with a slight abuse of notation, again by $c=c[\chi]$. Therefore, 
\begin{equation}\label{eq:prop-response-feedback}
\cnorm_i(t,x) \coloneqq \cnorm_i[\rnorm,\hat y](t,x)
 \coloneqq \frac{c_i[\chi](t,\beta(t)x)}{\beta(t)}
=c_i[\beta(t,\cdot)\hat y](t,x)
\end{equation}
is the optimal feedback control for the problem \eqref{eq:pair-problem}, where $\beta(t,s) \coloneqq \beta(s)/\beta(t)$, $s,t\ge0$, and the second equality is due to \eqref{eq:prop-smooth-comparison}. Let $\widehat a$ denote the corresponding wealth process and write
$\cnorm_t=\cnorm_{I_t}(t,\widehat a_t)$ for the corresponding optimal consumption policy in open-loop form. Since $c$ is a continuous map, the process $\cnorm$ has c\`adl\`ag paths.

We start by deriving the bounds \eqref{eq:prop-response-bounds}. By definition of $\beta$ and the bound \eqref{eq:pair-bounds},
$$
\emin e^{-Rs}\le\beta(t,t+s)\hat y(t+s)\le\emax e^{Rs},\qquad s,t\ge0.
$$
Recall $E_\gamma(h)$ from \eqref{eq:exp-integral}. The lower bound in \eqref{eq:prop-smooth-lower-bound} therefore shows
\[
\cnorm_i(t,x)\geq \inf_{h>0} \frac{x+z^1 \int_t^{t+h}\beta(t,s)\hat y(s)\,\d s}{E_\rho(h)}
\ge\inf_{h>0}
\Big\{\frac{x}{E_\rho(h)}
+\emin z^1\frac{E_R(h)}{E_\rho(h)}\Big\}
\ge\rho x+c_*,
\]
where we used $E_\rho(h)\le1/\rho$,
$E_R(h)/E_\rho(h)\ge\rho/\max\{\rho,R\}$, and the definition of $c_*$ in \eqref{eq:response-constants}. This shows the lower consumption bound in \eqref{eq:prop-response-bounds}. For the consumption upper bound, recall the definition $M_z$ in \eqref{eq:response-constants}.
The estimate \eqref{eq:prop-smooth-window-bound} yields
\[
\cnorm_i(t,x)\le \frac{x+z^N \sup_{s\in[t,t+1]}\beta(t,s)\hat y(s)}{E_{\rho+\Lambda}(1)}
\le\frac{x+M_ze^R}{E_{\rho+\Lambda}(1)}
\le M_c(1+x),
\qquad
M_c \coloneqq \frac{\max\{1,M_ze^R\}}{E_{\rho+\Lambda}(1)}.
\]
By definition of $\widehat c$, this shows the consumption bounds in \eqref{eq:prop-response-bounds}. Finally, integrating the inequality $\widehat a'_t\le R\widehat a_t+M_z$ implies the asset bound.

\medskip
\emph{Step 2.} We next derive a bound on the path variation of optimal consumption between income jumps.
Set
$$
c_{i,t} \coloneqq  c_i[\chi](t,a_t),\qquad
\cnorm_{i,t} \coloneqq \cnorm_i(t,\widehat a_t),
\qquad 1\le i\le N,\qquad t\ge0.
$$
Fix an open interval $J$ with $I_t\equiv i$. Using the product rule,
$$
\d\Big(\frac{1}{\cnorm_{i,t}}\Big)
=\d\Big(\frac{\beta(t)}{c_{i,t}}\Big)=\beta(t)\,\d\Big(\frac{1}{c_{i,t}}\Big)
-\frac{\rnorm(t)}{\cnorm_{i,t}}\,\d t.
$$
Let $\iota$ be as in Proposition \ref{prop:smooth}. Then,
\eqref{eq:prop-smooth-adjoint} implies 
\[
\d\Big(\frac{1}{\cnorm_{i,t}}\Big)
=\Big(\frac{\rho+\lambda_i-\rnorm(t)}{\cnorm_{i,t}}
-\sum_{j\ne i}\frac{Q_{ij}}{\cnorm_{j,t}}\Big)\d t
-\beta(t)\d\iota_t,\qquad \d\iota_t\ge0,\quad \one_{\{\hat a_t>0\}}\,\d \iota_t=0.
\]
Both $1/\cnorm_{i,t}$ and $\iota$ are locally absolutely continuous. Since $\cnorm_{i,t}$ is positive and locally bounded, the chain rule yields
\begin{equation}\label{eq:prop-response-dynamics}
\begin{gathered}
\cnorm'_t=(\rnorm(t)-\rho)\cnorm_{i,t}
+\sum_{j\ne i}Q_{ij}\cnorm_{i,t}
\Big(\frac{\cnorm_{i,t}}{\cnorm_{j,t}}-1\Big)+k_t,\qquad k_t \coloneqq \beta(t)\cnorm_{i,t}^2(\iota_t)'\ge0,
\qquad\one_{\{\hat a_t>0\}}k_t=0.
\end{gathered}
\end{equation}
In particular, $\cnorm$ is locally absolutely continuous on $J$. Combining \eqref{eq:prop-response-dynamics} with the policy-ratio bound
\eqref{eq:prop-smooth-comparison} and 
\eqref{eq:pair-bounds}, we obtain
\begin{equation} \label{eq:prop-response-drift}
|\cnorm'_t-k_t|
\le \Big(
|\rnorm(t)-\rho|
+\sum_{j\ne i}Q_{ij}
\Big|\frac{\cnorm_{i,t}}{\cnorm_{j,t}}-1\Big|
\Big)\cnorm_t \le (R+\rho+\Lambda(z_*+1))\cnorm_t.
\end{equation}
Now, if $\widehat a_t=0$ for $t\in J$, then $t$ is an interior minimum of the continuously differentiable function $t\mapsto\widehat a_t$ on $J$. Hence, $\widehat a_t'=0$, and using the household's budget equation, we see that 
\begin{equation}\label{eq:prop-response-zero-wealth}
\cnorm_t=\hat y(t)z_t.
\end{equation}
An absolutely continuous real function has zero derivative almost
everywhere on its zero set. Applying this to $\cnorm-\hat y z$ yields
\begin{equation}\label{eq:prop-response-contact}
\cnorm'_t\one_{\{\hat a_t=0\}}
=z_t\hat y'(t)\one_{\{\hat a_t=0\}}
\quad\text{a.e.~on }J.
\end{equation}
Together with \eqref{eq:prop-response-drift}, this gives, a.e.,
$$
|\cnorm'_t|=|\cnorm'_t|\one_{\{\hat a_t>0\}}+|\cnorm'_t|\one_{\{\hat a_t=0\}} \le (\rho+R+\Lambda(z_*+1))\cnorm_t+z^N|\hat y'(t)|,
$$
between transitions.

\medskip
\emph{Step 3.} We prove \eqref{eq:prop-response-aggregates} and \eqref{eq:prop-response-slope}. For the first identity in \eqref{eq:prop-response-aggregates}, we simply take expectations in the household's budget equation. Now, for $0\le s\le t$, we have the pointwise identity
\begin{equation}\label{eq:prop-response-increments}
\cnorm_t - \cnorm_s = \int_s^t \cnorm'_v\,\d v + \sum_{i\neq j} \int_{(s,t]}(\cnorm_{j,v}-\cnorm_{i,v})\,\d N^{i,j}_v,
\end{equation}
where $N^{ij}$ counts income transitions from $i$ to $j$ as in \eqref{eq:transition-counts}.
Taking expectations in \eqref{eq:prop-response-increments} using the compensation formula \eqref{eq:compensation},
\[
\Cnorm'(t)
=
\E\Big[
\cnorm'_t+
\sum_{j\ne I_t}Q_{I_tj}(\cnorm_{j,t}-\cnorm_{I_t,t})
\Big].
\]
Now, for $i\ne j$,
\[
\cnorm_{i,t}\Big(\frac{\cnorm_{i,t}}{\cnorm_{j,t}}-1\Big)+\cnorm_{j,t}-\cnorm_{i,t}
=\frac{(\cnorm_{i,t}-\cnorm_{j,t})^2}{\cnorm_{j,t}}\ge0,
\]
so that, using \eqref{eq:prop-response-dynamics}, this implies
$$
\Cnorm'(t)
=(\rnorm(t)-\rho)\Cnorm(t)
+\E\Big[
k_t+\sum_{j\ne I_t}Q_{I_tj}
\frac{(\cnorm_{I_t,t}-\cnorm_{j,t})^2}{\cnorm_{j,t}}
\Big]
\ge(\rnorm(t)-\rho)\Cnorm(t).
$$
This proves \eqref{eq:prop-response-aggregates}. Next, we show \eqref{eq:prop-response-slope}.
To this end, note that by \eqref{eq:prop-response-dynamics} and \eqref{eq:prop-response-contact}, between income transitions, we may write, 
$$
\cnorm'_t = \one_{\{\hat a_t>0\}}
\mu_t + \one_{\{\hat a_t=0\}} z_t \hat y'(t),\qquad \text{where}\qquad \mu_t \coloneqq (\rnorm(t)-\rho)\cnorm_{I_t,t}
+\sum_{j\ne I_t}Q_{I_tj}\cnorm_{I_t,t}
\Big(\frac{\cnorm_{I_t,t}}{\cnorm_{j,t}}-1\Big).
$$
Plugging this into \eqref{eq:prop-response-increments},
$$
\cnorm_t - \cnorm_s = \int_s^t  [\one_{\{\hat a_v>0\}}
\mu_v + \one_{\{\hat a_v=0\}} z_v \hat y'(v)]\,\d v + \sum_{i\neq j} \int_{(s,t]}(\cnorm_{j,v}-\cnorm_{i,v})\,\d N^{i,j}_v.
$$
Recall $\mathfrak z$ from the statement of Proposition \ref{prop:response}. Taking expectations and using Fubini's theorem,
\begin{equation}\label{eq:prop-response-compensation}
\Cnorm(t)-\Cnorm(s)
=\int_s^t[\mathfrak z(v)\hat y'(v)+\mathfrak c(v)]\,\d v,\qquad \text{where}\qquad \mathfrak c (v)  \coloneqq  \E\Big[\mu_v\one_{\{\hat a_v>0\}}+
\sum_{j\ne I_{v}}Q_{I_{v},j}(\cnorm_{j,v}-\cnorm_{I_{v},v})\Big].
\end{equation}
Thus the first claim in \eqref{eq:prop-response-slope} holds.  For the second inequality, recall $M$ from \eqref{eq:response-constants} and estimate
$$
\begin{aligned}
|\mathfrak c(t)|
\le\E\Big[
\one_{\{\hat a_t>0\}}|\mu_t|
+\sum_{j\ne I_t}Q_{I_tj}|\cnorm_{j,t}-\cnorm_{I_t,t}|
\Big]\le\bigl(\rho+R+2\Lambda(z_*+1)\bigr)
\E[\cnorm_t]
=M\Cnorm(t),
\end{aligned}
$$
where we used the policy-ratio bound in \eqref{eq:prop-smooth-comparison} to estimate
\begin{align*}
|\mu_t|\one_{\{\hat a_t>0\}} &=|\cnorm'_t|\one_{\{\hat a_t>0\}}= |\mu_t| \one_{\{\hat a_t>0\}}\le (\rho+R+\Lambda(z_*+1))\cnorm_t.
\end{align*}
For the remaining inequality, note that, by \eqref{eq:prop-response-zero-wealth},
$$
\begin{aligned}
\hat y(t)\mathfrak z(t)=\E[\hat y(t)z_t\one_{\{\hat a_t=0\}}]=\E[\cnorm_t\one_{\{\hat a_t=0\}}]=\Cnorm(t)-\E[\cnorm_t\one_{\{\hat a_t>0\}}]\le\Cnorm(t)-\rho\widehat A(t),
\end{aligned}
$$
where the final inequality follows from \eqref{eq:prop-response-bounds}.

\medskip
The remaining stability claim \eqref{eq:prop-response-stability} can be proven by classical arguments, and hence we omit the proof.
\end{proof}

\section{Proof of Theorem \ref{thm:exist}}\label{sec:proofs}
Let 
Assumptions~\ref{asm:income} and~\ref{asm:regularity} be in force, let $\underline y,\overline y, \overline \kappa, \sD$ be as in these assumptions, and set
$R \coloneqq \kmax+\emax$. Then, for every $\kappa\in\sD$, the coefficients
$$
(\rnorm(t),\hat y(t)) \coloneqq (\kappa(t)-\hat y[\kappa](t),\hat y[\kappa](t)),\qquad t\ge0,
$$
are globally Lipschitz and satisfy \eqref{eq:pair-bounds}. Proposition~\ref{prop:response} therefore applies with these constants.

For $L>0$, define the following class of functions
\begin{equation}\label{eq:prop-fixedpoint-candidates}
\sD_L \coloneqq \{\kappa\in\sD:
|\kappa'|\le L\kappa\}=\{\kappa\in W^{1,\infty}: \rho\le \kappa\le \kmax,\ 
|\kappa'|\le L\kappa\}.
\end{equation}
We view $\sD_L$ as a subset of $C([0,\infty))$, which we equip with the topology of uniform convergence on compacts. 

We aim to find a fixed point of $\Cnorm$ introduced in Section \ref{ssec:normalized}. A direct fixed point approach may not preserve either the bounds on
$\kappa$ or a common Lipschitz constant. Instead, we consider the following auxiliary map 
\begin{equation}\label{eq:prop-fixedpoint-map}
\cK \colon \sD\longrightarrow L^\infty,\qquad 
\cK[\kappa](t) \coloneqq 
\frac{\Cnorm[\kappa](t)}
{ (\Cnorm[\kappa](t)/\kmax)\lor \widehat A[\kappa](t)},\qquad t\ge0.
\end{equation}
Note that the denominator never vanishes by the positive lower bound by \eqref{eq:prop-response-bounds} on aggregate consumption. When $\widehat A[\kappa](t)>0$, we have
$$
\cK[\kappa](t)=\kmax\land \frac{\Cnorm[\kappa](t)}{\widehat A[\kappa](t)}.
$$

\begin{Prop}[Existence of a fixed point of $\cK$]\label{prop:fixedpoint}
Under \eqref{eq:initial} and Assumptions~\ref{asm:income}
and~\ref{asm:regularity}, there is $\kappa\in\sD$ with
$\kappa=\cK[\kappa]$. If in addition
Assumption~\ref{asm:demand} holds, we have
\[
\widehat A[\kappa](t)=1,\qquad
\Cnorm[\kappa](t)=\kappa(t),\qquad t\ge0.
\]
\end{Prop}

\begin{proof}
We aim to find a fixed point of $\cK$ using the theorem of Schauder-Tychonoff. To apply it, we sequentially verify its assumptions:
\begin{enumerate}
\item For every $L<\infty$, $\sD_L$ is a compact subset of $C([0,\infty))$.
\item There exists $L<\infty$, such that $\cK$ maps $\sD_L$ into itself.
\item The operator $\cK$ is continuous.
\end{enumerate}

\medskip
\emph{Step 1. Convexity and compactness.} 
We check that $\sD_L$ is nonempty, convex, and compact.
Note that the set $\sD_L$ is clearly nonempty, since it contains the constant
function $\rho$. Convexity is easy to verify. To see compactness, we first check that $\sD_L$ is closed. Recall that every $\kappa\in\sD_L$  satisfies
$\|\kappa'\|_\infty\le\kmax L$. Let $\kappa_n\to\kappa$ locally uniformly where $\kappa_n\in \sD_L$ and $\kappa\in C([0,\infty))$. First, it is clear that $\kappa$ satisfies $\rho\le \kappa\le \kmax$. Next, we may pass to the limit $n\to\infty$ in
\[
|\kappa_n(t)-\kappa_n(s)|
\le\int_s^t|\kappa_n'(v)|\,\d v
\le\kmax L(t-s)
\]
to see that $\kappa\in W^{1,\infty}$. Finally, the derivative constraint $|\kappa'|\le L\kappa$ in \eqref{eq:prop-fixedpoint-candidates} is equivalent to
\begin{equation}\label{eq:prop-fixedpoint-growth}
e^{-L(t-s)}\kappa(s)\le\kappa(t)\le e^{L(t-s)}\kappa(s),
\qquad \forall \, 0\le s\le t.
\end{equation}
These inequalities are preserved by locally uniform limits. Hence we see that $\sD_L$ is convex and closed in $C([0,\infty))$. By the theorem of
Arzel\`a--Ascoli, $\sD_L$ is compact.

\medskip
\emph{Step 2. Self-map.}
We now choose $L<\infty$ so that $\cK$ maps $\sD_L$
into itself.  Recall the constants $L_v$ from \eqref{eq:asm-regularity-state-bound} and $c_*,M$ from \eqref{eq:response-constants}, and define
\begin{equation}\label{eq:prop-fixedpoint-constants}
M_{\hat y} \coloneqq M_{\cY}(1+L_v),\qquad 
M_d \coloneqq M+\frac{M_{\hat y}}{c_*}
+R+\kmax+\frac{\emax\kmax}{c_*},\qquad 
L \coloneqq \frac{\kmax M_d}{\rho}.
\end{equation}
Fix $\kappa\in\sD_L$ and set
\[
\hat y \coloneqq \hat y[\kappa],\quad
v \coloneqq v[\kappa],\quad
\widehat A \coloneqq \widehat A[\kappa],\quad
\Cnorm \coloneqq \Cnorm[\kappa].
\]
We aim to show $\cK[\kappa]\in\sD_L$. Define
$$
h(t) \coloneqq \partial_k\cY(t,v(t),\kappa(t)),\qquad 
\nu(t) \coloneqq \partial_t\cY(t,v(t),\kappa(t))
+\nabla_v\cY(t,v(t),\kappa(t))\cdot v'(t),\qquad t\ge0.
$$
Then, by the Assumptions \eqref{eq:asm-regularity-income}--\eqref{eq:asm-regularity-pass-through},
\begin{equation}\label{eq:prop-fixedpoint-chain-rule}
\begin{gathered}
\hat y'=h\kappa'+\nu,\qquad
0\le h\le M_{\cY},\qquad |\nu|\le M_{\hat y},
\qquad 0\le h\kappa\le\hat y.
\end{gathered}
\end{equation}
Taking expectations in \eqref{eq:prop-response-bounds}, we get the lower bound $\Cnorm\ge c_*+\rho\widehat A$, so that \(\widehat A\le\widehat C/\rho\). Since \(\bar\kappa>\rho\), we obtain
\[
\frac{\widehat C}{\bar\kappa}
\le
\max \Big\{
\frac{\widehat C}{\bar\kappa},\,
\widehat A[\kappa]
\Big\}
\le
\frac{\widehat C}{\rho}.
\]
Dividing \(\widehat C[\kappa]\) by these positive quantities and recalling the definition of $\cK$ in \eqref{eq:prop-fixedpoint-map},
$$
\rho\le\mathcal K[\kappa]\le\bar\kappa.
$$
Since $\widehat A$ and $\Cnorm$ are locally Lipschitz and the
denominator is bounded away from zero, $\cK[\kappa]$ is
locally Lipschitz as well.

On the open set $\{t:\Cnorm(t)<\kmax\widehat A(t)\}$, we have
$\widehat A>0$ and $\cK[\kappa]=\Cnorm/\widehat A$.
Recall the functions $\mathfrak z,\mathfrak c$ from \eqref{eq:prop-response-slope}. Differentiating $\Cnorm/\widehat A$, using \eqref{eq:prop-response-slope}, leads to
\begin{equation}\label{eq:prop-fixedpoint-derivative}
\begin{gathered}
\frac{(\cK[\kappa])'}{\cK[\kappa]}=\gamma\frac{\kappa'}{\kappa}+d,\qquad
\gamma \coloneqq \frac{\mathfrak z h\kappa}{\Cnorm},\qquad
d \coloneqq \frac{\mathfrak c+\mathfrak z\nu}{\Cnorm}
-\frac{\widehat A'}{\widehat A}.
\end{gathered}
\end{equation}
Consequently, on this set, by \eqref{eq:prop-fixedpoint-chain-rule},
\begin{equation}\label{eq:prop-fixedpoint-gap}
0\le\gamma
\le\frac{\mathfrak z\hat y}{\Cnorm}
\le1-\frac{\rho\widehat A}{\Cnorm}
\le1-\frac{\rho}{\kmax}
\quad\text{a.e.}
\end{equation}
Indeed, the first inequality uses $\mathfrak z,h\ge0$, the second uses $h\kappa\le \hat y$ \eqref{eq:prop-fixedpoint-chain-rule}, the third uses \eqref{eq:prop-response-slope}, while the fourth holds by assumption on the set we are operating on.  Moreover, by the definition of $\mathfrak z$ and our normalization, $0\le\mathfrak z(t) =\E[z_t\one_{\{\hat a_t=0\}}]
\le\E z_t=1$. On the set in question,
$\widehat A\ge c_*/\kmax$ and $\Cnorm/\widehat A\le\kmax$.
The aggregate budget and \eqref{eq:prop-response-slope} therefore imply
\[
|d|\le M+\frac{M_{\hat y}}{c_*}
+R+\frac{\hat y}{\widehat A}+\frac{\Cnorm}{\widehat A}
\le M_d,
\]
where $M_d$ is as in \eqref{eq:prop-fixedpoint-constants}. On the complementary set $\{t:\Cnorm(t)\ge\kmax \widehat A(t)\}$,
$\cK[\kappa]=\kmax$, so its derivative is zero.  Combining the two regions yields
\begin{equation}\label{eq:prop-fixedpoint-slope}
\left\|\frac{(\cK[\kappa])'}{\cK[\kappa]}\right\|_\infty
\le\left(1-\frac{\rho}{\kmax}\right)
\left\|\frac{\kappa'}{\kappa}\right\|_\infty+M_d
\le\left(1-\frac{\rho}{\kmax}\right)L+M_d=L,
\end{equation}
where $L$ is as in \eqref{eq:prop-fixedpoint-constants}. Together with $\rho\le\cK[\kappa]\le\kmax$, this shows that $\cK[\kappa]\in\sD_L$ for this choice of $L$. Since $\kappa$ was arbitrary,
$\cK(\sD_L)\subseteq\sD_L$.

\medskip
\emph{Step 3. Continuity.}
We check that $\cK$ is a continuous operator with respect to the local uniform topology.
Let $\kappa_n\to\kappa$ locally uniformly in $\sD_L$.
Assumption~\ref{asm:income} guarantees
$\hat y[\kappa_n]\to\hat y[\kappa]$ in $L^1_{\mathrm{loc}}$.
By \eqref{eq:prop-fixedpoint-chain-rule}, 
all paths $\hat y[\kappa_n]$ and $\hat y[\kappa]$ have the common
Lipschitz bound $M_{\hat y}+M_{\cY}\kmax L$. Hence,  they converge locally uniformly: by Arzel\`a--Ascoli every
subsequence has a locally uniformly convergent further subsequence,
and its limit must equal $\hat y[\kappa]$ by uniqueness of $L^1_{\rm loc}$-limits.
Thus both household coefficients $(\widehat r[\kappa_n],\widehat y[\kappa_n])$ converge locally uniformly to $(\widehat r[\kappa],\widehat y[\kappa])$ and satisfy
the common bounds \eqref{eq:pair-bounds}.
By the stability result \eqref{eq:prop-response-stability}, their associated aggregates satisfy, as $n\to\infty$,
\[
\widehat A[\kappa_n]\to\widehat A[\kappa]
\quad\text{locally uniformly},\qquad
\Cnorm[\kappa_n]\to\Cnorm[\kappa]
\quad\text{in }L^1_{\mathrm{loc}}.
\]
For $A,\widetilde A\ge0$ and $C,\widetilde C\ge c_*$, we note the algebraic inequality
\[
\left|\frac{C}{\max\{A,C/\kmax\}}
-\frac{\widetilde C}{\max\{\widetilde A,\widetilde C/\kmax\}}
\right|
\le\frac{2\kmax}{c_*}|C-\widetilde C|
+\frac{\kmax^2}{c_*}|A-\widetilde A|.
\]
This observation implies, as $n\to\infty$,
$$
\cK[\kappa_n]\to\cK[\kappa],\qquad \text{in}\ L^1_{\mathrm{loc}}.
$$
By \eqref{eq:prop-fixedpoint-slope}, all $\cK[\kappa_n],\cK[\kappa]\in\sD_L$. Hence, by the same argument as before, we see that 
$$
\cK[\kappa_n]\to\cK[\kappa],\qquad \text{locally uniformly}.
$$
Hence
$\cK$ is continuous on $\sD_L$.

\medskip
\emph{Step 4. Existence of a fixed point.} The Schauder--Tychonoff theorem, see for example
\citep[Theorem 5.28]{rudin1991functional}, implies the existence of $\kappa\in\sD_L$
with $\kappa=\cK[\kappa]$, establishing the existence claim of Proposition~\ref{prop:fixedpoint}. For later use, we record that, by
\eqref{eq:prop-fixedpoint-candidates}, the fixed point satisfies
\begin{equation}\label{eq:prop-fixedpoint-regularity}
\kappa\in W^{1,\infty},\qquad
\|\kappa'\|_\infty\le\kmax L.
\end{equation}
Moreover, \eqref{eq:prop-fixedpoint-chain-rule} and $\hat y\ge\emin$ imply
\begin{equation}\label{eq:prop-fixedpoint-income}
\left\|\frac{\hat y[\kappa]'}{\hat y[\kappa]}\right\|_\infty
\le\frac{M_{\cY}}{\emin}(1+L_v+\kmax L).
\end{equation}

\medskip
\emph{Step 5. Market clearing.} 
Now impose Assumption~\ref{asm:demand}. Let $\kappa\in\sD$ be any
fixed point of $\cK$, and denote the corresponding aggregates by
$\widehat A=\widehat A[\kappa],\Cnorm=\Cnorm[\kappa]$. 
If $\widehat A(t)>1$ for some $t\ge0$, then the definition of $\cK$ in \eqref{eq:prop-fixedpoint-map} implies
$$
\kappa(t)\le\frac{\Cnorm(t)}{\widehat A(t)}\le\Cnorm(t).
$$
If $\widehat A(t)<1$, we distinguish two cases. If
$\kappa(t)<\kmax$, the denominator in \eqref{eq:prop-fixedpoint-map}
must equal $\widehat A(t)>0$, otherwise the fixed-point identity would
give $\kappa(t)=\kmax$. Thus
\[
\Cnorm(t)=\kappa(t)\widehat A(t)\le\kappa(t).
\]
If $\kappa(t)=\kmax$, Assumption~\ref{asm:demand} instead guarantees
$\Cnorm(t)\le\kmax=\kappa(t)$. Consequently,
$(\widehat A-1)(\kappa-\Cnorm)\le0$. By \eqref{eq:normalized-budget},
$$
\frac12\bigl((\widehat A-1)^2\bigr)'
=\rnorm(\widehat A-1)^2
+(\widehat A-1)(\kappa-\Cnorm)
\le R(\widehat A-1)^2.
$$
Since $\widehat A(0)-1=0$, Gronwall's inequality yields $\widehat A\equiv1$.
The aggregate budget equation \eqref{eq:normalized-budget} then gives $\Cnorm=\kappa$ a.e., and continuity extends this equality to every date:
\begin{equation}\label{eq:prop-fixedpoint-clearing}
\widehat A[\kappa](t)=1,\qquad
\Cnorm[\kappa](t)=\kappa(t),\qquad t\ge0.
\end{equation}
This completes the proof of Proposition~\ref{prop:fixedpoint}.
\end{proof}

\begin{proof}[Proof of Theorem~\ref{thm:exist}]
Under the assumptions of the theorem, Proposition~\ref{prop:fixedpoint}
guarantees the existence of $\kappa\in\sD$ satisfying \eqref{eq:prop-fixedpoint-clearing}.
Both $\kappa$ and $\hat y[\kappa]$ are globally Lipschitz by
\eqref{eq:prop-fixedpoint-regularity}--\eqref{eq:prop-fixedpoint-income}.
Assumption~\ref{asm:recovery} and Lemma~\ref{lem:recovery} therefore
supply an equilibrium with $C/S=\kappa$. This completes the proof of Theorem \ref{thm:exist}.
\end{proof}

\section{Examples}\label{sec:applications}

In this section, for each of our three example economies in
Section~\ref{sec:model}, we specify the maps  $\cY,v,\hat y$, the constants $\kmax,\emin,\emax$, and we verify the Assumptions~\ref{asm:income},
\ref{asm:regularity}, \ref{asm:demand}, and~\ref{asm:recovery}.
In all three examples, the estimates below in fact establish
$\Cnorm[\kappa](t)\le\kmax$ whenever $\widehat A[\kappa](t)\le1$,
without requiring $\kappa(t)=\kmax$. These stronger bounds therefore
verify Assumption~\ref{asm:demand}.
We record the following useful lemma that derives an upper bound on aggregate consumption.
If $\kappa\in\sD$ and $\hat y:\sD\to W^{1,\infty}$ is as in Assumption \ref{asm:income},  with a slight abuse of notation, for $0\le t\le s$, set
\begin{equation}\label{eq:discounted-income}
\beta(t,s)=\exp(-\int_t^s\rnorm(v)\,\d v),
\qquad B[\rnorm,\hat y ](t,s)=\beta(t,s)\hat y(s).
\end{equation}
and, with a slight abuse of notation,
$$
B[\kappa]=B[\rnorm[\kappa],\hat y[\kappa]],
$$
where we recall $\rnorm[\kappa]=\kappa-\hat y[\kappa]$.

\begin{Lem}\label{lem:resource}
For $\rnorm,\hat y\in W^{1,\infty}$ satisfying \eqref{eq:pair-bounds}, let
$(\widehat{A},\Cnorm)$ denote the corresponding aggregate wealth and consumption. 
Then,
\begin{equation}\label{eq:lem-resource-bound}
\Cnorm(t)\le
\frac{1}{E_\rho(h)}\,\Big(\widehat{A}(t)+\displaystyle\int_t^{t+h} B[\rnorm,\hat y ](t,s)\,\d s\Big),\qquad t\ge0,\ h>0.
\end{equation}
\end{Lem}

\begin{proof}
By \eqref{eq:prop-response-aggregates}, the following function has a nonnegative derivative almost everywhere and is therefore nondecreasing:
\[
[0,\infty)\ni t\mapsto
\exp(-\int_0^t(\rnorm(s)-\rho)\,\d s)\Cnorm(t)
\]
In particular, for every $0\le t\le s$,
\begin{equation}\label{eq:lem-resource-euler}
\exp(-\rho(s-t))\Cnorm(t)\le\exp(-\int_t^s\widehat r(v)\,\d v)\Cnorm(s)=\beta(t,s)\Cnorm(s).
\end{equation}
Integrating this over $s\in[t,t+h]$, and using the aggregate budget equation $\widehat A'=\widehat r \widehat  A + \widehat  y - \widehat  C$ \eqref{eq:prop-response-aggregates},
\begin{align*}
E_\rho(h)\Cnorm(t)
&\le\int_t^{t+h}\beta(t,s)\Cnorm(s)\,\d s\\
&=\widehat{A}(t)-\beta(t,t+h)\widehat{A}(t+h)
+\int_t^{t+h}B[\rnorm,\hat y ](t,s)\,\d s\\
&\le \widehat{A}(t)+\int_t^{t+h}B[\rnorm,\hat y ](t,s)\,\d s.
\end{align*}
This proves \eqref{eq:lem-resource-bound}. 
\end{proof}

\subsection{Proof of Corollary~\ref{cor:fixed} (fixed asset supply)}

Let $\bar y,\bar S>0$ be as in Example~\ref{ex:fixed}, and set
\[
\bar B \coloneqq \frac{\bar y}{\bar S},
\qquad
\gamma_B \coloneqq \rho-\bar B.
\]
Recall $E_\gamma(h)$ from \eqref{eq:exp-integral}. Fix $h>0$ and define
\begin{equation}\label{eq:cor-fixed-cap}
\kmax \coloneqq \frac{1+\bar B E_{\gamma_B}(h)}{E_\rho(h)}.
\end{equation}
This is finite and strictly greater than $\rho$, since
$0<E_\rho(h)<1/\rho$ and $\bar B E_{\gamma_B}(h)>0$.

For every $\kappa\in\sD=\sD_{\overline\kappa}$, define
\[
\hat y[\kappa](t) \coloneqq \bar B,\qquad t\ge0.
\]
Assumption~\ref{asm:income} holds with both bounds $\underline y,\overline y$ equal to $\bar B$. For Assumption~\ref{asm:regularity}, take
\[
d=1,\qquad
\cV=\{0\},\qquad
v[\kappa]\equiv0,\qquad
L_v=M_{\cY}=0,
\]
and define $\cY(t,v,k) \coloneqq \bar B$ on $\R^3$.
This is a positive $C^1$ function satisfying
\eqref{eq:asm-regularity-income}. All derivatives of $v[\kappa]$
and $\cY$ vanish, so the bounds
\eqref{eq:asm-regularity-state-bound} and
\eqref{eq:asm-regularity-derivatives} hold. Moreover,
\[
0\le k\,\partial_k\cY(t,v,k)=0\le\bar B=\cY(t,v,k),
\]
which verifies \eqref{eq:asm-regularity-pass-through}.

For Assumption~\ref{asm:recovery}, choose the constant path
$S(t)\equiv\bar S$ for every $\kappa\in\sD$.
It is strictly positive and locally absolutely continuous, with
$S'/S=0$ and $S\hat y[\kappa]=\bar y$. Thus,
by \eqref{eq:ex-fixed-closure},
\[
\sF\Big(
\frac{\cB_0}{\bar S},
\kappa-\bar B,
\bar y,
\bar S
\Big)=0,
\]
as required.

It remains to verify Assumption~\ref{asm:demand}.
For every $\kappa\in\sD$,
\[
\rnorm[\kappa]=\kappa-\bar B
\ge\rho-\bar B=\gamma_B.
\]
Consequently, for all $s,t\ge0$, the discounted income defined in
\eqref{eq:discounted-income} satisfies
\[
B[\kappa](t,t+s)
=\bar B\exp(
-\int_t^{t+s}\rnorm[\kappa](u)\,\d u)
\le\bar B e^{-\gamma_B s}.
\]
Whenever $\widehat A[\kappa](t)\le1$, by
Lemma~\ref{lem:resource}
$$
\Cnorm[\kappa](t)
\le
\frac{\widehat A[\kappa](t)+\bar B E_{\gamma_B}(h)}
{E_\rho(h)}
\le
\frac{1+\bar B E_{\gamma_B}(h)}
{E_\rho(h)}
=\kmax,
$$
where the last equality is due to the definition of $\overline\kappa$ in \eqref{eq:cor-fixed-cap}. In particular, this holds at all such dates with
$\kappa(t)=\kmax$, verifying Assumption~\ref{asm:demand}.

Theorem~\ref{thm:exist} now yields an equilibrium with
$A(t)=S(t)=\bar S$ for all $t\ge0$ and
$P_0=\cB_0/\bar S$, proving the corollary.

\subsection{Proof of Corollary~\ref{cor:fiscal} (government debt)}
Recall the interest-rate threshold $\underline{r}$ in \eqref{eq:cor-fiscal-saving}.
We first establish an auxiliary estimate needed for the deficit case.

\begin{Lem}\label{lem:benchmark}
Suppose $\underline{r}<0$ and fix $r_\star\in(\underline{r},0)$.
There are constants $\epsilon_\star>0$ and $\kappa_\star>\rho$, depending only on $(\rho,Q,z^1,\ldots,z^N,r_\star)$, such that the following holds.
Assume $\kmax\ge \kappa_\star$ and  $\rnorm,\hat y \in W^{1,\infty}$ are such that
$\hat y$ is bounded away from zero and
\begin{equation}\label{eq:lem-benchmark-pair}
\rnorm\ge r_\star,\qquad 0<\hat y\le(1+\epsilon_\star)\kmax.
\end{equation}
If $(\widehat a,\cnorm)$ denote the optimal allocation to \eqref{eq:pair-problem} corresponding to $(\rnorm,\hat y)$, then, for every $t\ge0$,
\begin{equation}\label{eq:lem-benchmark-cap}
\E \widehat a_t\le1\quad\Longrightarrow\quad\E \cnorm_t\le \kmax.
\end{equation}
\end{Lem}

\begin{proof}
\emph{Step 1.} Let $c_i^\star(a)$ denote the optimal feedback consumption policy
for the household problem with constant coefficients $(\rnorm,\hat y)=(r_\star,1)$, see \cite{hoefer2026}.
Since $r_\star>\underline r$, the unique invariant distribution
of the optimal wealth--income process in this problem
is not concentrated at zero wealth
\citep[Theorems~1.7 and~1.8(ii)]{hoefer2026}.
Consequently, we must have $c_i^\star(0)<z^i$ for at least one income state $i$.
Together with the facts that $\pi_i>0$ for every $i$, $\sum_i\pi_i z^i=1$ by our normalization, and
$0<c_i^\star(0)\le z^i$ for every $i$, we see that
\begin{equation}\label{eq:lem-benchmark-gap}
\gamma_\star
 \coloneqq 1-\sum_i\pi_i c_i^\star(0)
=\sum_i\pi_i(z^i-c_i^\star(0))
\in(0,1).
\end{equation}
By \cite[Theorem~1.6]{hoefer2026}, each policy $c_i^\star(a)$ is continuous at
zero. Since there are finitely many income states, we can choose
$a_\star>0$ such that
\[
c_i^\star(a)\le c_i^\star(0)+\gamma_\star/4,
\qquad 0\le a\le a_\star,\quad 1\le i\le N.
\]
For logarithmic utility, \cite[Lemma~3.9]{hoefer2026} states that
$a\mapsto a/c_i^\star(a)$ is nondecreasing. Consequently,
\[
c_i^\star(a)
\le\frac{a}{a_\star}c_i^\star(a_\star)
\le L_\star a,\qquad \text{for}\  a\ge a_\star,\ \text{where} \qquad 
L_\star \coloneqq \frac{\max_i c_i^\star(a_\star)}{a_\star}>0.
\]
Combining these yields
\[
c_i^\star(a)\le c_i^\star(0)+\gamma_\star/4+L_\star a,
\qquad a\ge0,\quad 1\le i\le N.
\]

Fix $t\ge0$ and let $\widetilde a$ be any nonnegative integrable random variable. Since $I_t\sim\pi$,
taking expectations and using \eqref{eq:lem-benchmark-gap} yields
\[
\E[c_{I_t}^\star(\widetilde a)]
\le\sum_i\pi_i c_i^\star(0)+\gamma_\star/4+L_\star\E[\widetilde a]
=1-\frac{3\gamma_\star}{4}+L_\star\E[\widetilde a].
\]
Thus, with $m_\star \coloneqq \gamma_\star/(4L_\star)>0$, we obtain
\begin{equation}\label{eq:lem-benchmark-small-mean}
\E[\widetilde a]\le m_\star
\quad\Longrightarrow\quad
\E[c_{I_t}^\star(\widetilde a)]\le1-\gamma_\star/2.
\end{equation}

\medskip
\emph{Step 2.} Set
\begin{equation}\label{eq:lem-benchmark-thresholds}
\epsilon_\star \coloneqq \frac{\gamma_\star}{2-\gamma_\star}>0,
\qquad
\kappa_\star \coloneqq \max\{2\rho,m_\star^{-1}\}>\rho,\qquad b_\star \coloneqq (1+\epsilon_\star)\kmax.
\end{equation}
Let $\kmax\ge\kappa_\star$ and let
$(\rnorm,\hat y)$ satisfy the hypotheses of the lemma, and let $(\widehat a,\cnorm)$ be the corresponding optimal allocation.
By the hypothesis \eqref{eq:lem-benchmark-pair}, the discounted income coefficient
from any starting date $t\ge0$ satisfies
\begin{equation}\label{eq:lem-benchmark-income}
\beta(t,s)\hat y(s)
=\hat y(s)\exp(-\int_t^s\rnorm(v)\,\d v)
\le b_\star e^{-r_\star(s-t)},\qquad s\ge t.
\end{equation}
Recall the optimal control $c$ to the auxiliary problem from \eqref{eq:prop-response-feedback}. The comparison
and scaling identities \eqref{eq:prop-smooth-comparison} yield, for every
$t,a\ge0$ and income state $i$,
\begin{equation}\label{eq:lem-benchmark-comparison}
\cnorm_i[\rnorm,\hat y](t,a) =c_i[\beta(t,\cdot)\hat y](t,a)\le c_i[b_\star e^{-r_\star(\cdot-t)}](t,a)
=b_\star c_i^\star(a/b_\star).
\end{equation}

Now fix $t\ge0$ with $\E\widehat a_t\le1$. The choice of
$\kappa_\star$ in \eqref{eq:lem-benchmark-thresholds} gives
$$
\E\Big[\frac{\widehat a_t}{b_\star}\Big]
\le\frac1{b_\star}\le\frac1{\kmax}\le m_\star.
$$
Since $I_t\sim\pi$, we can apply \eqref{eq:lem-benchmark-small-mean} to the
random wealth $\widetilde a=\widehat a_t/b_\star$. Evaluating
\eqref{eq:lem-benchmark-comparison} along the optimal allocation and
taking expectations yields
$$
\E\cnorm_t
\le b_\star\E[c_{I_t}^\star(\widehat a_t/b_\star)]
\le b_\star(1-\gamma_\star/2)
=\kmax,
$$
where the last equality follows from
$(1+\epsilon_\star)(1-\gamma_\star/2)=1$.
This proves \eqref{eq:lem-benchmark-cap}.
\end{proof}

\begin{proof}[Proof of Corollary~\ref{cor:fiscal}] We first verify Assumptions \ref{asm:income}, \ref{asm:regularity}, and \ref{asm:recovery}. The remaining Assumption~\ref{asm:demand} is verified in Steps 2.~and 3.~below for primary surpluses and deficits separately.

\medskip

\emph{Step 1.}
For $\tau<1$ and any $\kmax>\rho$, let $\sD=\sD_{\overline\kappa}$ and define the income ratio
\begin{equation}\label{eq:cor-fiscal-income}
\hat y[\kappa]  \coloneqq  (1-\tau)\kappa,\qquad \kappa\in\sD.
\end{equation}
Obviously, this map is $L^1_{\mathrm{loc}}$-continuous and satisfies
$\emin \coloneqq (1-\tau)\rho\le\hat y[\kappa]\le(1-\tau)\kmax \eqqcolon \emax$, verifying
Assumption~\ref{asm:income}. For Assumption~\ref{asm:regularity}, take
$$
d=1,\qquad \cV=\{0\},\qquad v[\kappa]\equiv0,\qquad \cY(t,v,k)=(1-\tau)k,
$$
for $(t,v,k)\in \R^2\times(0,\infty)$. Since $\tau<1$, $\cY$ is obviously positive and $C^1$.
We may take $L_v=0$ and $M_{\cY}=1-\tau$, since
$v[\kappa]'=0$, $\partial_t\cY=\partial_v\cY=0$, and
$\partial_k\cY=1-\tau$. Moreover,
$k\,\partial_k\cY=(1-\tau)k=\cY$.
These choices satisfy Assumption~\ref{asm:regularity}. To verify Assumption~\ref{asm:recovery}, let $\kappa\in\sD$ be globally Lipschitz, and set $S \coloneqq 1/\kappa$.
Since $\rho\le\kappa\le\kmax$, this path is
strictly positive and locally absolutely continuous, with
$1/\kmax\le S\le1/\rho$.
Then $S'/S=-\kappa'/\kappa$ is bounded. Set
\begin{equation}\label{eq:cor-fiscal-prices}
P_0 \coloneqq \cB_0\kappa(0),\qquad y \coloneqq 1-\tau,\qquad
r \coloneqq \tau\kappa-\kappa'/\kappa.
\end{equation}
These choices give $P_0=\cB_0/S(0)$,
$y=S\hat y[\kappa]=1-\tau$, and
$r=\kappa-\hat y[\kappa]+S'/S$.
These formulas imply $S'=rS-\tau$, so
Assumption~\ref{asm:recovery} is verified.

\medskip

\emph{Step 2.} We next verify Assumption~\ref{asm:demand} for a primary surplus. Let $0<\tau<1$ and choose $\kmax=\rho/\tau>\rho$. Set $\rnorm[\kappa] \coloneqq \kappa-\hat y[\kappa]=\tau\kappa$, $\kappa\in\sD$.
Fix $\kappa \in\sD$ and recall
$$
B[\kappa](t,s) = (1-\tau)\, \exp(-\int_t^s\tau\kappa(v)\,\d v)\, \kappa(s).
$$
from \eqref{eq:discounted-income}. Then,
\begin{equation}\label{eq:cor-fiscal-discounting}
\int_t^{t+h}B[\kappa](t,s)\,\d s
=\frac{1-\tau}{\tau}
\Big[1-\exp(-\tau\int_t^{t+h}\kappa(s)\,\d s)\Big].
\end{equation}
Since $\kappa\ge\rho>0$, the exponential on the right tends to zero as $h\to\infty$.
Also, $E_\rho(h)\to1/\rho$ as $h\to\infty$. Using \eqref{eq:lem-resource-bound}, we see that, whenever
$\widehat{A}[\kappa](t)\le1$,
\begin{equation}\label{eq:cor-fiscal-surplus}
\begin{aligned}
\Cnorm[\kappa](t)&\le \lim_{h\to\infty}\frac{1}{E_\rho(h)}\,\Big(\widehat{A}[\kappa](t)+\displaystyle\int_t^{t+h} B[\rnorm,\hat y ](t,s)\,\d s\Big)\\
&=\rho \widehat{A}[\kappa](t)+\rho\frac{1-\tau}{\tau}\\
&\le\frac{\rho}{\tau}=\kmax.
\end{aligned}
\end{equation}
This proves Assumption~\ref{asm:demand} in the primary surplus case. Together with the remaining assumptions established in Step 1., Theorem~\ref{thm:exist} applies.

\medskip
\emph{Step 3.} We finally verify Assumption~\ref{asm:demand} for a primary deficit. 
Assume $\underline{r}<0$, put $r_\star=\underline{r}/2$, and let
$\epsilon_\star,\kappa_\star$  be as in Lemma~\ref{lem:benchmark}. Define
\begin{equation}\label{eq:cor-fiscal-deficit}
\tau_* \coloneqq \min\{\epsilon_\star,(-r_\star)/\kappa_\star\}>0,
\end{equation}
fix $\delta\in(0,\tau_*]$, and set $\kmax=(-r_\star)/\delta$.
For $\tau \coloneqq -\delta$, this gives $\kmax\ge\kappa_\star>\rho$ and, for all $\kappa\in\sD$,
$$
\rnorm[\kappa]=-\delta\kappa\ge-\delta\kmax=r_\star,
\qquad
0<\hat y[\kappa]=(1+\delta)\kappa\le(1+\epsilon_\star)\kmax.
$$
Both coefficients belong to $W^{1,\infty}$, and
$\hat y[\kappa]\ge(1+\delta)\rho>0$. Thus all hypotheses of
Lemma~\ref{lem:benchmark} hold, and
Lemma~\ref{lem:benchmark} verifies Assumption~\ref{asm:demand} in the case of a primary deficit. Together with the other assumptions established in Step 1.~above, Theorem~\ref{thm:exist} yields the claim.
\end{proof}

\subsection{Proof of Corollary~\ref{cor:production} (production economy)}

We verify the four assumptions of Theorem~\ref{thm:exist} for
the production economy (Example~\ref{ex:production}).

\medskip
\emph{Step 1.}
We construct the capital and income paths and first verify
Assumptions~\ref{asm:income}, \ref{asm:regularity}, and~\ref{asm:recovery}.
For $x>0$, define
$$
g(x) \coloneqq \frac{f(x)}x,\qquad
\varphi(x) \coloneqq f(x)-xf'(x).
$$
By the assumptions on $f$ in
Example~\ref{ex:production}, $f'$ is nonincreasing. Hence
\[
\varphi(x)=\int_0^x[f'(u)-f'(x)]\,\d u>0,\qquad
g'(x)=-\frac{\varphi(x)}{x^2}<0.
\]
The strict positivity of $\varphi(x)$ follows because the
integrand is nonnegative on $(0,x)$ and strictly positive for all
sufficiently small $u>0$, by $f'(0+)=\infty$.
Also, $g(x)\ge f'(x)$, so $g(0+)=\infty$.
For every fixed $u>0$, concavity gives
$f(x)\le f(u)+f'(u)(x-u)$ for $x\ge u$.
Dividing by $x$ and letting $x\to\infty$ yields
$\limsup_{x\to\infty}g(x)\le f'(u)$.
Since $f'(\infty)=0$ and $g>0$, this proves
$g(\infty)=0$.
Thus $g$ is a continuous, strictly decreasing bijection from
$(0,\infty)$ onto $(0,\infty)$, and $g^{-1}$ is well defined.

First, let $\kmax>\rho$ be arbitrary.
Set $\sD=\sD_{\kmax}$ as in \eqref{eq:candidates}.
The aggregate resource constraint \eqref{eq:aggregate-budget},
with proposed aggregate consumption $K\kappa$, interest rate
$f'(K)-\delta_K$, and income coefficient $f(K)-Kf'(K)$, motivates
defining
the candidate capital path $K[\kappa]$, for each $\kappa\in\sD$,  by
\begin{equation}\label{eq:cor-production-capital}
K'(t)=f(K(t))-(\delta_K+\kappa(t))K(t),
\qquad K(0)=K_0.
\end{equation}
The right-hand side is continuous in time and locally
Lipschitz in $K>0$, so this equation has a unique local solution.
Set
\begin{equation}\label{eq:cor-production-capital-levels}
K_\star \coloneqq \min\{K_0,g^{-1}(\delta_K+\kmax)\},\qquad
K^\star \coloneqq \max\{K_0,g^{-1}(\delta_K+\rho)\}.
\end{equation}
Since $g$ is decreasing,
$g(K_\star)\ge\delta_K+\kmax$ and
$g(K^\star)\le\delta_K+\rho$.
Together with $\rho\le\kappa\le\kmax$, these inequalities show that
the right-hand side of \eqref{eq:cor-production-capital} is
nonnegative at $K_\star$ and nonpositive at $K^\star$.
Comparison with these constant paths keeps the local solution in
$[K_\star,K^\star]$ throughout its interval of existence.
Since this interval is a compact subset of
$(0,\infty)$, the solution extends uniquely to all $t\ge0$.
Consequently,
\begin{equation}\label{eq:cor-production-bounds}
K_\star\le K[\kappa](t)\le K^\star,\qquad t\ge0.
\end{equation}
In particular, every capital path is bounded and globally Lipschitz:
\begin{equation}\label{eq:cor-production-capital-lipschitz}
\|K[\kappa]'\|_\infty
\le L_v \coloneqq f(K^\star)+(\delta_K+\kmax)K^\star.
\end{equation}
Define supply and normalized income, respectively, by
\begin{equation}\label{eq:cor-production-income}
S[\kappa](t) \coloneqq K[\kappa](t),\qquad
\hat y[\kappa](t) \coloneqq 
\frac{\varphi(K[\kappa](t))}{K[\kappa](t)}.
\end{equation}
The function $x\mapsto\varphi(x)/x$ is positive and $C^1$ on
$(0,\infty)$.
By
\eqref{eq:cor-production-bounds}, for every $\kappa\in\sD$ and $t\ge0$,
\begin{equation}\label{eq:cor-production-income-bounds}
0<\emin \coloneqq \min_{x\in[K_\star,K^\star]}\frac{\varphi(x)}x
\le\hat y[\kappa](t)
\le\max_{x\in[K_\star,K^\star]}\frac{\varphi(x)}x
\eqqcolon \emax<\infty.
\end{equation}
Set
\begin{equation}\label{eq:cor-production-income-derivative}
M_{\cY} \coloneqq \max_{x\in[K_\star,K^\star]}
\left|\frac{\d}{\d x}\left(\frac{\varphi(x)}x\right)\right|<\infty.
\end{equation}
The chain rule implies
$\|\hat y[\kappa]'\|_\infty\le M_{\cY}L_v$,
so $\hat y[\kappa]\in W^{1,\infty}$.

To verify the continuity required in Assumption~\ref{asm:income},
let $\kappa_n,\kappa\in\sD$ with
$\kappa_n\to\kappa$ in $L^1_{\mathrm{loc}}$.
Set
\[
L_K \coloneqq \max_{x\in[K_\star,K^\star]}f'(x)+\delta_K+\kmax.
\]
Subtracting \eqref{eq:cor-production-capital} for $\kappa_n$ and
$\kappa$, and using \eqref{eq:cor-production-bounds}, gives
\[
|K[\kappa_n](t)-K[\kappa](t)|
\le L_K\int_0^t|K[\kappa_n](s)-K[\kappa](s)|\,\d s+K^\star\int_0^t|\kappa_n(s)-\kappa(s)|\,\d s.
\]
Gr\"onwall's inequality therefore yields, for every $T>0$,
\[
\|K[\kappa_n]-K[\kappa]\|_{L^\infty(0,T)}
\le K^\star e^{L_KT}\|\kappa_n-\kappa\|_{L^1(0,T)},
\]
hence the capital paths converge locally uniformly.
Since $x\mapsto\varphi(x)/x$ is Lipschitz on $[K_\star,K^\star]$,
the income paths $\hat y[\kappa_n]$ converge to
$\hat y[\kappa]$ locally uniformly, and hence in $L^1_{\mathrm{loc}}$.
This verifies Assumption~\ref{asm:income}.

For Assumption~\ref{asm:regularity}, choose
\[
d=1,\qquad
\cV=[K_\star,K^\star],\qquad
v[\kappa]=K[\kappa],\qquad
\cY(t,x,k) \coloneqq \frac{\varphi(x)}x,\quad x>0.
\]
The function $\cY$ is positive and $C^1$ on
$\R\times(0,\infty)\times\R$, which is an open neighborhood of
$[0,\infty)\times\cV\times[\rho,\kmax]$.
Its only possibly nonzero first derivative is $\partial_x\cY$.
On $[0,\infty)\times\cV\times[\rho,\kmax]$,
this derivative is bounded in absolute value by $M_{\cY}$,
by \eqref{eq:cor-production-income-derivative}.
Thus \eqref{eq:asm-regularity-derivatives} holds.
The representation \eqref{eq:asm-regularity-income} follows from
\eqref{eq:cor-production-income}, and
\eqref{eq:cor-production-capital-lipschitz} verifies
\eqref{eq:asm-regularity-state-bound}.
Since $\partial_k\cY=0$, the condition
\eqref{eq:asm-regularity-pass-through} also holds.

Finally, we verify Assumption~\ref{asm:recovery}.
Let $\kappa\in\sD$ be given. We claim that $S \coloneqq K[\kappa]$ satisfies
\eqref{eq:asm-recovery-closure}.
By \eqref{eq:cor-production-bounds} and
\eqref{eq:cor-production-capital-lipschitz}, $S\ge K_\star>0$
and $S$ is globally Lipschitz.
Write $K=K[\kappa]$ and $\hat y=\hat y[\kappa]$.
Equation~\eqref{eq:cor-production-capital} yields
\[
\frac{S'}S=\frac{K'}K=g(K)-\delta_K-\kappa\in L^\infty,
\]
where boundedness follows from
\eqref{eq:cor-production-bounds} and $\rho\le\kappa\le\kmax$.
We directly verify
\begin{equation}\label{eq:cor-production-recovery-identities}
\begin{aligned}
\kappa-\hat y+\frac{S'}S
&=\kappa-\bigl(g(K)-f'(K)\bigr)
+g(K)-\delta_K-\kappa
=f'(K)-\delta_K,\\
S\hat y&=f(K)-Kf'(K),\\
S(0)&=K_0.
\end{aligned}
\end{equation}
By the definition of $\sF$ in
\eqref{eq:ex-production-closure}, these identities show
\eqref{eq:asm-recovery-closure}. Hence
Assumption~\ref{asm:recovery} holds.
The recovered initial price is
$P_0=\cB_0/S(0)=\cB_0/K_0$.

Thus, Assumptions~\ref{asm:income}, \ref{asm:regularity},
and~\ref{asm:recovery} hold for every finite $\kmax>\rho$.
It remains to choose $\kmax$ so that
Assumption~\ref{asm:demand} holds as well.

\medskip
\emph{Step 2.} We now choose the upper bound $\kmax$.
Define
\[
b(x) \coloneqq f(x)-(\delta_K+\rho)x,\qquad x\ge0.
\]
At capital level $x$, this is the rate of change of capital
in \eqref{eq:cor-production-capital} when $\kappa\equiv\rho$.
Since $f'(0+)=\infty$, we may choose $K_b>0$ such that
$b'(x)>0$ for $0<x\le K_b$.
Then $b(0)=0$ and $b$ is strictly positive and increasing on
$(0,K_b]$. Choose $K_c\in(0,K_b)$ such that
\begin{equation}\label{eq:cor-production-threshold}
\int_{K_c}^{K_b}\frac{\d x}{b(x)}
\ge\frac{K_b}{b(K_b)}.
\end{equation}This is possible, since
\[
\int_0^{K_b}\frac{\d x}{b(x)}
>
\int_0^{K_b}\frac{\d x}{b(K_b)}
=\frac{K_b}{b(K_b)},
\]
where the first integral may be infinite.

Recall $E_\gamma(h)$ from \eqref{eq:exp-integral}.
Choose a finite $\kmax>\rho$ satisfying
\begin{equation}\label{eq:cor-production-cap}
\begin{gathered}
\kmax\ge\max\{g(K_0)-\delta_K,\ g(K_c)-\delta_K\},\qquad 
\kmax E_\rho(1)\ge
1+\frac{\varphi(K^\star)}{K_c}E_{-\delta_K}(1).
\end{gathered}
\end{equation}
Such a choice is possible because $K^\star$ and
$K_c$ are independent of $\kmax$, and $E_\rho(1)>0$.
By the first inequality in \eqref{eq:cor-production-cap}
and the fact that $g$ is strictly decreasing, the lower capital bound in
\eqref{eq:cor-production-capital-levels} satisfies
\begin{equation}\label{eq:cor-production-lower-bound}
K_\star=g^{-1}(\delta_K+\kmax)\le\min\{K_0,K_c\}.
\end{equation}
For the remainder of the proof, we use this choice of
$\kmax$.

\medskip
\emph{Step 3.} We finally verify Assumption~\ref{asm:demand}.
Fix $\kappa\in\sD$ and write $K=K[\kappa]$,
$\hat y=\hat y[\kappa]$, and $\rnorm=\kappa-\hat y$.
Let $\widehat A[\kappa]$ and $\Cnorm[\kappa]$ be the optimal
normalized household aggregates as in \eqref{eq:responses}.
Step~1 shows that $\hat y\in W^{1,\infty}$ and satisfies
\eqref{eq:cor-production-income-bounds}.
Thus $\rnorm\in W^{1,\infty}$, and the pair $(\rnorm,\hat y)$
satisfies \eqref{eq:pair-bounds} with $R=\kmax+\emax$,
so Lemma~\ref{lem:resource} applies.
We show that
\[
\widehat A[\kappa](t)\le1
\quad\Longrightarrow\quad
\Cnorm[\kappa](t)\le\kmax.
\]

Let $t\ge0$ with $\widehat A[\kappa](t)\le1$ be given, and set
$x \coloneqq K(t)>0$.
Recall $B[\kappa]$ from \eqref{eq:discounted-income}.
By Lemma~\ref{lem:resource}, for every $h>0$,
\begin{equation}\label{eq:cor-production-resource-bound}
\Cnorm[\kappa](t)
\le\frac{1+\int_0^h B[\kappa](t,t+s)\,\d s}{E_\rho(h)}.
\end{equation}
We will choose $h$ differently according to whether $x\ge K_c$
or $x<K_c$.

First, we express discounted income in terms of the capital path.
Let $r \coloneqq f'(K)-\delta_K$.
By \eqref{eq:cor-production-recovery-identities},
$\rnorm=r-K'/K$.
Since $\hat y=\varphi(K)/K$, integration of $K'/K$ gives
\begin{equation}\label{eq:cor-production-discounting}
\begin{aligned}
xB[\kappa](t,t+s)
&=x\,\frac{\varphi(K(t+s))}{K(t+s)}
\frac{K(t+s)}{K(t)}
\exp(-\int_t^{t+s}r(v)\,\d v)\\
&=\varphi(K(t+s))
\exp(-\int_0^s[f'(K(t+u))-\delta_K]\,\d u).
\end{aligned}
\end{equation}
Below, we use that $\varphi$ is nondecreasing. Indeed,
by \eqref{eq:ex-production-technology},
$$
\varphi'(u)=-uf''(u)\ge0,\qquad u>0.
$$

\smallskip
\noindent\emph{Case $x\ge K_c$.}
Since $f'>0$, the rate in the exponential above is bounded below
by $-\delta_K$.
By \eqref{eq:cor-production-bounds},
$K(t+s)\le K^\star$. Monotonicity of $\varphi$ therefore gives
$\varphi(K(t+s))\le\varphi(K^\star)$.
Combining these bounds with \eqref{eq:cor-production-discounting}
and $x\ge K_c$ yields
\[
B[\kappa](t,t+s)
\le\frac{\varphi(K^\star)}x e^{\delta_Ks}
\le\frac{\varphi(K^\star)}{K_c}e^{\delta_Ks},
\qquad s\ge0.
\]
Using \eqref{eq:cor-production-resource-bound} with $h=1$,
together with \eqref{eq:cor-production-cap}, gives
\[
\Cnorm[\kappa](t)
\le\frac{1+\varphi(K^\star)E_{-\delta_K}(1)/K_c}{E_\rho(1)}
\le\kmax.
\]

\smallskip
\noindent\emph{Case $K_\star\le x<K_c$.}
Define an auxiliary capital path $K_1$ by
\begin{equation}\label{eq:cor-production-comparison-capital}
(K_1)'(s)=b(K_1(s)),\qquad K_1(0)=x,
\end{equation}
until it reaches $K_b$.
Since $b$ is continuous and strictly positive on $[x,K_b]$,
this path is strictly increasing and reaches $K_b$ in the finite time
\begin{equation}\label{eq:cor-production-comparison-time}
h_x \coloneqq \int_x^{K_b}\frac{\d u}{b(u)}<\infty,
\qquad h_x\ge\frac{K_b}{b(K_b)}.
\end{equation}
Here, the lower bound uses $x<K_c$ and
\eqref{eq:cor-production-threshold}.
In particular, $K_1(h_x)=K_b$ and
$K_1(s)\in[x,K_b]$ for $0\le s\le h_x$.
Since $\kappa\ge\rho$, the actual capital equation satisfies
\[
K'(t+s)
=b(K(t+s))-(\kappa(t+s)-\rho)K(t+s)
\le b(K(t+s)).
\]
The two paths $K$ and $K_1$ start from the same value,
$K(t)=K_1(0)=x$. Comparison with
\eqref{eq:cor-production-comparison-capital} therefore shows
\[
K(t+s)\le K_1(s),\qquad 0\le s\le h_x.
\]
For $0\le s\le h_x$, set
$$
\beta^\star(s) \coloneqq 
\exp(-\int_0^s[f'(K_1(u))-\delta_K]\,\d u).
$$
Since $f'$ is nonincreasing, the previous display implies
$f'(K(t+u))\ge f'(K_1(u))$ for $0\le u\le h_x$.
Therefore, the exponential in \eqref{eq:cor-production-discounting}
is at most $\beta^\star(s)$.
Together with monotonicity of $\varphi$, this yields
\begin{equation}\label{eq:cor-production-income-comparison}
xB[\kappa](t,t+s)
\le\beta^\star(s)\varphi(K_1(s)),\qquad 0\le s\le h_x.
\end{equation}

We next derive
$$
x+\int_0^{h_x}\beta^\star(s)\varphi(K_1(s))\,\mathrm ds
\le [f(x)-\delta_Kx]E_\rho(h_x).
$$
As we show below, this will imply $\widehat C[\kappa](t)\le g(x)-\delta_K$. Since $K_1(s)\in[x,K_b]$ and $b>0$ on this interval,
we may differentiate $\log b(K_1(s))$.
Using \eqref{eq:cor-production-comparison-capital},
$$
\frac{\d}{\d s}\log b(K_1(s))
=b'(K_1(s))
=f'(K_1(s))-\delta_K-\rho.
$$
Integrating from $0$ to $s$ and using $K_1(0)=x$,
\begin{equation}\label{eq:cor-production-comparison-discount}
\beta^\star(s)=e^{-\rho s}\frac{b(x)}{b(K_1(s))},
{\qquad 0\le s\le h_x}.
\end{equation}
Furthermore,
\[
\frac{\d}{\d s}\frac{K_1(s)}{b(K_1(s))}
=1-\frac{K_1(s)b'(K_1(s))}{b(K_1(s))}.
\]
Integrating from $0$ to $h_x$ and using $K_1(h_x)=K_b$
and \eqref{eq:cor-production-comparison-time} yields
\[
\int_0^{h_x}\frac{K_1(s)b'(K_1(s))}{b(K_1(s))}\,\d s
=h_x-\frac{K_b}{b(K_b)}+\frac{x}{b(x)}
\ge\frac{x}{b(x)}.
\]
By our choice of $K_b$, this integrand is nonnegative.
Since $e^{-\rho s}\ge e^{-\rho h_x}$ for $0\le s\le h_x$,
the preceding inequality implies
$$
\int_0^{h_x}e^{-\rho s}
\frac{K_1(s)b'(K_1(s))}{b(K_1(s))}\,\d s
\ge e^{-\rho h_x}\frac{x}{b(x)}.
$$
The definitions of $\varphi$ and $b$ give
$\varphi(u)=b(u)-ub'(u)$ for $u>0$.
Using this identity, \eqref{eq:cor-production-comparison-discount},
and the preceding lower bound, we conclude that
\begin{align*}
x+\int_0^{h_x}\beta^\star(s)\varphi(K_1(s))\,\d s&=x+b(x)E_\rho(h_x)
-b(x)\int_0^{h_x}e^{-\rho s}
\frac{K_1(s)b'(K_1(s))}{b(K_1(s))}\,\d s\\
&\quad\le x(1-e^{-\rho h_x})+b(x)E_\rho(h_x)\\
&\quad=[b(x)+\rho x]E_\rho(h_x)
=[f(x)-\delta_Kx]E_\rho(h_x).
\end{align*}
Here $1-e^{-\rho h_x}=\rho E_\rho(h_x)$ by
\eqref{eq:exp-integral}.

Finally, combine \eqref{eq:cor-production-resource-bound}
with $h=h_x$, \eqref{eq:cor-production-income-comparison},
and the preceding estimate:
\[
\begin{aligned}
\Cnorm[\kappa](t)
&\le
\frac{x+\int_0^{h_x}xB[\kappa](t,t+s)\,\d s}
{xE_\rho(h_x)}\\
&\le
\frac{x+\int_0^{h_x}\beta^\star(s)\varphi(K_1(s))\,\d s}
{xE_\rho(h_x)}\\
&\le g(x)-\delta_K
\le g(K_\star)-\delta_K
=\kmax.
\end{aligned}
\]
The last inequality uses $x\ge K_\star$ and the fact that
$g$ is decreasing. The last equality follows from
\eqref{eq:cor-production-lower-bound}.

Since $\kappa\in\sD$ and $t\ge0$ with
$\widehat A[\kappa](t)\le1$ were arbitrary, these two cases prove
the stated consumption bound, and hence Assumption~\ref{asm:demand}.
All four assumptions of Theorem~\ref{thm:exist} hold, so the claim follows.

\appendix

\section{Proof of Proposition~\ref{prop:smooth}}\label{app:smooth}

Let $\mathcal{S} \coloneqq \{ 1, \ldots, N \}$, and let $I$ be the Markov chain with generator $Q$ from Section~\ref{sec:model}. We write $\lambda_i \coloneqq - Q_{ii}$ and $\Lambda \coloneqq \max_{i \in \mathcal{S}} \lambda_i$ as in \eqref{eq:chain-rates}. Let $\rho > 0$ be the discount rate from Section~\ref{sec:model}, $0 < z^1 < \cdots < z^N$ the income levels, and $z_* \coloneqq z^N / z^1$ as in \eqref{eq:chain-rates}. A locally Lipschitz function $\chi \colon [0, \infty) \to (0, \infty)$ is called \emph{admissible} if $R_\chi \coloneqq \norm{\chi' / \chi}_{L^\infty} < \infty$. For a fixed admissible $\chi$, we call $Y_i(s) \coloneqq z^i \chi(s)$ for $s \geq 0$ the \emph{income} in state $i$.

For $t \geq 0$ and $i \in \mathcal{S}$, we write $\mathbb{P}_{t,i}$ for the law of the chain restarted at date $t$ in state $i$ on the space $\Omega_t$ of right-continuous step functions $\omega \colon [t,\infty) \to \mathcal{S}$ with finitely many jumps on bounded intervals, and we write $\mathbb{E}_{t, i}$ for the expectation with respect to $\mathbb{P}_{t,i}$. For $\omega \in \Omega_t$ and $s \geq t$, we write $I_s(\omega) \coloneqq \omega(s)$, and we let $(\sF_s)_{s \geq t}$ denote the completed, right-continuous natural filtration of $I$ under $\mathbb{P}_{t,i}$. For the next definitions, we fix $(t,a,i) \in [0,\infty)^2 \times \mathcal{S}$. 
\begin{Def}
	A \emph{control} is a progressively measurable process $c \colon [t,\infty) \times \Omega_t \to \R$ that is positive $\d s \otimes \d \mathbb{P}_{t, i}$-almost everywhere and almost surely locally integrable in time. Its \emph{wealth process} is
	\begin{equation}\label{eq:app-budget}
		a^c_s \coloneqq a + \int_t^s ( Y_{I_r}(r) - c_r ) \, \d r
	\end{equation}
	for $s \geq t$. We call $c$ a \emph{feasible control} if, almost surely, $a^c_s \geq 0$ for every $s \geq t$. We denote the set of all feasible controls by $\cA(t, a, i)$ and identify controls that agree $\d s \otimes \d \mathbb{P}_{t, i}$-almost everywhere.
\end{Def}
\begin{Def}
	The \emph{expected discounted utility} of $c \in \cA(t, a, i)$ and the \emph{value function} are defined as
	\begin{equation}\label{eq:app-value}
		J_{t, a, i}(c) \coloneqq \mathbb{E}_{t, i} \!\left[ \int_t^\infty e^{-\rho(s - t)} \log c_s \, \d s \right]
		\qquad \text{and} \qquad
		v_i(t, a) \coloneqq v_i[\chi](t,a) = \sup_{c \in \cA(t, a, i)} J_{t, a, i}(c),
	\end{equation}
	where $v_i[\chi]$ is the value in \eqref{eq:prop-smooth-problem}.
\end{Def}
\begin{Def}
	A feasible control $c^*$ is called an \emph{optimal control} if $J_{t, a, i}(c^*) = v_i(t, a)$. A \emph{feedback} is a family of Borel functions $c_i \colon [0, \infty)^2 \to (0, \infty)$, indexed by $i \in \mathcal{S}$. A feasible control $c$ with wealth process $a^c$ \emph{follows} the feedback $(c_i)_{i \in \mathcal{S}}$ if $c_s = c_{I_s}(s, a_s^c)$ for $\d s \otimes \d \mathbb{P}_{t, i}$-almost every $(s, \omega)$.
\end{Def}
We write $c(s), a(s)$ for deterministic functions and $c_s, a_s$ for processes. Let $\one \coloneqq (1 , \ldots, 1)^{\mathsf T} \in \R^N$ and recall $E_\delta$ from \eqref{eq:exp-integral}.

\subsection{Basic properties of the value function}
In the auxiliary household problem, we keep the chain $I$ fixed and allow the positive income levels $0 < z^1 \leq \cdots \leq z^N$ to coincide. For an admissible $\chi$, let $Y = (Y_i)_{i \in \mathcal{S}}$ with $Y_i = z^i \chi$. We also call $Y$ an \emph{income}. Furthermore, we write $v_i^Y$ for the corresponding value function in \eqref{eq:app-value} and $v = v^Y$ when $Y$ is fixed. Set
\begin{equation}\label{eq:app-income}
	f(s) \coloneqq \min_{i \in \mathcal{S}} Y_i(s) = z^1 \chi(s)
	\qquad \text{and} \qquad
	q \coloneqq \frac{z^N}{z^1},
\end{equation}
and write $R \coloneqq R_\chi$. Then, $f \leq Y_i \leq q f$ for any $i \in \mathcal{S}$. Since each $g \in \{ f, Y_1, \ldots, Y_N \}$ is a positive multiple of $f$, we have $|g'| \leq Rg$ almost everywhere, and $\log g$ is Lipschitz with constant $R$, that is
\begin{equation}\label{eq:app-growth}
	e^{-R |s - t|} g(t) \leq g(s) \leq e^{R |s - t|} g(t)
\end{equation}
for $s, t \geq 0$.
\begin{Lem}\label{lem:app-resources}
	Let $y \colon [t, \infty) \to [0, \infty)$ be measurable with $y \leq q f$, let $c$ be positive and locally integrable, and assume that $a(s) \coloneqq a + \int_t^s (y(r) - c(r))\, \d r \geq 0$ for $s \geq t$. Writing $\log^+ x \coloneqq \max \{ \log x, 0 \}$, we have
    \begin{equation}\label{eq:app-logplus}
		\int_t^\infty e^{-\rho(s - t)} \log^+ c(s) \, \d s \leq \frac{R}{\rho^2} + \frac{1}{\rho} \log(1 + \rho a + q f(t)).
	\end{equation}
	In particular, the bound holds almost surely for every feasible control.
\end{Lem}
\begin{proof}
	Since $a' = y - c$ and $a(\cdot) \geq 0$, integration by parts, the assumption that $y \leq qf$, and \eqref{eq:app-growth} give
	\begin{align}
		\int_t^\infty e^{-(\rho + R)(s - t)} c(s)\, \d s & \leq a + \int_t^\infty e^{-(\rho + R)(s - t)} y(s)\, \d s \notag \\
		& \leq a + \frac{q f(t)}{\rho}. \label{eq:app-discounted-budget}
	\end{align}
	Next, since
    \[
        \log^+ c(s) \leq \log(1 + c(s)) \leq R(s - t) + \log (1 + e^{-R(s - t)} c(s)),
    \]
    Jensen's inequality for the probability measure $\rho e^{-\rho(s - t)}\, \d s$ and \eqref{eq:app-discounted-budget} give \eqref{eq:app-logplus}.
\end{proof}
\begin{Lem}\label{lem:app-value-bounds}
    The value function is finite and it satisfies
	\begin{equation}
		\frac{\log f(t)}{\rho} - \frac{R}{\rho^2} 
		\leq 
		v_i(t, a) 
		\leq 
		\frac{R}{\rho^2} + \frac{1}{\rho} \log(1 + \rho a + q f(t)) \label{eq:app-value-bounds}
	\end{equation}
	for all $i \in \mathcal{S}$ and $t, a \geq 0$. Furthermore, for every $i \in \mathcal{S}$ and $t \geq 0$, the function $v_i(t, \cdot)$ is nondecreasing and concave.
\end{Lem}

\begin{proof}
	The upper bound follows directly from \eqref{eq:app-logplus}. The lower bound follows from the fact that the feasible control $c_s = Y_{I_s}(s)$ satisfies $\log c_s \geq \log f(t) - R(s - t)$ by \eqref{eq:app-growth}.
		
	Next, we fix $i \in \mathcal{S}$ and $t \geq 0$. One can directly see that for $a \leq b$ we have $\mathcal{A}(t,a,i) \subseteq \mathcal{A}(t,b,i)$. Thus, $v_i(t, \cdot)$ is nondecreasing. For concavity, let $\theta \in [0, 1]$, and let $c^1, c^2$ be two feasible controls starting from $a$ and $b$, respectively, with wealth processes $a^1, a^2$. From $\theta a + (1 - \theta) b$, the wealth process of $\theta c^1 + (1 - \theta)c^2$ is $\theta a^1 + (1 - \theta)a^2 \geq 0$ by \eqref{eq:app-budget}. Thus, $\theta c^1 + (1 - \theta)c^2$ is feasible, and concavity of $\log$ and taking suprema give concavity of $v_i(t, \cdot)$.
\end{proof}
\begin{Lem}\label{lem:app-exchange}
	Let $t_0 \geq 0$, and let $Y^\pm$ be incomes satisfying $Y_i^+ \geq Y_i^-$ on $[t_0, \infty)$ for all $i \in \mathcal{S}$. Then,
    \[
        a \mapsto v_i^{Y^+}(t, a) - v_i^{Y^-}(t, a)
    \]
    is nonincreasing for every $i \in \mathcal{S}$ and $t \geq t_0$.
\end{Lem}
\begin{proof}
	Fix $i \in \mathcal{S}$, $t \geq t_0$, $a \geq 0$, and $h > 0$. Let $\varepsilon > 0$ and let $c^+$ be an $\varepsilon$-optimal control under the income $Y^+$ with initial wealth $a + h$ with wealth process $a^+$, and let $c^-$ be an $\varepsilon$-optimal control under the income $Y^-$ with initial wealth $a$ with wealth process $a^-$. Define for $s \geq t$
    \[
        H_s^\pm \coloneqq \int_t^s c_r^\pm\, \d r,
    \]
    and
	\[
	   \widehat H_s^+ \coloneqq \max\{ H_s^+ - h, H_s^- \}
	   \qquad \text{and} \qquad
	   \widehat H_s^- \coloneqq \min\{ H_s^+, H_s^- + h \}.
	\]
	These processes are adapted, locally absolutely continuous, and start at zero. Define the progressively measurable processes
	\begin{equation*}
		(\widehat c_s^+, \widehat c_s^-)
        \coloneqq
		\begin{cases}
			(c_s^+, c_s^-) &\quad \text{if } H_s^+ \geq H_s^- + h,\\
			(c_s^-, c_s^+) &\quad \text{if } H_s^+ < H_s^- + h.
		\end{cases}
	\end{equation*}
	Since $c^+ = c^-$ almost everywhere on the level set $\{ H^+ = H^- + h \}$, we have $\widehat H_s^\pm = \int_t^s \widehat c_r^\pm \, \d r$. In particular, the two controls are positive and locally integrable, and
	\begin{equation}\label{eq:app-exchange-logs}
		\log \widehat c_s^+ + \log \widehat c_s^- = \log c_s^+ + \log c_s^-.
	\end{equation}
	Under the income $Y^+$, the wealth process of $\widehat c^+$ starting from initial wealth $a$ satisfies
	\begin{align*}
		\widehat a_s^+ 
        &=
        a + \int_t^s Y_{I_r}^+(r) \, \d r - \widehat{H}^+_s
		\\
        &=
		\min\!\left\{ a_s^+,\, a_s^- + \int_t^s \big(Y^+_{I_r}(r) - Y^-_{I_r}(r)\big)\, \d r \right\}
		\geq 
		0,
	\end{align*}
    where we used the definitions of $\widehat{H}^+$ and $a^\pm$ for the second equality, and that $a^{\pm} \geq 0$ and $Y^+ \geq Y^-$ for the inequality. Similarly, under the income $Y^-$, the wealth process of $\widehat c^-$ starting from initial wealth $a + h$ satisfies $\widehat a_s^- \geq a_s^- \geq 0$, since $\widehat H_s^- \leq H_s^- + h$. Thus both controls are feasible.

    By Lemma~\ref{lem:app-resources}, the expected utilities of the four feasible controls $\widehat c^+$, $\widehat c^-$, $c^+$ and $c^-$ are well defined in $[-\infty, \infty)$. Hence, integrating \eqref{eq:app-exchange-logs} and taking expectations gives
	\[
	   J_{t, a, i}(\widehat c^+) + J_{t, a + h, i}(\widehat c^-) = J_{t, a + h, i}(c^+) + J_{t, a, i}(c^-).
	\]
	Since $\widehat c^+$ is feasible under the income $Y^+$ with initial wealth $a$, and $\widehat c^-$ is feasible under the income $Y^-$ with initial wealth $a + h$, the left hand side is at most $v_i^{Y^+}(t, a) + v_i^{Y^-}(t, a + h)$. By the $\varepsilon$-optimality of $c^+$ and $c^-$, the right hand side is at least $v_i^{Y^+}(t, a + h) + v_i^{Y^-}(t, a) - 2\varepsilon$. Letting $\varepsilon \downarrow 0$ and rearranging, we obtain
	\[
	   v_i^{Y^+}(t, a + h) - v_i^{Y^-}(t, a + h) \leq v_i^{Y^+}(t, a) - v_i^{Y^-}(t, a).
	\]
	Since $a \geq 0$ and $h > 0$ were arbitrary, this proves the claim.
\end{proof}
\begin{Lem}\label{lem:app-covariance}
    The following hold.
	\begin{enumerate}[(i)]
		\item Under the assumptions of Lemma~\ref{lem:app-exchange}, $v_i^{Y^+}(t, a) \geq v_i^{Y^-}(t, a)$ for all $i \in \mathcal{S}$, $t \geq t_0$, and $a \geq 0$.
		\item For an income $Y$, we have
		\begin{equation}\label{eq:app-value-symmetries}
			v_i^{bY}(t, a) = v_i^Y(t, a/b) + \frac{\log b}{\rho}
			\qquad \text{and} \qquad
			v_i^{Y(\cdot + h)}(t, a) = v_i^Y(t + h, a)
		\end{equation}
		for all $b > 0$, $h \geq 0$, $i \in \mathcal{S}$, and $t, a \geq 0$.
        \item For an income $Y$, the value function $v = v^Y$ satisfies
		\begin{equation}\label{eq:app-time-lipschitz}
			|v_i(t + h, a) - v_i(t, a)| \leq \frac{Rh}{\rho}
		\end{equation}
		for all $i \in \mathcal{S}$ and $t, a, h \geq 0$.
		\item For an income $Y$, the value function $v_i^{f \one}$ does not depend on $i \in \mathcal{S}$, and $v = v^Y$ satisfies
		\begin{equation}\label{eq:app-value-state-bound}
			|v_i(t, a) - v_j(t, a)| \leq \frac{\log q}{\rho}
		\end{equation}
		for all $i, j \in \mathcal{S}$ and $t, a \geq 0$.
	\end{enumerate}
\end{Lem}

\begin{proof}
	For (i), we note that every control that is feasible for $Y^-$ is also feasible for $Y^+$, so $v_i^{Y^+}(t, a) \geq v_i^{Y^-}(t, a)$. 
    
    For the first identity in (ii), the map $c \mapsto b c$ is a bijection from the feasible controls under $Y$ with initial wealth $a/b$ onto those under $bY$ with initial wealth $a$. It multiplies the wealth process by $b$ and adds $\log b/\rho$ to the expected utility. The second identity follows by shifting time by $h$, since the chain restarted at date $t + h$ in state $i$ has the same law as the chain restarted at date $t$ in state $i$, shifted by $h$. We leave the details to the reader.

    For (iii), fix $i \in \mathcal{S}$ and $t, a, h \geq 0$. By \eqref{eq:app-growth}, we have $e^{-Rh} Y_j \leq Y_j(\cdot + h) \leq e^{Rh} Y_j$ for all $j \in \mathcal{S}$. Hence, using (i) with $t_0 = 0$ and both identities in (ii), we obtain
	\begin{align*}
		v_i(t, a e^{Rh}) - \frac{Rh}{\rho}
		= v_i^{e^{-Rh} Y}(t, a)
		& \leq v_i^{Y(\cdot + h)}(t, a)
		= v_i(t + h, a) \\
		& \leq v_i^{e^{Rh} Y}(t, a)
		= v_i(t, a e^{-Rh}) + \frac{Rh}{\rho}.
	\end{align*}
	Since $v_i(t, \cdot)$ is nondecreasing by Lemma~\ref{lem:app-value-bounds}, the left hand side is at least $v_i(t, a) - Rh/\rho$ and the right hand side is at most $v_i(t, a) + Rh/\rho$. This proves \eqref{eq:app-time-lipschitz}.

	For (iv), first consider the income $f \one$, so that the income at date $s$ equals $f(s)$ in every state. Let $w(t, a)$ be the supremum of $\int_t^\infty e^{-\rho(s - t)} \log c(s)\, \d s$ over all deterministic, locally integrable functions $c$ that are positive almost everywhere and satisfy $a + \int_t^s (f(r) - c(r))\, \d r \geq 0$ for $s \geq t$. Every such $c$ is a feasible control under $f \one$ in every state, and its expected utility equals this integral. Conversely, let $c$ be a feasible control under $f \one$ in state $i$. For almost every $\omega$, the path $s \mapsto c_s(\omega)$ is such a function, so $\int_t^\infty e^{-\rho(s - t)} \log c_s(\omega)\, \d s \leq w(t, a)$. Taking expectations gives $J_{t, a, i}(c) \leq w(t, a)$. Hence $v_i^{f \one}(t, a) = w(t, a)$ for every $i \in \mathcal{S}$. Next, since $f \leq Y_j \leq q f $ for all $j \in \mathcal{S}$, (i), (ii) and Lemma~\ref{lem:app-value-bounds} give
	\begin{align*}
		v_i^{f \one}(t, a)
		\leq v_i(t, a)
		&\leq v_i^{q f \one}(t, a)\\
		&= v_i^{f \one}(t, a/q) + \frac{\log q}{\rho}\\
		& \leq v_i^{f \one}(t, a) + \frac{\log q}{\rho}.
	\end{align*}
	Since $v_i^{f \one}$ does not depend on $i$, this proves \eqref{eq:app-value-state-bound}.
\end{proof}
\begin{Lem}[Lipschitz continuity]\label{lem:app-boundary}
    For every $T < \infty$, there is $K_T < \infty$ such that
	\begin{equation}\label{eq:app-wealth-bd}
	   0 \leq v_i(t, b) - v_i(t, a) \leq K_T(b - a)
	\end{equation}
	for all $i \in \mathcal{S}$, $t \in [0, T]$, and $0 \leq a < b$. Furthermore, each $v_i$ is jointly locally Lipschitz on $[0,\infty)^2$.
\end{Lem}
\begin{proof}
	Fix $T > 0$, $t \in [0, T]$, $i \in \mathcal{S}$, $0 < h \leq 1$, and $\varepsilon > 0$. Set
	\[
		x_h \coloneqq \frac{1}{2} \int_t^{t + h} f(s)\, \d s,
	\]
	and for each $j \in \mathcal{S}$, let $c^j$ be an $\varepsilon$-optimal control at date $t + h$ in state $j$ with initial wealth $x_h$. Define the control
	\[
		c_s(\omega) \coloneqq
		\begin{cases}
			\frac{1}{2} Y_{I_s(\omega)}(s) &\quad \text{if } s < t + h,\\
			c_s^k(\omega|_{[t + h, \infty)}) &\quad \text{if } s \geq t + h,
		\end{cases}
	\]
	for $s \geq t$ and $\omega \in \Omega_t$, where $k \coloneqq I_{t + h}(\omega)$ and $\omega|_{[t + h, \infty)} \in \Omega_{t + h}$ denotes the restriction of $\omega$ to $[t + h, \infty)$. By \eqref{eq:app-budget} with initial wealth $a = 0$, and since $Y_j \geq f$ for all $j \in \mathcal{S}$, its wealth process satisfies
	\[
		a^c_{t + h} = \frac{1}{2} \int_t^{t + h} Y_{I_s}(s)\, \d s \geq x_h.
	\]
	For each $j \in \mathcal{S}$ and $s \geq t + h$, we have, on $\{ I_{t + h} = j \}$,
	\[
		a^c_s = a^c_{t + h} + \int_{t + h}^s \big(Y_{I_r}(r) - c_r\big)\, \d r \geq x_h + \int_{t + h}^s \big(Y_{I_r}(r) - c_r\big)\, \d r \geq 0,
	\]
	where the last inequality holds since $c^j$ is feasible with initial wealth $x_h$. Since also $a^c_s \geq 0$ for $s < t + h$, we obtain that the control $c$ is feasible. By the Markov property, conditional on $\{ I_{t + h} = j \}$, the restricted path $\omega|_{[t + h, \infty)}$ has law $\mathbb{P}_{t + h, j}$. Thus, the expected utility of $c$ after $t + h$ satisfies
	\begin{align*}
		\mathbb{E}_{t, i} \!\left[ \int_{t + h}^\infty e^{-\rho(s - t)} \log c_s\, \d s \right]
		&= e^{-\rho h} \sum_{j \in \mathcal{S}} \mathbb{P}_{t, i}(I_{t + h} = j)\, J_{t + h, x_h, j}(c^j) \\
		&\geq e^{-\rho h} \big( \mathbb{E}_{t, i} \!\left[ v_{I_{t + h}}(t + h, x_h) \right] - \varepsilon \big),
	\end{align*}
	where the inequality holds since each $c^j$ is $\varepsilon$-optimal. Since $v_i(t, 0) \geq J_{t, 0, i}(c)$, splitting the integral in $J_{t, 0, i}(c)$ at $t + h$ and letting $\varepsilon \downarrow 0$, we obtain
	\[
		v_i(t, 0) \geq \mathbb{E}_{t, i} \! \left[ \int_t^{t + h} e^{-\rho(s - t)} \log(\frac{Y_{I_s}(s)}{2})\, \d s \right] + e^{-\rho h}\,\mathbb{E}_{t, i} \! \left[ v_{I_{t + h}}(t + h, x_h) \right].
	\]
	By \eqref{eq:app-growth}, the first term on the right hand side is bounded from below by $-Kh$, uniformly in $t \in [0, T]$, $h \in (0, 1]$ and $i \in \mathcal{S}$. Moreover, $I_{t + h} \neq i$ requires at least one transition in $(t, t + h]$, so that
	\[
		\mathbb{P}_{t, i}(I_{t + h} \neq i) \leq 1 - e^{-\lambda_i h} \leq \lambda_i h \leq \Lambda h.
	\]
	Together with \eqref{eq:app-value-state-bound}, this gives
	\[
		\mathbb{E}_{t, i} \! \left[ v_{I_{t + h}}(t + h, x_h) \right] \geq v_i(t + h, x_h) - \frac{\Lambda\log q}{\rho} h.
	\]
	Combining the above inequalities with \eqref{eq:app-time-lipschitz} yields
	\[
		v_i(t, 0) \geq - Kh + e^{-\rho h} \big(v_i(t, x_h) - K'h\big),
	\]
    where $K' \coloneqq (R + \Lambda \log q)/\rho$.
	Rearranging and using $e^{\rho h} - 1 \leq \rho h e^{\rho} $ for $h \in (0, 1]$, we obtain
	\begin{align*}
		0 \leq v_i(t, x_h) - v_i(t, 0)
		& \leq (e^{\rho h} - 1)\, v_i(t, 0) + (K e^{\rho h} + K') h \\
		& \leq \big(\rho e^{\rho} |v_i(t, 0)| + K e^{\rho} + K'\big) h,
	\end{align*}
	where the first inequality holds since $v_i(t, \cdot)$ is nondecreasing. By \eqref{eq:app-value-bounds}, $|v_i(t, 0)|$ is bounded for $t \in [0, T]$, so $0 \leq v_i(t, x_h) - v_i(t, 0) \leq K'' h$ with $K''$ independent of $t \in [0, T]$ and $h \in (0, 1]$. Moreover, $x_h \geq mh/2$ for $m \coloneqq \min_{[0, T + 1]} f > 0$.

	Next, for any $b > 0$, we choose $h$ small enough so that $x_h < b$. Since $v_i(t, \cdot)$ is nondecreasing and concave by Lemma~\ref{lem:app-value-bounds}, the bounds above give
	\begin{equation*}
		0 
		\leq \frac{v_i(t, b) - v_i(t, 0)}{b}
		\leq \frac{v_i(t, x_h) - v_i(t, 0)}{x_h}
		\leq \frac{2K''}{m}.
	\end{equation*}
	Finally, since $v_i(t, \cdot)$ is nondecreasing and concave we obtain for $0 \leq a < b$ that
	\[
		0 \leq v_i(t, b) - v_i(t, a) \leq \frac{b - a}{b}\big(v_i(t, b) - v_i(t, 0)\big).
	\]
	Combining the two inequalities proves \eqref{eq:app-wealth-bd}. Together with \eqref{eq:app-time-lipschitz}, we obtain the joint local Lipschitz continuity. This concludes the proof.
\end{proof}
%
\subsection{Differentiability of the value function in wealth}
We now show that $\partial_a v_i(t, a)$ exists, is positive and finite, and is jointly continuous on $[0, \infty)^2$, where at $a = 0$, $\partial_a$ denotes the right derivative.
	
For $u \colon [0, \infty)^2 \to \R$ such that $u(t, \cdot)$ is concave, we define
\[
    \partial_a^+ u(t, a) \coloneqq \lim_{h \downarrow 0} \frac{u(t, a + h) - u(t, a)}{h}
\]
for $a \geq 0$, and
\[
    \partial_a^- u(t, a) \coloneqq \lim_{h \downarrow 0} \frac{u(t, a) - u(t, a - h)}{h}
\]
for $a > 0$. By concavity, these derivatives exist and are finite for $a > 0$, with
\begin{equation}
	\partial_a^- u(t, a) 
	\geq \partial_a^+ u(t, a) 
	\geq \partial_a^- u(t, b)
	\geq \partial_a^+ u(t, b) \label{eq:app-slopes}
\end{equation}
for $0 < a < b$. At $a = 0$, the right derivative $\partial_a^+ u(t, 0) \in (-\infty, \infty]$ exists and we have $\partial_a^+ u(t, 0) \geq \partial_a^- u(t, b)$ for $b > 0$. For $u = v_i$, Lemma~\ref{lem:app-boundary} implies that $\partial_a^+ v_i(t, 0) < \infty$.

Next, we define
\[
    F_{i, t, a}(s) \coloneqq a + \int_t^s Y_i(r)\, \d r
\]
for $s \geq t$.
\begin{Lem}\label{lem:app-cash}
	For an income $Y$, the value function $v = v^Y$ satisfies
	\begin{equation}\label{eq:app-cash}
        v_i(t, a + \varepsilon) - v_i(t, a) \geq E_{\rho + \Lambda}(h) \log(1 + \frac{\varepsilon}{F_{i, t, a}(t + h)})
	\end{equation}
	for every $i \in \mathcal{S}$, $t, a \geq 0$, and $h, \varepsilon > 0$. Consequently, we have
    $\partial_a^+ v_i(t, a) > 0$ for every $a \geq 0$, and $\partial_a^+ v_i(t, 0) \geq 1/Y_i(t)$.
\end{Lem}
\begin{proof}
	Fix $i,t,a,h$ and $\varepsilon$ as in the statement. For $\delta > 0$, let $c \in \mathcal{A}(t,a,i)$ be a $\delta$-optimal control, and let
	\[
        \sigma \coloneqq \inf\{ s > t:I_s \neq i \}
        \qquad \text{and} \qquad
        F \coloneqq F_{i, t, a}(t + h).
	\]
	Define
    \[
    	\widehat c_s \coloneqq
    	\begin{cases}
    		\left( 1 + \frac{\varepsilon}{F} \right) c_s &\quad \text{if } s < \sigma \wedge (t + h),\\
    		c_s &\quad \text{if } s \geq \sigma \wedge (t + h),
    	\end{cases}
    \]
    for $s \geq t$. We claim that $\widehat{c} \in \cA(t, a + \varepsilon, i)$. Indeed, since $\sigma$ is a stopping time, $\widehat c$ is again a control.
    Since $I_r = i$ for $t \leq r < \sigma$, we obtain
    \[
    	\int_t^{s \wedge \sigma \wedge (t + h)} c_r\, \d r
    	= F_{i, t, a}(s \wedge \sigma \wedge (t + h)) - a^c_{s \wedge \sigma \wedge (t + h)}
    	\leq F
    \]
    for $s \geq t$, where the inequality holds since $a^c \geq 0$ and $F_{i, t, a}$ is nondecreasing. Thus, the wealth process of $\widehat c$ with initial wealth $a + \varepsilon$ satisfies
    \[
    	\widehat a_s
    	= a + \varepsilon + \int_t^s (Y_{I_r}(r) - \widehat c_r)\, \d r
    	= a^c_s + \varepsilon - \frac{\varepsilon}{F} \int_t^{s \wedge \sigma \wedge (t + h)} c_r\, \d r
    	\geq a^c_s
    	\geq 0
    \]
    for $s \geq t$, so $\widehat c$ is feasible.
	Next, since $\mathbb{P}_{t, i}(\sigma > s) = e^{-\lambda_i (s - t)}$ for $s \geq t$, Fubini's theorem gives
    \[
    	\mathbb{E}_{t, i} \!\left[ \int_t^{\sigma \wedge (t + h)} e^{-\rho(s - t)}\, \d s \right]
    	= \int_t^{t + h} e^{-\rho(s - t)}\, \mathbb{P}_{t, i}(\sigma > s)\, \d s
    	= E_{\rho + \lambda_i}(h).
    \]
    Since $\log \widehat c_s = \log c_s + \log(1 + \varepsilon/F)$ for $s < \sigma \wedge (t + h)$ and $\widehat c_s = c_s$ for $s \geq \sigma \wedge (t + h)$, we obtain
    \begin{align*}
    	v_i(t, a + \varepsilon)
    	\geq J_{t, a + \varepsilon, i}(\widehat c)
    	&= J_{t, a, i}(c) + E_{\rho + \lambda_i}(h) \log(1 + \frac{\varepsilon}{F}) \\
    	&\geq v_i(t, a) - \delta + E_{\rho + \Lambda}(h) \log(1 + \frac{\varepsilon}{F}),
    \end{align*}
    where the last inequality holds since $J_{t, a, i}(c) \geq v_i(t, a) - \delta$ by $\delta$-optimality of $c$, and since $\lambda_i \leq \Lambda$. Letting $\delta \downarrow 0$ proves \eqref{eq:app-cash}.
    
    Dividing \eqref{eq:app-cash} by $\varepsilon$ and letting $\varepsilon \downarrow 0$, we obtain
    \[
    	\partial_a^+ v_i(t, a) \geq \frac{E_{\rho + \Lambda}(h)}{F_{i, t, a}(t + h)} > 0.
    \]
    Finally, at $a = 0$ we have
    \[
    	\frac{E_{\rho + \Lambda}(h)}{F_{i, t, 0}(t + h)}
    	= \frac{\frac{1}{h} E_{\rho + \Lambda}(h)}{\frac{1}{h} \int_t^{t + h} Y_i(r)\, \d r}
    	\to \frac{1}{Y_i(t)}
    \]
    as $h \downarrow 0$, since $E_{\rho + \Lambda}(h)/h \to 1$ and $Y_i$ is continuous. Hence $\partial_a^+ v_i(t, 0) \geq 1/Y_i(t)$, which concludes the proof.
\end{proof}
\begin{Prop}\label{prop:app-regularity}
	Let $Y$ be an income and $v \coloneqq v^Y$. Then the following hold.
	\begin{enumerate}[(a)]
		\item For all $i \in \mathcal{S}$ and $t \geq 0$, we have $v_i(t, \cdot) \in C^1([0, \infty))$ and $0 < \partial_a v_i(t, a) < \infty$ for every $a \geq 0$, with the right derivative at $a = 0$. Moreover, the function
		\begin{equation}
			a \mapsto c_i(t, a) 
			\coloneqq c^Y_i(t, a) 
			\coloneqq \frac{1}{\partial_a v_i(t, a)} \label{eq:app-feedback}
		\end{equation}
		is nondecreasing.
		\item Let $Y^\pm$ be incomes satisfying $Y^+_i \geq Y^-_i$ on $[t, \infty)$ for all $i \in \mathcal{S}$. Then $c^{Y^+}_i(t, a) \geq c^{Y^-}_i(t, a)$ for all $i \in \mathcal{S}$ and $a \geq 0$. Furthermore, we have
		\begin{equation}\label{eq:app-feedback-symmetries}
			c^{bY}_i(t, a) = b\,c_i(t, a/b)
			\qquad \text{and} \qquad
			c^{Y(\cdot + h)}_i(t, a) = c_i(t + h, a)
		\end{equation}
		for every $b > 0$, $h \geq 0$, $i \in \mathcal{S}$, and $t, a \geq 0$.
		\item For every $i \in \mathcal{S}$, $s, t \geq 0$, and $a, \bar{a} > 0$, we have
		\begin{equation}\label{eq:app-modulus}
			|\log c_i(s, \bar{a}) - \log c_i(t, a)| \leq \max\big\{ R|s - t|, |\log(\bar{a}/a)| \big\}.
		\end{equation}
		At zero wealth we have $|\log c_i(s, 0) - \log c_i(t, 0)| \leq R|s - t|$. Furthermore, both $c_i$ and $\partial_a v_i$ are jointly continuous on $[0, \infty)^2$ and locally Lipschitz on $[0, \infty) \times (0, \infty)$.
		\item For every $i \in \mathcal{S}$ and $t, a \geq 0$, we have $c_i(t, a) \geq \rho a$.
		\item If $Y = f \one$, then $v_i = v_j$ and $c_i = c_j$ for all $i, j \in \mathcal{S}$.
		\item For all $i, j \in \mathcal{S}$ and $t, a \geq 0$, we have
		\begin{equation}
			c^{f \one}_i(t, a) 
			\leq c_i(t, a) 
			\leq q\,c^{f \one}_i(t, a/q)
			\leq q\,c^{f \one}_i(t, a) \label{eq:app-state-comparison}
		\end{equation}
		and
		\begin{equation}\label{eq:app-state-bounds}
			\frac{1}{q} \leq \frac{c_i(t, a)}{c_j(t, a)} \leq q.
		\end{equation}
		\item For all $i \in \mathcal{S}$ and $t \geq 0$, we have $0 < c_i(t, 0) \leq Y_i(t)$.
	\end{enumerate}
\end{Prop}
\begin{proof}
	\emph{Ad (a).} Fix $i \in \mathcal{S}$ and $t \geq0$. Lemma~\ref{lem:app-cash} gives $\partial_a^+ v_i(t, a) > 0$ for all $a \geq 0$, and Lemma~\ref{lem:app-boundary} gives $\partial_a^+ v_i(t, 0) < \infty$. By \eqref{eq:app-slopes}, $\partial_a^+ v_i(t, \cdot)$ is nonincreasing, and hence
	\begin{equation}\label{eq:app-p-bounds}
		0 < \partial_a^+ v_i(t, a) \leq \partial_a^+ v_i(t, 0) < \infty
	\end{equation}
	for all $a \geq 0$. Next, we fix $0 < x < y$ and let $b \coloneqq y/x$. Since $b Y_j \geq Y_j$ for all $j \in \mathcal{S}$, Lemma~\ref{lem:app-exchange} shows that $a \mapsto v^{bY}_i(t, a) - v_i(t, a)$ is nonincreasing and thus $\partial_a^+ v^{bY}_i(t, y) \leq \partial_a^+ v_i(t, y)$. On the other hand, the scaling relation \eqref{eq:app-value-symmetries} gives $\partial_a^+ v^{bY}_i(t, y) = b^{-1} \partial_a^+ v_i(t, y/b) = \frac{x}{y}\, \partial_a^+ v_i(t, x)$. Together with the monotonicity of $\partial_a^+ v_i(t, \cdot)$, this implies that
	\begin{equation}\label{eq:app-slope-ratio}
		\frac{x}{y}\, \partial_a^+ v_i(t, x) \leq \partial_a^+ v_i(t, y) \leq \partial_a^+ v_i(t, x)
	\end{equation}
	for all $0 < x < y$. By \eqref{eq:app-slope-ratio} and \eqref{eq:app-p-bounds}, we have
	\[
		0 \leq \partial_a^+ v_i(t, x) - \partial_a^+ v_i(t, y) \leq \frac{y - x}{y}\, \partial_a^+ v_i(t, 0)
	\]
	for all $0 < x < y$, so that 
    \[
        |\partial_a^+ v_i(t, x) - \partial_a^+ v_i(t, y)| \leq \frac{\partial_a^+ v_i(t, 0)}{\alpha} |x - y|
    \]
    for all $x, y \geq \alpha > 0$. Hence $\partial_a^+ v_i(t, \cdot)$ is locally Lipschitz continuous on $(0, \infty)$. Moreover, for $0 < h < a$, \eqref{eq:app-slopes} implies that 
    \[
        \partial_a^+ v_i(t, a - h) \geq \partial_a^- v_i(t, a) \geq \partial_a^+ v_i(t, a),
    \]
    and letting $h \downarrow 0$, continuity of $\partial_a^+ v_i(t, \cdot)$ gives $\partial_a^- v_i(t, a) = \partial_a^+ v_i(t, a)$. Thus, $v_i(t, \cdot) \in C^1((0, \infty))$.

	Since $\partial_a^+ v_i(t, \cdot)$ is nonincreasing and bounded by $\partial_a^+ v_i(t, 0)$, the limit $L \coloneqq \lim_{a \downarrow 0} \partial_a^+ v_i(t, a)$ exists. For $h > 0$, the mean value theorem gives $\xi_h \in (0, h)$ such that
	\[
		\frac{v_i(t, h) - v_i(t, 0)}{h} = \partial_a v_i(t, \xi_h).
	\]
	Letting $h \downarrow 0$, we obtain $\partial_a^+ v_i(t, 0) = L$, and hence $v_i(t, \cdot) \in C^1([0, \infty))$. Finally, $c_i(t, \cdot) = 1/\partial_a v_i(t, \cdot)$ is positive and nondecreasing.

	\emph{Ad (b).} Assume that $Y^+_i(s) \geq Y^-_i(s)$ for all $s \geq t$ and all $i \in \mathcal{S}$. By Lemma~\ref{lem:app-exchange}, the function $v^{Y^+}_i(t, \cdot) - v^{Y^-}_i(t, \cdot)$ is nonincreasing. By (a), we can differentiate in $a$ and obtain $0 < \partial_a v^{Y^+}_i(t, a) \leq \partial_a v^{Y^-}_i(t, a)$, which, after taking the inverse, implies the first part. Differentiating \eqref{eq:app-value-symmetries} in $a$ we obtain
	\[
		\partial_a v^{bY}_i(t, a) = b^{-1}\partial_a v_i(t, a/b)
		\qquad \text{and} \qquad
		\partial_a v^{Y(\cdot + h)}_i(t, a) = \partial_a v_i(t + h, a),
	\]
	which implies \eqref{eq:app-feedback-symmetries}.

	\emph{Ad (c).} Let $s\geq t \geq 0$ and $a, \bar{a} > 0$, and set $h \coloneqq s - t$ and $d \coloneqq \max\{ Rh, |\log(\bar{a}/a)| \}$. By \eqref{eq:app-growth} and since $d \geq Rh$, we have 
    \[
        e^{-d} Y_j \leq Y_j(\cdot + h) \leq e^d Y_j,
    \]
    for all $j \in \mathcal{S}$. Using (b), we obtain
	\begin{align*}
		e^{-d} c_i(t, \bar{a} e^d) 
		= c^{e^{-d} Y}_i(t, \bar{a})
		&\leq c^{Y(\cdot + h)}_i(t, \bar{a})\\
		&= c_i(s, \bar{a})\\
		& \leq c^{e^d Y}_i(t, \bar{a})
		= e^d c_i(t, \bar{a} e^{-d}).
	\end{align*}
	Since $\bar{a} e^{-d} \leq a \leq \bar{a} e^d$, monotonicity of $c_i(t, \cdot)$ implies that
    \[
        e^{-d} c_i(t, a) \leq c_i(s, \bar{a}) \leq e^d c_i(t, a),
    \]
    and taking logarithms proves \eqref{eq:app-modulus}. With $\bar{a} = a$, we obtain 
    \[
        |\log c_i(s, a) - \log c_i(t, a)| \leq R|s - t|.
    \]
    By (a), $c_i(s,\cdot)$ and $c_i(t,\cdot)$ are continuous on $[0,\infty)$ and thus the same estimate holds at $a = 0$. Hence, for all $a \geq 0$,
	\begin{equation*}
		e^{-R|s - t|} c_i(t, a) \leq c_i(s, a) \leq e^{R|s - t|} c_i(t, a),
	\end{equation*}
	which implies that $c_i(s, a) \to c_i(t, 0)$ as $(s, a) \to (t, 0)$. On $[0, \infty) \times (0, \infty)$, \eqref{eq:app-modulus} and the local Lipschitz continuity of $\log$ on $(0, \infty)$ show that $\log c_i$ is locally Lipschitz. Hence, $c_i = \exp(\log c_i)$ and $\partial_a v_i = \exp(-\log c_i)$ are locally Lipschitz, and both are jointly continuous on $[0, \infty)^2$.

	\emph{Ad (d).} Let $t, a \geq 0$ and $b \geq 1$. Since $b Y_j \geq Y_j$ for all $j \in \mathcal{S}$, Lemma~\ref{lem:app-covariance}(i),(ii) give
	\[
		v_i(t, a/b) + \frac{\log b}{\rho} = v^{bY}_i(t, a) \geq v_i(t, a),
	\]
	with equality at $b = 1$. Hence, the right derivative in $b$ at $b = 1$ of the left hand side, which equals $-a\,\partial_a v_i(t, a) + 1/\rho$ by (a), is nonnegative. Since $\partial_a v_i(t, a) > 0$, this gives $c_i(t, a) \geq \rho a$.

	\emph{Ad (e).} By Lemma~\ref{lem:app-covariance}(iv), $v_i = v_j$ for all $i, j \in \mathcal{S}$, which directly implies $c_i = c_j$.

	\emph{Ad (f).} Recall that $f \leq Y_i \leq q f$ for all $i \in \mathcal{S}$. By (b) and by the monotonicity from (a) and since $q \geq 1$, we obtain that
	\[
		c^{f \one}_i(t, a) \leq c_i(t, a)
		\leq c^{q f \one}_i(t, a)
		= q\,c^{f \one}_i(t, a/q)
		\leq q\,c^{f \one}_i(t, a).
	\]
	Since $c^{f \one}_i$ does not depend on $i$ by (e), this gives \eqref{eq:app-state-bounds}.

	\emph{Ad (g).} Lemma~\ref{lem:app-cash} gives $\partial_a v_i(t, 0) \geq 1/Y_i(t)$, and hence $0 < c_i(t, 0) \leq Y_i(t)$.
\end{proof}
%
\subsection{HJB equation and characteristics}
Let $Y$ be an income, $v = v^Y$, and let $c_i = 1/(\partial_a v_i)$ be as in \eqref{eq:app-feedback}. For $i \in \mathcal{S}$, set
\[
    \gamma_i \coloneqq \rho + \lambda_i
    \qquad \text{and} \qquad
    b_i(s, x) \coloneqq \sum_{j \neq i} Q_{ij} v_j(s, x).
\]
\begin{Lem}[Dynamic programming]
	We have
		\begin{equation}\label{eq:app-dpp}
			v_i(t, a) = \sup_c \Big\{ \int_t^u e^{-\gamma_i(s - t)}\big[\log c(s) + b_i(s, a(s))\big]\, \d s + e^{-\gamma_i(u - t)} v_i(u, a(u)) \Big\}
		\end{equation}
		for all $i \in \mathcal{S}$, $0 \leq t < u$, and $a \geq 0$. The supremum is taken over all \emph{deterministic feasible controls} on $[t, u]$, that is, all integrable functions $c$ on $[t, u]$ that are positive almost everywhere and whose \emph{wealth path} $a(s) \coloneqq a + \int_t^s (Y_i(r) - c(r))\, \d r$ is nonnegative for every $s \in [t, u]$.
\end{Lem}
\begin{Prop}[HJB equation]\label{prop:app-hjb}
	Let $Y$ be an income and $v = v^Y$. Then $v \in C^1([0, \infty)^2;\R^N)$ and
	\begin{equation}\label{eq:app-hjb}
		\rho v_i(t, a) = \partial_t v_i(t, a) + (Qv)_i(t, a) + Y_i(t)\,\partial_a v_i(t, a) - 1 - \log \partial_a v_i(t, a)
	\end{equation}
	for all $i \in \mathcal{S}$ and $t, a \geq 0$, where $\partial_t$ at $t = 0$ and $\partial_a$ at $a = 0$ denote the right derivatives.
\end{Prop}
\begin{proof}
	Fix $i \in \mathcal{S}$, $t, a \geq 0$, and $h > 0$. We first prove a lower bound on the difference quotients of $v_i$ in time. Let $p \coloneqq \partial_a v_i(t + h, a) > 0$, with the right derivative at $a = 0$. By concavity, for every deterministic feasible control $c$ on $[t,t+h]$ we have
	\[
		v_i(t + h, a(t + h)) \leq v_i(t + h, a) + p \int_t^{t + h} (Y_i(s) - c(s))\, \d s.
	\]
	Set $p_h(s) \coloneqq p e^{-\gamma_i(t + h - s)}$ for $s \in [t, t + h]$. Then the expression inside the supremum in \eqref{eq:app-dpp} with $u = t + h$ is bounded from above by
	\[
		e^{-\gamma_i h} v_i(t + h, a) + \int_t^{t + h} e^{-\gamma_i(s - t)} \big[\log c(s) - p_h(s) c(s) + b_i(s, a(s)) + p_h(s) Y_i(s)\big]\, \d s.
	\]
	Since $\log x \leq x-1$ for $x>0$, we have
	\[
		\log c(s) - p_h(s) c(s) \leq - 1 - \log p_h(s).
	\]
	Moreover, since $c > 0$, we have $a(s) \leq F_{i, t, a}(s)$. Since $Q_{ij} \geq 0$ for $j \neq i$ and each $v_j(s, \cdot)$ is nondecreasing by Lemma~\ref{lem:app-value-bounds}, it follows that
    \[
    	b_i(s, a(s)) \leq b_i(s, F_{i, t, a}(s)).
    \]
    Since these bounds are independent of $c$, taking the supremum over $c$ and rearranging, we obtain
	\begin{equation*}
		\frac{v_i(t + h, a) - v_i(t, a)}{h}
		\geq \frac{1 - e^{-\gamma_i h}}{h}\, v_i(t + h, a) - \frac{1}{h} \int_t^{t + h} e^{-\gamma_i(s - t)} \big[b_i(s, F_{i, t, a}(s)) + p_h(s) Y_i(s) - 1 - \log p_h(s)\big]\, \d s.
	\end{equation*}
	As $h \downarrow 0$, $F_{i, t, a}(s) \to a$ and $p_h(s) \to \partial_a v_i(t, a)$ uniformly for $s \in [t, t + h]$ by Proposition~\ref{prop:app-regularity}(c). Since $\gamma_i v_i - b_i = \rho v_i - (Qv)_i$, continuity of $v$ and $Y_i$ gives
	\begin{equation}
		\liminf_{h \downarrow 0} \frac{v_i(t + h, a) - v_i(t, a)}{h} \geq g_i(t, a) \coloneqq \rho v_i(t, a) - (Qv)_i(t, a) - Y_i(t) \partial_a v_i(t, a) + 1 + \log \partial_a v_i(t, a). \label{eq:app-g}
	\end{equation}

	Next, we prove the corresponding upper bound. We first construct a deterministic feasible control on $[t, t + h]$. Recall that $c_i(t,a) = 1/(\partial_a v_i(t,a)) > 0$ and let
    \[
    	c(s) \coloneqq c_i(t, a) \frac{Y_i(s)}{Y_i(t)}
    	\qquad \text{and} \qquad
    	a(s) \coloneqq a + \Big(1 - \frac{c_i(t, a)}{Y_i(t)}\Big) \int_t^s Y_i(r)\, \d r
    \]
    for $s \geq t$, so that $a(t) = a$ and $a' = Y_i - c$.
	If $a = 0$, then $c_i(t, 0) \leq Y_i(t)$ by Proposition~\ref{prop:app-regularity}(g), so $a(\cdot) \geq 0$. If $a > 0$, then $a(s) \geq 0$ on $[t,t+h]$ for sufficiently small $h$ by continuity. Hence $c$ is feasible. Next, by \eqref{eq:app-dpp}, we have
	\begin{equation}\label{eq:app-apply-dpp}
		v_i(t, a) \geq \int_t^{t + h} e^{-\gamma_i(s - t)} \big[\log c(s) + b_i(s, a(s))\big]\, \d s + e^{-\gamma_i h} v_i(t + h, a(t + h)).
    \end{equation}
	By the mean value theorem, there is $\xi_h$ between $a$ and $a(t + h)$ such that
	\[
		\frac{v_i(t + h, a(t + h)) - v_i(t + h, a)}{h} = \partial_a v_i(t + h, \xi_h)\, \frac{a(t + h) - a}{h}.
	\]
	By continuity of $Y_i$, we have $(a(t + h) - a)/h \to Y_i(t) - c_i(t, a)$ as $h \downarrow 0$. In particular, $a(t + h) \to a$, and thus $\xi_h \to a$. Joint continuity of $\partial_a v_i$ thus implies
	\begin{align*}
		\frac{v_i(t + h, a(t + h)) - v_i(t + h, a)}{h} & \to \partial_a v_i(t, a) \big(Y_i(t) - c_i(t, a)\big)\\
		&= Y_i(t) \partial_a v_i(t, a) - 1.
	\end{align*}
	Also, by continuity,
	\[
		\frac{1}{h} \int_t^{t + h} e^{-\gamma_i(s - t)} \big[\log c(s) + b_i(s, a(s))\big]\, \d s \to \log c_i(t, a) + b_i(t, a).
	\]
	Combining \eqref{eq:app-apply-dpp} with these two limits and the continuity of $v_i(\cdot, a)$, and writing $-\log c_i = \log \partial_a v_i$, we obtain
	\begin{align*}
		\limsup_{h \downarrow 0} \frac{v_i(t + h, a) - v_i(t, a)}{h} & \leq \gamma_i v_i(t, a) - \log c_i(t, a) - b_i(t, a) - \big(Y_i(t) \partial_a v_i(t, a) - 1\big)\\
		&= g_i(t, a).
	\end{align*}

	Together with \eqref{eq:app-g}, this shows that the right derivative of $v_i(\cdot, a)$ exists and equals $g_i(\cdot, a)$. By \eqref{eq:app-time-lipschitz}, $v_i(\cdot, a)$ is Lipschitz, hence absolutely continuous, and its derivative, which exists almost everywhere, equals $g_i(\cdot, a)$. Thus
    \[
    	v_i(s, a) - v_i(t, a) = \int_t^s g_i(r, a)\, \d r
    \]
    for all $0 \leq t \leq s$. Since $g_i$ is continuous by Lemma~\ref{lem:app-boundary} and Proposition~\ref{prop:app-regularity}(c), this proves that $\partial_t v_i = g_i$, and thus \eqref{eq:app-hjb}. Moreover, $\partial_t v_i$ and $\partial_a v_i$ are jointly continuous, so $v_i \in C^1([0, \infty)^2)$.
\end{proof}
Next, for a fixed state $i \in \mathcal{S}$, we study wealth paths $a(\cdot)$ whose control is $c(s) = c_i(s, a(s))$.
\begin{Def}
	Let $i \in \mathcal{S}$, $t, a \geq 0$, and let $\cI \subseteq [t, \infty)$ be an interval with $t \in \cI$. We call a function $a \colon \cI \to [0,\infty)$ a \emph{characteristic in state $i$ from $(t, a)$ on $\cI$} if it is locally absolutely continuous and satisfies
	\begin{equation}\label{eq:app-characteristic}
		a(t) = a
		\qquad \text{and} \qquad
		a'(s) = Y_i(s) - c_i(s, a(s))
	\end{equation}
	for almost every $s \in \cI$. If no interval is specified, then $\cI = [t, \infty)$.
\end{Def}
\begin{Lem}[Characteristics]\label{lem:app-flow}
	For all $i \in \mathcal{S}$ and $t, a \geq 0$, there is a unique characteristic in state $i$ from $(t, a)$. It is continuously differentiable and has the following properties.
	\begin{enumerate}[(i)]
		\item If $a(\cdot)$ and $\widehat a(\cdot)$ are characteristics in the same state $i$ on a common interval $\cI$, then 
        \[
            |a(s) - \widehat a(s)| \leq |a(r) - \widehat a(r)|
        \]
        for all $r,s \in \cI$ with $r \leq s$.
		\item If additionally $a(r) \leq \widehat a(r)$, then $a(s) \leq \widehat a(s)$ for all $s \in \cI$ with $s \geq r$.
		\item The flow $\cX_i(s; t, a) \coloneqq a(s)$, where $a(\cdot)$ is the unique characteristic in state $i$ from $(t, a)$, is locally Lipschitz on $\{ (s, t, a) : 0 \leq t \leq s, \, a \geq 0 \}$.
	\end{enumerate}
\end{Lem}
\begin{proof}
    Fix $i \in \mathcal{S}$ and $t,a \geq 0$, and extend $c_i(s, x)$ to $x < 0$ by $c_i(s, 0)$. Peano's theorem gives a local solution $a(\cdot)$ of \eqref{eq:app-characteristic}, since $(s, x) \mapsto Y_i(s) - c_i(s, x)$ is continuous by Proposition~\ref{prop:app-regularity}(c). Since by Proposition~\ref{prop:app-regularity}(g), $Y_i(\cdot) - c_i(\cdot, 0) \geq 0$, we have $a(\cdot) \geq 0$. Indeed, if $a(s) < 0$ and $r < s$ were the last zero of $a(\cdot)$ before $s$, then $a' = Y_i - c_i(\cdot, 0) \geq 0$ almost everywhere on $(r, s)$, and thus $0 > a(s) \geq a(r) = 0$, a contradiction. The bound
	\begin{equation}\label{eq:app-bd-char}
		0 \leq a(s) \leq a + \int_t^s Y_i(r)\, \d r
	\end{equation}
	and the continuity of $(s,x) \mapsto Y_i(s) - c_i(s, x)$ allow us to successively apply Peano's theorem and thus give global existence. By the same continuity, every characteristic is continuously differentiable. Monotonicity of $c_i(s, \cdot)$ gives
	\[
		\frac{\d}{\d s}(a(s) - \widehat a(s))^2
		= -2(a(s) - \widehat a(s))\big(c_i(s, a(s)) - c_i(s, \widehat a(s))\big)
		\leq 0,
	\]
	which proves (i) and uniqueness. 
    
    For (ii), assume that $a(r) \leq \widehat a(r)$ but $a(s) > \widehat a(s)$ for some $s > r$. Then, by continuity $a(u) = \widehat a(u)$ for some $r \leq u < s$ and (i) implies $|a(s) - \widehat a(s)| \leq 0$, a contradiction.

	For (iii), fix $T, M > 0$, let $0 \leq t \leq s \leq T$, $0 \leq t' \leq s' \leq T$, and $a, \bar a \in [0, M]$. By symmetry, we may assume $t \leq t'$. Let $a(\cdot)$ and $\widehat a(\cdot)$ be the characteristics in state $i$ from $(t, a)$ and $(t', \bar a)$, respectively. By \eqref{eq:app-bd-char}, both characteristics stay in $[0, M + \int_0^T Y_i(r)\, \d r]$ up to time $T$, so there is $K < \infty$ with $|a'|, |\widehat a'| \leq K$ up to time $T$. With $u \coloneqq \max\{ s, s' \} \geq t'$, this bound and (i) give
	\[
		|a(u) - \widehat a(u)| \leq |a(t') - \bar a| \leq  |a - \bar a| + K|t - t'|.
	\]
	Finally, using $|a(s) - a(u)| \leq K(u - s)$, $|\widehat a(u) - \widehat a(s')| \leq K(u - s')$, and $(u - s) + (u - s') = |s - s'|$, we obtain
	\[
		|\cX_i(s; t, a) - \cX_i(s'; t', \bar a)| \leq |a - \bar a| + K\big(|t - t'| + |s - s'|\big). \qedhere
	\]
\end{proof}
\begin{Lem}\label{lem:app-chain}
	Let $i \in \mathcal{S}$ and $0 \leq s_0 < s_1 < \infty$. If $c \in L^1([s_0, s_1])$ is positive almost everywhere and $a \colon [s_0,s_1] \to [0,\infty)$ is absolutely continuous with $a' = Y_i - c$ almost everywhere, then $v_i(\cdot, a(\cdot))$ is absolutely continuous and, almost everywhere,
	\begin{equation}\label{eq:app-chain}
		\frac{\d}{\d s} v_i(s, a(s)) = (\rho v - Qv)_i(s, a(s)) - \left[\frac{c(s)}{c_i(s, a(s))} - 1 + \log c_i(s, a(s))\right].
	\end{equation}
	The bracket equals $\log c(s) + \Phi(c(s)/c_i(s, a(s)))$, where $\Phi(x) \coloneqq x - 1 - \log x \geq 0$ for $x > 0$ with $\Phi(x) = 0$ only at $x = 1$.
\end{Lem}
\begin{proof}
	The proof follows from applying the chain rule to the $C^1$ function $v_i$ and substituting \eqref{eq:app-hjb} and $\partial_a v_i = 1/c_i$.
\end{proof}
Next, we want an equation for $1/c_i(s, a(s)) = \partial_a v_i(s, a(s))$ along a characteristic $a$. Differentiating \eqref{eq:app-hjb} in $a$ would require second derivatives of $v_i$. Instead, we apply \eqref{eq:app-chain} to $a$ and $a + \varepsilon$ with the same control and let $\varepsilon \downarrow 0$ in the difference quotient. Recall $q$ from \eqref{eq:app-income}.
\begin{Prop}\label{prop:app-multiplier}
	Let $0 \leq s_0 < s_1 < \infty$, let $a$ be a characteristic in state $i \in \mathcal{S}$ on $[s_0, s_1]$, and let
	\[
    	c(s) \coloneqq c_i(s, a(s))
    	\qquad \text{and} \qquad
    	K \coloneqq \max\big\{ R, \rho + \Lambda(q - 1) \big\}.
	\]
    Then, the following hold.
	\begin{enumerate}[(i)]
		\item For all $s, u \in [s_0, s_1]$, we have $|\log c(s) - \log c(u)| \leq K|s - u|$.
		\item There is a nondecreasing Lipschitz continuous function $\iota \colon [s_0, s_1] \to \R$ with $\iota(s_0) = 0$ such that, for almost every $s \in [s_0, s_1]$,
		\begin{equation}\label{eq:app-reciprocal}
			\frac{\d}{\d s}\! \left( \frac{1}{c(s)} \right) = \frac{\rho + \lambda_i}{c(s)} - \sum_{j \neq i} \frac{Q_{ij}}{c_j(s, a(s))} - \iota'(s),
		\end{equation}
		and $\iota'(s) = 0$ for almost every $s \in [s_0, s_1]$ with $a(s) > 0$.
	\end{enumerate}
\end{Prop}
\begin{proof}
	For $j \in \mathcal{S}$, we write $m_j \coloneqq \partial_a v_j = 1/c_j$, and, for fixed $\varepsilon > 0$, we let
	\[
		m_j^\varepsilon(s, x) \coloneqq \frac{v_j(s, x + \varepsilon) - v_j(s, x)}{\varepsilon}.
	\]
    Both $a$ and $a + \varepsilon$ are nonnegative and absolutely continuous, with derivative $Y_i - c$. Thus we can apply Lemma~\ref{lem:app-chain} to both wealth paths with the same $c$ and obtain, for almost every $s \in [s_0, s_1]$,
	\[
		\frac{\d}{\d s} m_i^\varepsilon(s, a(s)) = \rho m_i^\varepsilon(s, a(s)) - \sum_j Q_{ij} m_j^\varepsilon(s, a(s)) - \eta_\varepsilon(s),
	\]
    where
	\[
		\eta_\varepsilon(s) \coloneqq \frac{1}{\varepsilon}\, \Phi\! \left(\frac{m_i(s, a(s) + \varepsilon)}{m_i(s, a(s))}\right) \geq 0.
	\]
	Integrating this identity from $s_0$ to $s$ gives
	\begin{equation}\label{eq:app-eta}
		\int_{s_0}^s \eta_\varepsilon(r)\, \d r
		= m^\varepsilon_i(s_0, a(s_0)) - m^\varepsilon_i(s, a(s))
		+ \int_{s_0}^s \Big[\rho m^\varepsilon_i(r, a(r)) - \sum_j Q_{ij} m^\varepsilon_j(r, a(r))\Big]\, \d r.
	\end{equation}
	By the fundamental theorem of calculus, $m^\varepsilon_j(r, a(r)) = \varepsilon^{-1}\int_0^\varepsilon m_j(r, a(r) + x)\, \d x$, and $m_j$ is uniformly continuous on compact sets by Proposition~\ref{prop:app-regularity}(c). Hence, $m^\varepsilon_j(r, a(r)) \to m_j(r, a(r))$, uniformly in $r \in [s_0, s_1]$. Passing to the limit in \eqref{eq:app-eta} therefore gives, uniformly in $s \in [s_0, s_1]$,
	\begin{equation}\label{eq:app-iota}
		\int_{s_0}^s \eta_\varepsilon(r)\, \d r
		\to \iota(s)
		\coloneqq m_i(s_0, a(s_0)) - m_i(s, a(s))
		+ \int_{s_0}^s \Big[\rho m_i(r, a(r)) - \sum_j Q_{ij} m_j(r, a(r))\Big]\, \d r.
	\end{equation}
	Since the left hand side is continuous and nondecreasing in $s$, so is $\iota$, and $\iota(s_0) = 0$.

	Next, we show that $\iota$ is constant on every interval where $a > 0$. Fix $s$ such that $a(s) > 0$. By the monotonicity of $c_i(s, \cdot)$ and \eqref{eq:app-modulus}, we have
	\[
		1 \leq \frac{c_i(s, a(s) + \varepsilon)}{c_i(s, a(s))} \leq \frac{a(s) + \varepsilon}{a(s)}
    \]
    and thus
    \[
		\frac{a(s)}{a(s) + \varepsilon} \leq \frac{m_i(s, a(s) + \varepsilon)}{m_i(s, a(s))} \leq 1.
	\]
	Moreover, $\Phi$ is decreasing on $(0, 1]$, and for $y \geq 0$,
	\[
		\Phi\! \left( \frac{1}{1 + y} \right)
		= \int_0^y \frac{x}{(1 + x)^2}\, \d x \leq \frac{y^2}{2}.
	\]
	With $y = \varepsilon/a(s)$, we hence obtain
	\[
		0
		\leq \eta_\varepsilon(s)
		\leq \frac{1}{\varepsilon}\,\Phi\! \left(\frac{a(s)}{a(s) + \varepsilon} \right)
		\leq \frac{\varepsilon}{2a(s)^2}.
	\]
	Now, let $[r_1, r_2]\subseteq [s_0,s_1]$ be an interval on which $a > 0$. Then $\delta \coloneqq \min_{r \in [r_1, r_2]} a(r) > 0$, and
	\[
		0
		\leq \iota(r_2) - \iota(r_1)
		= \lim_{\varepsilon \downarrow 0} \int_{r_1}^{r_2} \eta_\varepsilon(r)\, \d r
		\leq \lim_{\varepsilon \downarrow 0} \frac{\varepsilon(r_2 - r_1)}{2\delta^2}
		= 0.
	\]

	To prove (i), we let $\cI$ be an interval on which $a > 0$. Then $\iota$ is constant on $\cI$, and \eqref{eq:app-iota} shows that $s \mapsto m_i(s, a(s)) = 1/c(s)$ is continuously differentiable on $\cI$, with derivative $\rho m_i(s, a(s)) - \sum_j Q_{ij} m_j(s, a(s))$. Using $Q_{ii} = -\sum_{j \neq i} Q_{ij}$, we obtain
	\[
		\frac{\d}{\d s} \log c(s) = -\rho + \sum_{j \neq i} Q_{ij}\left(\frac{c_i(s, a(s))}{c_j(s, a(s))} - 1\right)
	\]
	for $s \in \cI$. By \eqref{eq:app-state-bounds}, we have $q^{-1} \leq c_i/c_j \leq q$, and since $1 - q^{-1} \leq q - 1$, this gives $|c_i/c_j - 1| \leq q - 1$. Hence,
	\[
		\Big|\frac{\d}{\d s} \log c(s)\Big| \leq \rho + \lambda_i(q - 1) \leq K
	\]
	for $s \in \cI$. Now, let $s_0 \leq u < s \leq s_1$. If $a > 0$ on $[u, s]$, the preceding bound gives (i) on this interval. Otherwise, let $r_-$ and $r_+$ be the first and the last zero of $a$ in $[u, s]$. By the above and continuity of $c$, the estimate holds on $[u, r_-]$ and on $[r_+, s]$. Since $a(r_-) = a(r_+) = 0$, Proposition~\ref{prop:app-regularity}(c) gives
	\[
		|\log c(r_+) - \log c(r_-)| = |\log c_i(r_+, 0) - \log c_i(r_-, 0)| \leq R(r_+ - r_-).
	\]
	Hence,
	\begin{align*}
		|\log c(s) - \log c(u)| & \leq K(r_- - u) + R(r_+ - r_-) + K(s - r_+)\\
		& \leq K(s - u).
	\end{align*}

	To prove (ii), we note that by (i), $\log c$ is Lipschitz continuous and bounded on $[s_0, s_1]$, hence so is $1/c = e^{-\log c}$, and since the integrand in \eqref{eq:app-iota} is bounded, $\iota$ is Lipschitz continuous. Differentiating \eqref{eq:app-iota} almost everywhere and using that $m_i(s, a(s)) = 1/c(s)$ and $Q_{ii} = -\lambda_i$ gives \eqref{eq:app-reciprocal}.
\end{proof}
In order to prove \eqref{eq:prop-smooth-lower-bound}, we first consider the income $Y = f \one$ with $f = z^1 \chi$.
\begin{Prop}\label{prop:app-deterministic}
	Let $Y = f \one$ with $f = z^1 \chi$, and let
	\begin{equation}\label{eq:app-ell}
		\ell(t, a) \coloneqq \inf_{h > 0} \frac{a + \int_t^{t + h} f(s)\, \d s}{E_\rho(h)}
	\end{equation}
    for $t, a \geq 0$.
	Then,
	\[
		c^{f \one}_i(t, a) = \ell(t, a)
	\]
	for all $i \in \mathcal{S}$ and $t, a \geq 0$.
\end{Prop}
\begin{proof}
	Fix $i \in \cS$ and $t,a \geq 0$, let $a(\cdot)$ be the characteristic in state $i$ from $(t, a)$ for $f \one$, and let $c(s) \coloneqq c^{f \one}_i(s, a(s))$. By Proposition~\ref{prop:app-regularity}(e), we have $c^{f \one}_j(s, a(s)) = c(s)$ for all $j \in \cS$, so that
	\[
		\sum_{j \neq i} \frac{Q_{ij}}{c^{f \one}_j(s, a(s))} = \frac{\lambda_i}{c(s)}.
	\]
	Applying Proposition~\ref{prop:app-multiplier} on $[t, t + h]$ for any $h > 0$, we thus obtain $(1/c)' = \rho/c - \iota'$ with $\iota' \geq 0$ almost everywhere, and hence
	\begin{equation}\label{eq:app-det-euler}
		\frac{\d}{\d s}\! \left( \frac{e^{-\rho(s - t)}}{c(s)} \right)
		= -e^{-\rho(s - t)}\iota'(s)
		\leq 0
	\end{equation}
	for almost every $s \geq t$.

	We first show that $c^{f \one}_i(t, a) \leq \ell(t, a)$. Integrating \eqref{eq:app-det-euler} from $t$ to $s$ gives $c(s) \geq c(t)e^{-\rho(s - t)}$. Therefore,
	\begin{align*}
		0 \leq a(t + h) &= a + \int_t^{t + h} f(s)\, \d s - \int_t^{t + h} c(s)\, \d s\\
		& \leq a + \int_t^{t + h} f(s)\, \d s - c(t)E_\rho(h),
	\end{align*}
	and dividing by $E_\rho(h)$ and taking the infimum over $h > 0$ gives $c^{f \one}_i(t, a) = c(t) \leq \ell(t, a)$.

	For the reverse inequality, assume for the sake of contradiction that $c(t) < \ell(t, a)$. First, we show that $a(s) > 0$ for all $s \in (t, t + \delta)$ for some sufficiently small $\delta > 0$. If $a > 0$, this follows from the continuity of $a(\cdot)$. If $a = 0$, then
	\[
		\ell(t, 0)
		\leq \lim_{h \downarrow 0} \frac{\int_t^{t + h} f(s)\, \d s}{E_\rho(h)}
		= f(t)
	\]
	by continuity of $f$, so that $a'(t) = f(t) - c(t) > 0$. Next, we show that $a(s) > 0$ for all $s>t$. If not, let $T > t$ be its first zero. Then, $\iota' = 0$ almost everywhere on $(t, T)$ by Proposition~\ref{prop:app-multiplier}, so that \eqref{eq:app-det-euler} is an equality, and $c(s) = c(t)e^{-\rho(s - t)}$ on $[t, T]$. By the definition of $\ell$, this implies
	\begin{align*}
		a(T) &= a + \int_t^T f(s)\, \d s - c(t)E_\rho(T - t)\\
		& \geq \big(\ell(t, a) - c(t)\big)E_\rho(T - t)\\
		& > 0,
	\end{align*}
	a contradiction. Hence, $a(\cdot) > 0$ on $(t, \infty)$, and the same argument gives, for all $h > 0$,
	\[
		c(t + h) = c(t)e^{-\rho h}
		\qquad \text{and} \qquad
		a(t + h) \geq \big(\ell(t, a) - c(t)\big)E_\rho(h).
	\]
	By Proposition~\ref{prop:app-regularity}(d), we have $c(t + h) \geq \rho a(t + h)$, and thus
	\[
		c(t)e^{-\rho h} \geq \big(\ell(t, a) - c(t)\big)\big(1 - e^{-\rho h}\big).
	\]
	Letting $h \to \infty$ gives $0 \geq \ell(t, a) - c(t) > 0$, a contradiction. This completes the proof.
\end{proof}
Proposition~\ref{prop:app-deterministic} and \eqref{eq:app-state-comparison} imply the following lower bound.
\begin{Cor}\label{cor:app-floor}
	Let $Y$ be an income, $f = \min_j Y_j$, and let $\ell$ be defined by \eqref{eq:app-ell} with this $f$. Then, for all $i \in \mathcal{S}$ and $t, a \geq 0$,
	\begin{equation}\label{eq:app-floor}
		c^Y_i(t, a) \geq \ell(t, a) \geq \rho a + \beta f(t),
	\end{equation}
	where $\beta \coloneqq \frac{\rho}{\max\{ \rho, R \}}$.
\end{Cor}
\begin{proof}
	By \eqref{eq:app-state-comparison} and Proposition~\ref{prop:app-deterministic}, we have $c^Y_i(t, a) \geq c^{f \one}_i(t, a) = \ell(t, a)$. For the second inequality, let $h > 0$. Using that $f(t + r) \geq f(t)e^{-Rr}$ by \eqref{eq:app-growth} and $E_\rho(h) \leq 1/\rho$, we obtain
	\[
		\frac{a + \int_t^{t + h} f(s)\, \d s}{E_\rho(h)} \geq \rho a + f(t)\,\frac{E_R(h)}{E_\rho(h)}.
	\]
	If $R \leq \rho$, then $E_R(h) \geq E_\rho(h)$, and if $R > \rho$, then
	\[
		\frac{E_R(h)}{E_\rho(h)}
		= \frac{\rho}{R} \frac{1 - e^{-Rh}}{1 - e^{-\rho h}}
		\geq \frac{\rho}{R}.
	\]
	In both cases, $E_R(h)/E_\rho(h) \geq \beta$, and taking the infimum over $h > 0$ proves \eqref{eq:app-floor}.
\end{proof}

\subsection{Optimal control}
We fix an income $Y$ and $(t, a, i) \in [0, \infty)^2 \times \mathcal{S}$, and work under $\mathbb{P}_{t, i}$. We write $v = v^Y$ and $m_j \coloneqq \partial_a v_j = 1/c_j$. Let $\tau_0 \coloneqq t$, and let $\tau_n$ be the $n$-th transition time of $I$, with $\tau_n = \infty$ if less than $n$ transitions occur. Set $a^*_t \coloneqq a$ and, recursively, whenever $\tau_n < \infty$,
\[
	a^*_s \coloneqq \cX_{I_{\tau_n}}(s; \tau_n, a^*_{\tau_n})
\]
for $\tau_n \leq s < \tau_{n+1}$, and for $s = \tau_{n+1}$ if $\tau_{n+1} < \infty$. Since every $\omega \in \Omega_t$ has finitely many jumps on bounded intervals, this defines $a^*_s$ for all $s \geq t$. Set
\begin{equation*}
	c^*_s \coloneqq c_{I_s}(s, a^*_s).
\end{equation*}
By construction, $a^*$ is a characteristic in state $I_{\tau_n}$ on $[\tau_n, \tau_{n+1})$ whenever $\tau_n < \infty$. Hence, by Lemma~\ref{lem:app-flow}, $a^*$ is nonnegative and locally absolutely continuous with $a^*_s = a + \int_t^s (Y_{I_r}(r) - c^*_r)\, \d r$, i.e., $a^*$ is the wealth process of $c^*$. Moreover, $a^*$ is adapted by Lemma~\ref{lem:app-flow}(iii), and since $I$ is right-continuous and each $c_j$ is positive and jointly continuous by Proposition~\ref{prop:app-regularity}(a) and (c), the process $c^*$ is positive, adapted, right-continuous and locally bounded, hence progressively measurable and locally integrable. Thus $c^* \in \cA(t, a, i)$.

Recall the function $\Phi(x)=x-1-\log x$ from Lemma~\ref{lem:app-chain}.
\begin{Prop}\label{prop:app-verification}
	For every $c \in \cA(t, a, i)$ with wealth process $(a_s)_{s \geq t}$, we have
	\begin{equation}\label{eq:app-loss}
		v_i(t, a) - J_{t, a, i}(c) = \mathbb{E}_{t, i} \!\left[ \int_t^\infty e^{-\rho(s - t)} \Phi\!\left(\frac{c_s}{c_{I_s}(s, a_s)}\right)\, \d s \right] \in [0, \infty].
	\end{equation}
	In particular, $c^*$ is the unique optimal control.
\end{Prop}
\begin{proof}
	Fix $c \in \cA(t, a, i)$, and let $(a_s)_{s \geq t}$ be its wealth process. Set
	\begin{align}
		L_s & \coloneqq 
		\log c_s + \Phi\!\left(\frac{c_s}{c_{I_s}(s, a_s)}\right) \notag
        \\
        &= m_{I_s}(s, a_s)c_s - 1 - \log m_{I_s}(s, a_s). \label{eq:app-L}
	\end{align}
	We first estimate $\int_t^\infty e^{-\rho(s - t)} m_{I_s}(s, a_s)c_s\, \d s$. With $\beta = \rho/\max\{ \rho, R \}$, let 
    \[
        H_s \coloneqq \rho^{-1} \log (1 + \frac{\rho a_s}{\beta f(s)}) \geq 0.
    \]
    Then, Corollary~\ref{cor:app-floor} and the chain rule give, for almost every $s \geq t$,
	\begin{align*}
		H'_s + m_{I_s}(s, a_s)c_s \leq \frac{Y_{I_s}(s) - a_sf'(s)/f(s)}{\rho a_s + \beta f(s)}
		\leq \frac{q f(s) + Ra_s}{\rho a_s + \beta f(s)}
		\leq \frac{q}{\beta}.
	\end{align*}
	Here we used that $m_{I_s}(s, a_s)c_s \leq c_s/(\rho a_s + \beta f(s))$, $a'_s = Y_{I_s}(s) - c_s$, $Y_{I_s} \leq q f$, $|f'| \leq R f$, $R \leq \rho/\beta$, and $q \geq 1$. Multiplying this inequality by $e^{-\rho(s - t)}$ and integrating by parts on $[t, T]$, we obtain
	\[
		\int_t^T e^{-\rho(s - t)} m_{I_s}(s, a_s)c_s\, \d s
		\leq \frac{q}{\rho\beta} + H_t - e^{-\rho(T - t)} H_T - \rho \int_t^T e^{-\rho(s - t)} H_s\, \d s
        \leq
        \frac{q}{\rho\beta} + H_t ,
	\]
	since $H \geq 0$. Letting $T \to \infty$, this gives
	\begin{equation}\label{eq:app-mC-integral}
		\int_t^\infty e^{-\rho(s - t)} m_{I_s}(s, a_s)c_s\, \d s \leq \frac{q}{\rho\beta} + \frac{1}{\rho} \log(1 + \frac{\rho a}{\beta f(t)}).
	\end{equation}
	By Corollary~\ref{cor:app-floor}, \eqref{eq:app-state-comparison} and Proposition~\ref{prop:app-deterministic},
	\[
		\beta f(s) \leq c_j(s, x) \leq q\ell(s, x/q) \leq \frac{x + qe^Rf(s)}{E_\rho(1)},
	\]
	where the last inequality follows from \eqref{eq:app-growth}. Since $c > 0$ and $Y_j \leq q f$, \eqref{eq:app-growth} gives 
    \begin{equation}\label{eq:app-bd-a}
        a_s \leq a + \int_t^s q f(r)\, \d r \leq a + q f(t)(s - t)e^{R(s - t)}.
    \end{equation}
    Hence, by \eqref{eq:app-growth}, we obtain for some $K_t$ independent of $a, c, s$ and $j$,
	\begin{equation}\label{eq:app-log-m}
		|\log m_j(s, a_s)| = |\log c_j(s, a_s)| \leq K_t\left(1 + \log(1 + a) + s - t\right).
	\end{equation}
	Next, \eqref{eq:app-value-bounds}, \eqref{eq:app-growth}, and \eqref{eq:app-bd-a} imply with $K_t$ independent of $a, c, s$ and $j$,
	\begin{equation}\label{eq:app-v-path}
		|v_j(s, a_s)| \leq K_t\left(1 + \log(1 + a) + s - t\right).
	\end{equation}
	Using \eqref{eq:app-L}, \eqref{eq:app-mC-integral} and \eqref{eq:app-log-m}, we obtain
	\begin{equation}\label{eq:app-L-bound}
		\int_t^\infty e^{-\rho(s - t)}|L_s|\, \d s \leq K_t\left(1 + \log(1 + a)\right).
	\end{equation}
    Next, we derive a formula for $v_i(t, a)$. Almost surely, on each interval $[\tau_n, \tau_{n+1})$ with $\tau_n < \infty$, we have $I_s = I_{\tau_n} \eqqcolon k$, and thus $a'_s = Y_k(s) - c_s$ almost everywhere. Hence, by Lemma~\ref{lem:app-chain} and the product rule we obtain
	\begin{equation}\label{eq:app-verification-diff}
		\frac{\d}{\d s}\left(e^{-\rho(s - t)} v_k(s, a_s)\right) = -e^{-\rho(s - t)}\left((Qv)_k(s, a_s) + L_s\right)
	\end{equation}
	for almost every $s \in [\tau_n, \tau_{n+1})$. For $k \neq l$, let 
    \[
        N^{kl}_s \coloneqq \#\{ r \in (t, s] : I_{r-} = k, \ I_r = l \}
    \]
    count the number of transitions from $k$ to $l$ in $(t, s]$, and define 
    \[
        X^{kl}_s \coloneqq e^{-\rho(s - t)}(v_l(s, a_s) - v_k(s, a_s)).
    \]
    If $I_{r-} = k$ and $I_r = l$ for some $r > t$, then, since $v_k$ and $a$ are continuous,
    \[
        e^{-\rho(r - t)} v_{I_r}(r, a_r) - \lim_{s \uparrow r} e^{-\rho(s - t)} v_{I_s}(s, a_s)
        = e^{-\rho(r - t)}\left(v_l(r, a_r) - v_k(r, a_r)\right) = X^{kl}_r.
    \]
    Hence, for fixed $T > t$, by integrating \eqref{eq:app-verification-diff} on each $[\tau_n, \tau_{n+1}) \cap [t, T]$ and adding these jumps, we obtain, almost surely,
	\begin{equation} \label{eq:app-verification-path}
		e^{-\rho(T - t)} v_{I_T}(T, a_T) - v_i(t, a)
		= 
        -\int_t^T e^{-\rho(s - t)}
		\left((Qv)_{I_s}(s, a_s) + L_s\right)\, \d s
		+
        \sum_{k \neq l} \int_t^T X^{kl}_s\, \d N^{kl}_s.
	\end{equation}
	Each $X^{kl}$ is continuous and adapted, hence predictable, and $|X^{kl}_s| \leq \rho^{-1} \log q$ by \eqref{eq:app-value-state-bound}. Hence, by the compensation formula \eqref{eq:compensation},
	\[
		\mathbb{E}_{t, i} \! \left[ \sum_{k \neq l} \int_t^T X^{kl}_s\, \d N^{kl}_s \right]
		= \mathbb{E}_{t, i} \! \left[ \int_t^T \sum_{k \neq l} X^{kl}_s \one_{\{ I_s = k \}} Q_{kl}\, \d s \right].
	\]
	For fixed $s \in [t,T]$, let $j \coloneqq I_s$. Then $\one_{\{ I_s = k \}} = \delta_{kj}$, so only the terms with $k = j$ remain, and $Q_{jj} = -\sum_{l \neq j} Q_{jl}$ gives
	\[
		\sum_{k \neq l} X^{kl}_s \one_{\{ I_s = k \}} Q_{kl}
		= e^{-\rho(s - t)} \sum_{l \neq j} Q_{jl}\left(v_l(s, a_s) - v_j(s, a_s)\right)
		= e^{-\rho(s - t)} (Qv)_{I_s}(s, a_s).
	\]
	Taking expectations in \eqref{eq:app-verification-path} therefore gives
	\[
		v_i(t, a) = \mathbb{E}_{t, i}\! \left[e^{-\rho(T - t)} v_{I_T}(T, a_T)\right] + \mathbb{E}_{t, i} \! \left[ \int_t^T e^{-\rho(s - t)} L_s\, \d s \right].
	\]
	Letting $T \to \infty$, the first summand tends to zero by \eqref{eq:app-v-path}. Using \eqref{eq:app-L-bound}, the dominated convergence theorem implies that
	\begin{equation*}
		v_i(t, a) = \mathbb{E}_{t, i} \! \left[ \int_t^\infty e^{-\rho(s - t)} L_s\, \d s \right],
	\end{equation*}
    which shows \eqref{eq:app-loss}.
    
	Finally, let $c = c^*$. Then, the right hand side of \eqref{eq:app-loss} vanishes since $\Phi(1) = 0$, so $c^*$ is optimal. Conversely, if $c$ is optimal, then the right hand side of \eqref{eq:app-loss} vanishes. Since $\Phi$ vanishes only at $1$, this gives $c_s = c_{I_s}(s, a_s)$ for $\d s \otimes \d \mathbb{P}_{t, i}$-almost every $(s, \omega)$. Thus, almost surely, both $a$ and $a^*$ are characteristics in state $I_{\tau_n}$ on $[\tau_n, \tau_{n+1})$ whenever $\tau_n < \infty$. Since $a_t = a^*_t$ and $a, a^*$ are continuous, uniqueness of characteristics and induction over $n$ give $a = a^*$ almost surely. Hence, $c = c^*$ almost everywhere.
\end{proof}
%
\subsection{Proof of Proposition~\ref{prop:smooth}}
\begin{proof}[Proof of Proposition~\ref{prop:smooth}]
	For (i), $v$ is finite by Lemma~\ref{lem:app-value-bounds} and continuously differentiable by Proposition~\ref{prop:app-hjb}. By Proposition~\ref{prop:app-verification}, the unique optimal control is given by $c^*_s = c_{I_s}(s, a^*_s)$, and $c_i$ is jointly continuous by Proposition~\ref{prop:app-regularity}(c).

	For (ii), if $\chi_+ \geq \chi_-$ on $[t, \infty)$, then $z^j \chi_+ \geq z^j \chi_-$ for every $j$, so Proposition~\ref{prop:app-regularity}(b) gives the comparison. Since $z^j (b \chi) = b Y_j$ for every $j$, the scaling identity follows from \eqref{eq:app-feedback-symmetries}. The final bound follows from \eqref{eq:app-state-bounds} since $q = z_*$.

	For (iii), Proposition~\ref{prop:app-regularity}(g) gives $0 < c_i(t, 0) \leq Y_i(t) = z^i \chi(t)$. Corollary~\ref{cor:app-floor} gives \eqref{eq:prop-smooth-lower-bound} since $f = z^1 \chi$. For \eqref{eq:prop-smooth-window-bound}, we take $h = 1$ in \eqref{eq:app-ell}. Since $q f = z^N \chi$, \eqref{eq:app-state-comparison} and Proposition~\ref{prop:app-deterministic} give
	\[
		c_i(t, a)
		\leq q \ell(t, a/q)
		\leq \frac{a + z^N \int_t^{t + 1} \chi(s)\, \d s}{E_\rho(1)}
		\leq \frac{a + z^N \sup_{t \leq s \leq t + 1} \chi(s)}{E_{\rho + \Lambda}(1)},
	\]
	where we used that $E_{\rho + \Lambda}(1) \leq E_\rho(1)$.

	For (iv), let $J = (s_0, s_1)$ with $t \leq s_0 < s_1 \leq \infty$ and $I_s = i$ for all $s \in J$, and let $u \in J$. By the construction of $a^*$, it is a characteristic in state $i$ on $[s_0, u]$. Hence, by Proposition~\ref{prop:app-multiplier}(i), $1/c_i(\cdot, a^*_\cdot)$ is Lipschitz continuous on $[s_0, u]$, and by Proposition~\ref{prop:app-multiplier}(ii), \eqref{eq:prop-smooth-adjoint} holds on $(s_0, u)$. By \eqref{eq:app-iota}, $\iota(s)$ depends on $s_0$ and $s$, but not on $u$. This gives a single function $\iota$ on $J$. Since $u \in J$ was arbitrary, $1/c_i(\cdot, a^*_\cdot)$ and $\iota$ are locally Lipschitz continuous, and in particular locally absolutely continuous, on $J$.
\end{proof}
\begin{Rmk}
	The proof gives more than Proposition~\ref{prop:smooth} states: the HJB equation \eqref{eq:app-hjb} holds classically for all $t, a \geq 0$, and the multiplier $\iota$ in (iv) is locally Lipschitz. Moreover, $c_i$ satisfies \eqref{eq:app-modulus} and $c_i(t, a) \geq \rho a + \beta z^1 \chi(t)$ by Corollary~\ref{cor:app-floor}, and $a \mapsto a / c_i(t, a)$ is nondecreasing by \eqref{eq:app-slope-ratio}.
\end{Rmk}

\section*{AI statement}
We used AI to assist with developing the auxiliary results, especially Proposition~\ref{prop:smooth}, creating figures, improving the language, and proofreading the final manuscript. The research questions, the model and problem formulation, statements and main proof ideas are our own. We take responsibility for the contents of this manuscript.
\bibliographystyle{abbrvnat}
\bibliography{references}

\end{document}